\pdfoutput=1
\documentclass[a4paper,fleqn]{cas-dc}

\usepackage[numbers,sort&compress]{natbib}
\usepackage{booktabs}
\usepackage{multirow}
\usepackage{tabularx}
\usepackage{array}
\usepackage{amsmath}
\usepackage{amssymb}
\usepackage{siunitx}
\newcommand{\evd}[1]{{\footnotesize\textsc{[#1]}}}
\providecommand{\doi}[1]{\url{https://doi.org/#1}}
\begin{document}
\let\WriteBookmarks\relax
\def\floatpagepagefraction{1}
\def\textpagefraction{.001}

\shorttitle{Failing over to HQC without collapsing the gateway}
\shortauthors{M. Alfarajat et al.}

\title[mode=title]{Failing Over to HQC Without Collapsing the Gateway: Deadline Analysis, a Terminator Check and Prepared Secrets}

\author[1]{Mua'ad Alfarajat}[orcid=0000-0003-2489-4857]
\cormark[1]
\ead{m.abufaraj@ju.edu.jo}
\credit{Conceptualization, Methodology, Software, Validation, Formal analysis,
Investigation, Data curation, Visualization, Writing -- original draft,
Writing -- review \& editing, Supervision, Project administration}

\author[2]{Malik Al-Essa}[orcid=0000-0002-0892-975X]
\ead{m.alessa@ju.edu.jo}
\credit{Formal analysis, Validation, Writing -- review \& editing}

\author[3]{Abeer Al-Hyari}[orcid=0000-0002-0295-9691]
\ead{abeer.hyari@bau.edu.jo}
\credit{Investigation, Resources, Visualization, Writing -- review \& editing}

\author[4]{Khaled Aldebei}[orcid=0000-0001-6385-1134]
\ead{k.debei@ju.edu.jo}
\credit{Software, Data curation, Validation, Writing -- review \& editing}

\affiliation[1]{organization={Department of Computer Information Systems, School of Information Technology and Systems, The University of Jordan},
            city={Aqaba},
            postcode={77110},
            country={Jordan}}

\affiliation[2]{organization={Department of Computer Science, The University of Jordan},
            city={Amman},
            postcode={11942},
            country={Jordan}}

\affiliation[3]{organization={Electrical Engineering Department, Al-Balqa Applied University},
            city={As Salt},
            postcode={19117},
            country={Jordan}}

\affiliation[4]{organization={Department of Information Technology, The University of Jordan},
            city={Aqaba},
            postcode={77110},
            country={Jordan}}

\cortext[1]{Corresponding author}

\begin{abstract}
Moving a fleet from ML-KEM to its code-based backup, HQC, can push its TLS
gateways into metastable failure: devices abandon
attempts the gateway keeps computing, and retries sustain the backlog.
We measure this on nginx, Apache and bare-metal ARM gateways, model it and
test remedies against predictions recorded and hashed before each test; later
sessions were also third-party time-stamped. Work conservation gives a
sufficient no-timeout deadline for an idealized single-core fluid gateway, and
a second, one arrival window longer under overload, holds in any
service order. Inside nginx, \SI{75.7}{\percent} of a collapsing core's
handshake time went to departed clients. Checks skipping those handshakes
recovered 2.1 to 5.0 times faster than stock nginx on five hosts. On a
Raspberry Pi, a variant checking before every handshake call until the real
ServerHello covered the HelloRetryRequest path as fast as an unrestricted check
and answered all 400 valid half-closing clients, where the unrestricted check
dropped some. A short listen backlog recovered as fast but lost up to
\SI{5}{\percent} of devices. A secret prepared beforehand from one HQC handshake
cut gateway cost to 0.125 to \SI{0.29}{\milli\second}
per handshake on three hosts. On a Pi gateway refusing any full handshake
not on HQC, \num{2000} prepared devices came back in \SI{5.55}{\second} for
\SI{0.455}{\milli\second} of CPU each, and devices with a rejected secret
recovered on HQC. Connected clients lost negligible service in a prepared
switch, against the equivalent of \SI{171}{\second} under stock nginx.
Every prediction depends steeply on measured capacity.
\end{abstract}

\begin{keywords}
metastable failure \sep post-quantum cryptography \sep HQC \sep TLS~1.3 \sep gateway capacity \sep overload control \sep pre-shared keys
\end{keywords}

\maketitle

\section{Introduction}\label{sec:intro}
% =====================================================================

NIST has standardized ML-KEM for key establishment and, in March 2025,
selected HQC, a mechanism built on error-correcting codes, as its backup, so
that a break in the lattice assumption cannot disable both at once. A backup
is only useful if a network can actually move to it. For a fleet of devices
that reach the network through TLS gateways, that move is an operational
event: a directive arrives, the primary is refused, and thousands of devices
reconnect on the fallback at once. Whether the fleet comes back in seconds or
in minutes is decided at the gateway.

\begin{figure*}[t]
\centering
\includegraphics[width=\linewidth]{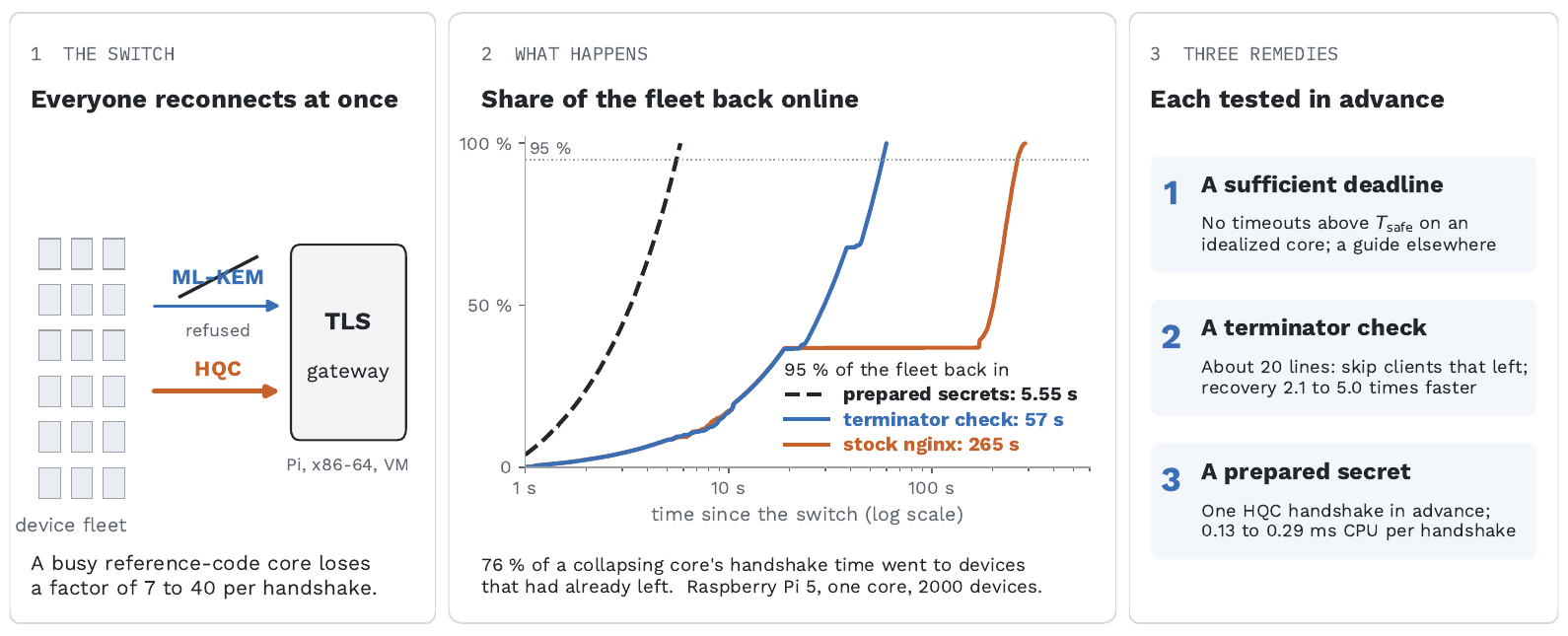}
\caption{Overview. (1) A fleet refused on ML-KEM reconnects at once with HQC;
with HQC's reference code a busy gateway core loses a factor of 7 to 40 per
handshake (Section~\ref{sec:compute}). (2) Share of a \num{2000}-device fleet
back online after the switch on the Raspberry Pi's gateway, one core,
\SI{100}{\milli\second} one way, a \SI{12.9}{\second} deadline, one burst
each: stock nginx and nginx with the terminator check
(Section~\ref{sec:baselines}), and a fleet holding secrets prepared in
advance (Section~\ref{sec:psk}); the share of a collapsing core's handshake
time spent on departed devices was measured inside stock nginx
(Section~\ref{sec:terminator}). (3) The three remedies, from
Sections~\ref{sec:threshold}, \ref{sec:terminator} and~\ref{sec:psk}
\evd{H}\,\evd{A}.}
\label{fig:overview}
\end{figure*}

This paper's claim is that the switch is a trigger for metastable failure at
the gateway, and that both when it happens and how to prevent it can be
stated before a switch. The mechanism is not specific to HQC: any switch that
makes the handshake expensive at the moment a fleet reconnects, a move to a
non-lattice signature after a lattice break included, meets the same
threshold and the same remedies. HQC, with the code shipped today, is where
it bites first. Metastable failures are those in which a system
pushed past a threshold stays degraded after the trigger is gone, because its
own recovery work sustains the overload~\cite{bronson21,huang22}; they have
been modelled with queues that retry~\cite{farahbakhs25,isaacs25,formalmeta25},
and the queueing literature has long treated customers who abandon and
retry~\cite{falin97,garnett02,mandelbaum02,whitt06}. A post-quantum switch is
a particular case with two features of its own. Every device's first attempt
is refused and its second attempt is expensive, and the gateway cannot tell
an attempt whose device has given up from one that is still waiting. Studies
of HQC time the primitive~\cite{pqm4,hqcm4,mutualism,jang26tls}, and studies
of post-quantum TLS time handshakes of a chosen
suite~\cite{pqtls20,kampanakis24,sosnowski23,montenegro26}; none carries the
backup through to the moment a fleet moves onto it. Figure~\ref{fig:overview}
shows the problem and the three remedies on one page.

We make three contributions, each tested against predictions fixed and
hashed before the experiments that test them.
\begin{enumerate}\itemsep2pt
  \item \emph{A sufficient deadline, and an estimate of how much less may
        do.} For an idealized single-core gateway with arrivals spread
        evenly as a fluid, work conservation gives a sufficient condition for
        avoiding queue-induced timeouts, a deadline above which no device
        times out; we state its assumptions and the step that rests on
        computation rather than proof for discrete arrivals, prove a
        deadline one arrival window longer under overload for any service order and any
        arrivals, and use the bound elsewhere as a provisioning guideline. A fluid model shows that refused first attempts pace the
        fallbacks, so work accumulates at the square root of the load rather
        than the load, and estimates how far below the bound the edge can
        lie. A map between generations of refusals shows why it is only an
        estimate: the queue starts off the fluid solution and the
        oscillation this starts is barely damped, so even without randomness
        the estimate is off by $-22$ to $+33\,\%$. It classifies all nine
        held-out cases of a validation on nginx; bursts placed at the edge
        confirmed the event model behind it on one host, where the estimate
        itself failed its two tests, and failed on another, where the
        capacity measured beforehand was \SI{15}{\percent} too high
        (Section~\ref{sec:threshold}). Fleets that offered HQC at once, with
        nothing refused, collapsed as deeply as refused ones and, near the
        edge, timed out in every burst where refused fleets did so in one of
        five; HelloRetryRequest, which the model reads as unpaced, escaped the
        collapse, which a model written after those bursts traces to its cheap
        first visit and to devices that back off; tested in advance on five
        new conditions, that model held two of its three tests
        (Section~\ref{sec:refusal}).
  \item \emph{The cause of the collapse, located in real terminators and
        removed.} A switch collapses when the gateway keeps computing
        handshakes for attempts their devices have abandoned. nginx does so
        however the device leaves; HAProxy checks for resets but not for the
        ordinary close. A check of about twenty lines in nginx removes most of the
        waste. In 72 reconnection bursts on two hosts and two instruction
        sets, the patched gateway followed the model's prediction for dropped
        attempts in every arm and recovered 2.1 to 3.9 times faster than stock
        nginx on 28 to \SI{52}{\percent} of its CPU (Section~\ref{sec:terminator}).
        Measured inside nginx, \SI{75.7}{\percent} of a collapsing core's
        handshake time went to clients that had left, against
        \SI{75.8}{\percent} predicted, and \SI{0.2}{\percent} with the check.
        Under HelloRetryRequest the check must also run before the second
        ClientHello: run before every handshake call until the gateway has
        sent its ServerHello, it brought recovery to \SI{53}{\second}, from
        92 with the check made only before the first flight, and in tests
        stated in advance it dropped none of 400 valid clients that closed
        right behind their request, where checking past the ServerHello
        dropped some.
        Against staggering the directive and admission control, on three
        hosts including a bare-metal Raspberry Pi, each simpler measure did
        as well or better on some host and worse on another. A stagger sized
        from a capacity \SI{35}{\percent} too high collapsed where the check
        held recovery to \SI{89}{\second}; SYN-rate admission sized from the
        same error slowed recovery by only \SI{14}{\percent}, and a
        concurrency limit lost devices in every burst. The connection-state check needs
        no capacity estimate, runs alongside both, and covers the herds
        nobody schedules
        (Section~\ref{sec:baselines}). Devices that vanish without a FIN or
        a reset defeat the check; a second one, on how long the ClientHello
        has waited, restored the fast recovery for them, given the device
        deadline. Placed inside
        OpenSSL, both checks fixed an unmodified nginx; HAProxy, which
        hides its socket from the library, needed them in its own code.
  \item \emph{Preparing the backup secret in advance.} One HQC-keyed handshake
        during normal operation is enough for the gateway to serve the switch
        itself cheaply: the device later presents a secret derived from it,
        as an exporter-derived pre-shared key or as a session ticket, beside
        an ML-KEM share. Both cost the gateway 0.125 to
        \SI{0.29}{\milli\second} of CPU per handshake on hosts V, X4 and X5, 21 to
        190 times less than a reactive switch on the same host, and
        fleets of \num{2000} and \num{4000} devices recovered as fast as they
        arrived, where the same \num{2000}-device switch took
        \SI{112}{\second} on stock nginx. Under the sufficient condition, with
        prepared and unprepared devices arriving mixed,
        \SI{66}{\percent} of the fleet prepared suffices on the Pi, and the
        estimate puts the edge at \SI{52}{\percent}; fleets half prepared switched without a
        timeout in five bursts where unprepared ones collapsed (Section~\ref{sec:psk}).
\end{enumerate}

The collapse needs a gateway for which the switch is expensive. With HQC's
reference code, which is what liboqs builds and the only HQC code it offers
on ARM, a busy core loses a factor of 7 to 40 against ML-KEM; with HQC's AVX2
code on x86-64 it loses 1.3 to 1.6 (Section~\ref{sec:cost}). ARM gateways,
the highest security category, large fleets and short device deadlines are
therefore where the threshold bites, and the comparison of remedies also runs
on a Raspberry Pi~5 without virtualization. Part of the reference-code cost
is a key generation that oqs-provider, the usual route to non-standard KEMs
in OpenSSL, performs for nothing on every server handshake of every KEM group
it serves~\cite{oqsissue} (Section~\ref{sec:audit}). The results carry over
to hybrid groups, X25519MLKEM768 falling back to X448 with HQC-192
(Section~\ref{sec:baselines}). All code, patches, raw
data and hashed prediction records are released, and the supplementary
material gives every experiment in detail.

A preliminary version of this work was accepted at IAGSC'2026 and will appear
in its proceedings~\cite{conf2026}. It reported HQC's sizes, a fragmentation
model and its computation on one x86-64 host, with a TLS evaluation of
\num{12000} handshakes on OpenSSL~3.0. Everything else here, including all
TLS results on OpenSSL~3.5, the gateway measurements, the event model, the
threshold, the terminator and prepared-secret experiments and the audit, is
new; no TLS data of the conference version is reused. The data and code
archive~\cite{zenodo26}, the provider issue~\cite{oqsissue} and its patch are
public.

% =====================================================================
\section{Background and related work}\label{sec:bg}\label{sec:related}
% =====================================================================

\paragraph{Why a second mechanism, and what switching to it involves}
Public-key cryptography in use today falls to Shor's
algorithm~\cite{shor97} on a capable quantum computer, traffic recorded
now can be decrypted later~\cite{mosca18}, and estimates of the resources
such a computer needs keep moving~\cite{gidney2025}. ML-KEM~\cite{fips203}, the
standardized form of Kyber~\cite{kyber18}, rests on a structured-lattice
assumption; HQC~\cite{hqc18,hqcspec}, selected at the end of NIST's fourth
round~\cite{ir8545}, rests on codes, so it fails differently, which is the
point of holding it. Switching to it protects sessions established after the
switch and nothing recorded before; only a combined
exchange~\cite{combiners18,xwing,ietftlshybrid} or a secret mixed in ahead of
time protects against a break found later. The switch is itself a security
event: someone must authorize it, devices must receive the instruction over
an authenticated channel and refuse to fall back merely because the primary
is suppressed, and session tickets issued under the abandoned primary must
not be resumed. NIST's guidance treats these as properties of systems and
operations rather than of algorithm lists~\cite{cswp39,ir8547}. This paper
assumes such a policy exists and measures what executing it costs.

\paragraph{HQC implementations} pqm4 benchmarks several implementations of
each scheme on the Cortex-M4, which is why a quoted figure means little
without the implementation behind it~\cite{pqm4}. Optimized HQC code is 11 to
71 times faster than PQClean on that core~\cite{hqcm4,mutualism,jang26}, and
faster multiplication~\cite{frobeniusfft,chen26}, other
platforms~\cite{riscvhqc,hqcconstrained,opthqc} and
accelerators~\cite{antognazza25,leap,deshpande23,schoffel22} push further.
These papers establish implementation dependence for the primitive; they do
not follow it into a handshake, a gateway or a fleet. The implementation also
matters for side channels~\cite{hqcspa,hqcml,guo26,otpca,maillet25,spyropoulos24,goy25}.

\paragraph{Post-quantum TLS and QUIC} Paquin, Stebila and Tamvada established
the emulated-link methodology used here~\cite{pqtls20}; Sikeridis et al.\
found authentication to dominate signed handshakes at scale~\cite{ndss20};
post-quantum TLS has run on microcontrollers~\cite{embtls20,tasopoulos22,tasopoulos23};
and Kampanakis and Childs-Klein showed that a server flight larger than TCP's
initial window costs an extra round trip~\cite{kampanakis24}. Montenegro et
al.\ compared hybrid and pure key exchange in TLS and QUIC~\cite{fgcsframework,montenegro26},
Kempf et al.\ and Sosnowski et al.\ studied large ClientHellos against QUIC's
amplification limit~\cite{kempf24,sosnowski23,rfc9000}, and Jang et al.\
accelerated HQC for TLS~1.3 on x86-64 IoT gateways~\cite{jang26tls}. Alnahawi
et al.\ survey the area~\cite{pqtlssurvey} and Hanna et al.\ give a realistic
IoT testbed~\cite{hanna25}. KEMTLS authenticates with a KEM and, with
pre-distributed keys, shortens the handshake further~\cite{kemtls,kemtlspdk}.
Pre-shared keys have been used as a quantum hedge in IKEv2~\cite{rfc8784},
WireGuard~\cite{rosenpass}, EDHOC~\cite{edhocpsk} and
TLS~1.3~\cite{rfc9973,rfc9258}, and Roy systematizes their role in the
migration of TLS~\cite{roy26}. All of these evaluate or protect a chosen
suite; none measures what it costs to hold a second, independent suite in
reserve or to move a fleet onto it.

\paragraph{Overload, retries and metastable failure} Bronson et al.\ name
metastable failures: a trigger pushes a system into a state that persists
after the trigger is gone, because retries and other recovery work sustain
the load~\cite{bronson21}. Huang et al.\ found them across production
incidents, most often sustained by retries~\cite{huang22}. Recent work models
them: Farahbakhsh et al.\ with deterministic queue-length transducers that
reproduce a retry storm~\cite{farahbakhs25}, and Isaacs, Alvaro et al.\ with
Markov models of retrying queues whose metastable thresholds they locate
numerically~\cite{isaacs25,formalmeta25}. Queueing theory has treated
customers who abandon and retry for decades: retrial queues~\cite{falin97},
many-server queues with abandonment~\cite{garnett02,whitt06}, and fluid and
diffusion limits of queues with both~\cite{mandelbaum02,ding15}. Our threshold is a
fluid argument of that kind for a two-stage pattern those models do not
have, in which every customer is first turned away at small cost and returns
for the expensive service, and in which abandoned customers may still be
served. The nearest precedent in networking is SIP server overload, where
retransmitted requests drove goodput into collapse and the remedies were
feedback-based rate control between servers~\cite{hilt08,shen08,rfc7339}.
A TLS handshake is the expensive step in our setting, as it is in
handshake-exhaustion attacks against TLS servers~\cite{dean01}; a
post-quantum switch produces the same load without an attacker. The usual
remedies are admission control and dropping work early:
adaptive LIFO and controlled queue delay at Facebook~\cite{maurer15},
overload control for microsecond-scale RPCs that drops requests unable to
meet their deadline~\cite{breakwater}, dropping requests that have waited
longer than their client's timeout~\cite{amzshed}, and avoiding work that
will be thrown away~\cite{mogul97}. Web servers under overload have long been
shown to waste capacity on clients that have aborted~\cite{schroeder06}, and
admission control for TLS web servers is established~\cite{guitart07,coarfa06}.
In TLS terminators the expensive work is the handshake. HAProxy added a check
for connections already in error after an overloaded machine was found
computing handshakes for clients that had aborted, and named read shutdown,
the ordinary close, as the next case to handle~\cite{haproxyso}; nginx closes
a connection whose client is gone only if it learns so before reading the
ClientHello. We add the ordinary close and a deadline on the ClientHello's
age, which an older tool already read from the kernel to measure queueing
delay~\cite{raindrops}, and measure what both do to a collapse.

\paragraph{Operations} Surveys and migration frameworks locate the IoT
constraint in the device and address inventory~\cite{iotsurvey20,migrationframework},
and gateway studies treat TLS configuration, authentication and trusted
execution~\cite{pastor22,gomes23,frohlich23}; none asks what a post-quantum
fallback does to a gateway. Table~\ref{tab:related} places the closest
measurement studies, and Table~\ref{tab:related2} the work whose mechanisms we
use: skipping work for clients that have gone and keys established in
advance are established ideas, and what we add is their combination with a
post-quantum switch, the measurement of what they do to its collapse, and a
model of its onset.

\begin{table*}[t]
\centering
\caption{Position relative to the closest measurement studies.
\emph{Multi-impl.}: compares more than one implementation of a mechanism.
\emph{Proto.}: measures a protocol handshake. \emph{Backup}: measures a
retained second mechanism rather than a chosen primary. \emph{Ops.}: carries
the measurement to gateway capacity or fleet recovery. \emph{Remedy}:
proposes and tests a change that removes a measured failure.}
\label{tab:related}
\footnotesize
\setlength{\tabcolsep}{3.5pt}
\begin{tabularx}{\linewidth}{@{}l>{\raggedright\arraybackslash}X>{\raggedright\arraybackslash}Xccccc@{}}
\toprule
Study & Focus & Target & Multi-impl. & Proto. & Backup & Ops. & Remedy \\
\midrule
Hanna et al.~\cite{hanna25}        & TLS/IoT & Pi, BLE/Wi-Fi & & \checkmark & & & \\
Kim et al.~\cite{hqcm4}            & HQC optim. & Cortex-M4 & \checkmark & & & & \\
MUTUALISM~\cite{mutualism}         & HQC optim. & Cortex-M4 & \checkmark & & & & \\
pqm4~\cite{pqm4}                   & primitives & Cortex-M4 & \checkmark & & & & \\
Paquin et al.~\cite{pqtls20}       & TLS & server & & \checkmark & & & \\
Sikeridis et al.~\cite{ndss20}     & TLS auth. & server & & \checkmark & & & \\
Tasopoulos et al.~\cite{tasopoulos22} & TLS & Cortex-M4 & & \checkmark & & & \\
Kampanakis, Childs-Klein~\cite{kampanakis24} & TLS, TCP window & server & & \checkmark & & & \\
Montenegro et al.~\cite{montenegro26} & TLS vs QUIC & server & & \checkmark & & & \\
Jang et al.~\cite{jang26tls} & HQC in TLS & x86-64 gateway & \checkmark & \checkmark & & & \\
\midrule
This work & fallback at the gateway & hosts, gateways & \checkmark & \checkmark & \checkmark & \checkmark & \checkmark \\
\bottomrule
\end{tabularx}
\end{table*}

\begin{table*}[t]
\centering
\caption{Position relative to work on overload and on keys established in
advance. \emph{Skip}: skips work for requests whose client has gone or whose
deadline has passed. \emph{Onset}: predicts when timeouts or a metastable
state begin. \emph{Terminator}: changes a TLS terminator and measures the
change. \emph{Prepared}: mixes a secret established earlier into later
handshakes. \emph{Switch}: studies a change of key exchange across a fleet.
(\checkmark): in part.}
\label{tab:related2}
\footnotesize
\setlength{\tabcolsep}{3.5pt}
\begin{tabularx}{\linewidth}{@{}l>{\raggedright\arraybackslash}Xccccc@{}}
\toprule
Work & Mechanism & Skip & Onset & Terminator & Prepared & Switch \\
\midrule
Isaacs, Alvaro et al.~\cite{isaacs25,formalmeta25} & retrying queues, Markov models & & \checkmark & & & \\
Breakwater~\cite{breakwater} & RPC overload control & \checkmark & & & & \\
Load shedding~\cite{amzshed} & drop requests past the client's timeout & \checkmark & & & & \\
HAProxy~\cite{haproxyso} & \texttt{SO\_ERROR} before the handshake & (\checkmark) & & (\checkmark) & & \\
RFC~8784, Rosenpass~\cite{rfc8784,rosenpass} & post-quantum keys mixed into IKEv2, WireGuard & & & & \checkmark & \\
RFC~9973, 9257, 9258~\cite{rfc9973,rfc9257,rfc9258} & external keys in TLS~1.3 & & & & \checkmark & \\
\midrule
This work & switch to HQC at a TLS gateway & \checkmark & \checkmark & \checkmark & \checkmark & \checkmark \\
\bottomrule
\end{tabularx}
\end{table*}

% =====================================================================
\section{Testbed and method}\label{sec:method}
% =====================================================================

Every result is labelled by the kind of evidence behind it:
\evd{S} implementation-verified sizes, \evd{A} analytical under stated
assumptions, \evd{H} measured on a general-purpose host, \evd{P} measured over
an emulated network path, and \evd{I} inference. No constrained client
device is measured here (a companion study measures them~\cite{part3}); the gateway
is measured on two bare-metal ARM machines as well.

\paragraph{Builds} Measurements use liboqs~0.16.0 at commit
\texttt{5a1a854b}~\cite{liboqs}, oqs-provider at commit
\texttt{b104f576}~\cite{oqsprovider}, the mlkem-native implementation of
ML-KEM~\cite{mlkemnative}, and HQC's upstream reference and AVX2 code at
commit \texttt{161cd4fd}, the commit liboqs vendors. TLS runs on
OpenSSL~3.5.8, which provides ML-KEM, ML-DSA and QUIC natively, with
oqs-provider contributing the HQC, BIKE and FrodoKEM groups; the gateways are
nginx~1.28.0 and HAProxy~3.2.0 built against it. Three configurations of the
KEMs are compared. \emph{As shipped} is the library's default, which supplies
vectorized ML-KEM but only reference HQC; \emph{portable} is reference C on
both sides; \emph{optimized} is mlkem-native's vectorized backend and HQC's
upstream AVX2 code. Every exchange checks that the two shared secrets match,
and the AVX2 HQC that runs inside TLS was rebuilt into liboqs and checked
against liboqs's known-answer hashes. Fault-injection, sanitizer and
measurement-order checks found no fault (Supplementary
Section~S1.2).

\paragraph{Hosts} X1 (Intel Xeon, one vCPU at \SI{2.10}{\giga\hertz}) carries
the primitive measurements; X2 and X3 (Intel Xeon, two vCPUs, AVX2 and
\texttt{PCLMULQDQ}) the ablation and the reference-against-AVX2 gateway
comparison; X4, a further host of the same kind, the terminator replication,
the audit and the generalization; X5 (Intel Xeon, two vCPUs at
\SI{2.30}{\giga\hertz}) the boundary bursts and the comparison of prepared
secrets; and V (Ubuntu~24.04 AArch64 virtual machine on an Apple M1~Pro,
with four vCPUs, or six or eight for the multi-core bursts) the emulated-link
and gateway measurements, the validation and multi-core bursts and the
terminator experiment. Pi, a Raspberry Pi~5 (four Cortex-A76 cores
at \SI{2.4}{\giga\hertz}, \SI{16}{\giga\byte}) running Raspberry Pi OS (Debian~13) on bare
metal with the performance governor, carries the comparison of remedies and
the experiments built on it. Mac, the Apple M1~Pro (six performance and two
efficiency cores) that also hosts V, ran on bare metal under macOS as the
gateway in two wired sessions and as the client machine in two others
(Section~\ref{sec:network}).
The kernels of X4 and X5 have no \texttt{netem}, so their bursts run without
added delay. Results
from different hosts are never divided by one another. Supplementary
Table~S1 lists which host produced each result.

\paragraph{Emulated links} Server and client run in separate network
namespaces joined by a virtual Ethernet pair, with \texttt{netem} for delay
and loss and a token-bucket filter beneath it for the rate, and a
purpose-built driver times each handshake from \texttt{connect} to
completion on a fresh connection. The profiles are an ideal LAN
(\SI{1}{\milli\second} one way), Wi-Fi (\SI{15}{\milli\second}, 0.5\,\%,
\SI{100}{\mega\bit\per\second}), a lossy edge link (\SI{80}{\milli\second},
5\,\%, \SI{1}{\mega\bit\per\second}) and cellular IoT
(\SI{200}{\milli\second}, 1\,\%, \SI{256}{\kilo\bit\per\second}). A
lowest-priority spin loop on each virtual CPU keeps timers on time; a
minimal handshake took within \SI{0.7}{\milli\second} of its due time on
every profile before any link measurement (Supplementary
Section~S1.3).

\begin{figure*}[t]
\centering
\includegraphics[width=\linewidth]{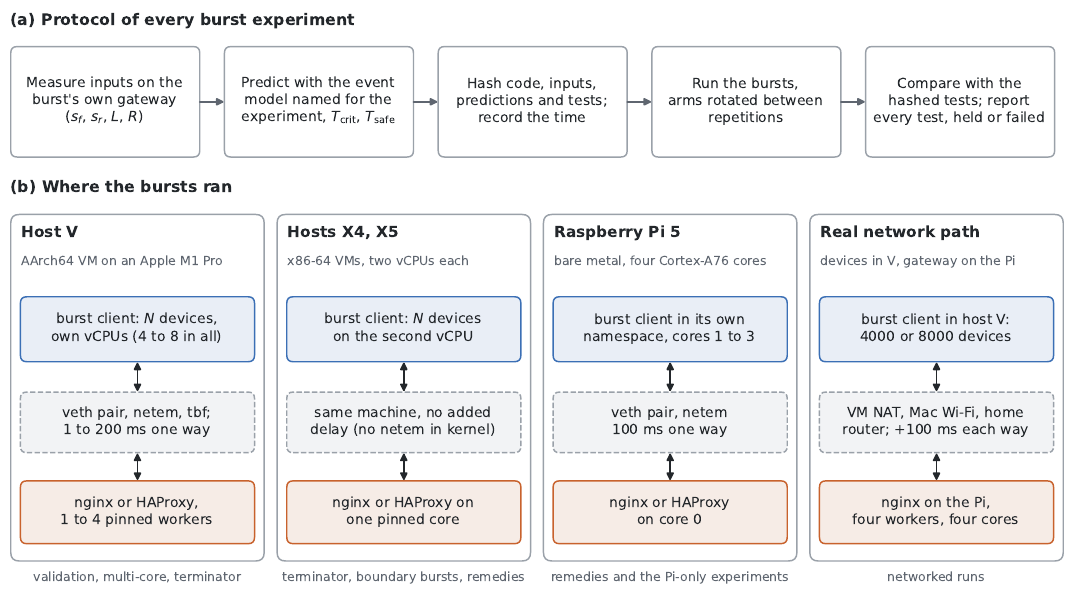}
\caption{The test-bed. (a) The protocol that every burst experiment follows,
with the hashes and times kept in the archive. (b) The four set-ups: host V
with emulated links, the x86-64 hosts X4 and X5 without added delay, the
Raspberry Pi~5 on bare metal with an emulated \SI{100}{\milli\second} link,
and the real path from devices in host V to the Pi's gateway through a NAT,
Wi-Fi and a home router (Section~\ref{sec:network}). The four wired sessions,
the Pi and the Mac joined by a cable with either as the gateway, are
described there. Blue: devices; dashed:
the path between them and the gateway; orange: the gateway.}
\label{fig:testbed}
\end{figure*}

\paragraph{Bursts and predictions fixed in advance} A burst is $N$ client threads, each
one device, whose first attempts are spread uniformly over a five-second
window. Each device offers ML-KEM-768 alone, is refused by a gateway that has
switched, and reconnects with the fallback; an attempt that does not complete
within the device's deadline $T$ is abandoned, and the device retries after a
jittered exponential backoff starting at \SI{5}{\second}, up to six attempts
in all, after which it counts as lost. The burst records
when each device completed and the server's CPU time. Every burst experiment
follows one protocol. A script first measures the inputs on the burst's own
gateway and link, apart from the bursts: the saturated handshake rate, the
CPU time of a refused attempt (from \num{4000} refusals driven alone), the
handshake time $L$ and the time $R$ for a device to learn of a refusal. A
prediction script turns those inputs into predictions with the frozen event
model of Section~\ref{sec:model-spec} (SHA-256 of the simulator unchanged
since the validation of Section~\ref{sec:model-val}); the partly prepared
fleets use an extension of it to two kinds of device, identical to it when no
device is prepared, with a fixed arrival order in one session, and the
HelloRetryRequest bursts use it under two readings, each named where it
appears; one later session tested in advance a two-visit model of that path
written after those bursts (Section~\ref{sec:refusal}). The number of seeds is given with
each experiment. The prediction code, the
inputs and the predictions are then hashed and the time recorded, and only
then do the bursts run, with the order of arms rotated from one repetition to
the next. The hashes and
times are in the archive. We made and kept these records ourselves, on the
day of each experiment, without a third-party timestamp, until the wired
sessions of Section~\ref{sec:network}, whose hashes an RFC~3161 authority
(freetsa.org) time-stamped before the first burst. The earlier records
document the workflow we followed; they do not independently establish when
the predictions were made. A time-stamp shows only that the hashed files
existed by that time; the logs and the archived scripts tie them to the run,
and neither replaces an independent replication. Figure~\ref{fig:testbed} summarises the protocol and
the four set-ups on which the bursts ran. Table~\ref{tab:ledger}, an inventory for audit rather than a pooled measure of
the model's accuracy, since its arms and criteria differ, lists every
pre-registered session that ran, with the tests stated before it, how many
held, and how close the frozen model came; failed tests and sessions in which
the model missed are reported alongside the others.

\begin{table*}[t]
\centering
\caption{Every pre-registered session that ran: its tests and how well the frozen event model predicted it. \emph{Tests}: pre-stated tests that held, of those stated (validity checks not counted; where held and failed fall short of those stated, the rest could not be evaluated by their own rule); for the terminator check the tests are the hashed rule for each arm. \emph{In band}: arms whose median 95\,\% point lay in the prediction's band, of the arms predicted. \emph{$|$err$|$}: median absolute error of those medians, per cent; \emph{Worst}: the largest signed error. \emph{Stamp}: hash time-stamped by a third party (RFC~3161) before the first burst. $^\dagger$Recovery measured among devices that came back and predicted as the mean over seeds (the other rows: whole fleet, and the median over seeds, except EX and E59, where it is the mean). Host V with eight ($^8$) or six ($^6$) vCPUs. Admission control, the correctness tests, mixed deadlines and Apache's threads are outside the model, so those sessions have no model fit. Where both prediction and measurement never brought 95\,\% back (HV, SC), the arm counts as in band by that agreement, not by an interval. Not listed: three starts stopped after their predictions were hashed (the first start of terminator session 3 during its first burst, because a stuck client loaded the host; the first start of PP after four bursts, because its inputs were wrong; NW2 after two bursts, at a timer check of the client VM), starts stopped before any prediction, sessions set aside (two early terminator sessions, the first wired session), and the held-out cases R3 and H0 to H7, whose code but not predictions was hashed (Supplementary Section~S40). Totals: 139 of 175 tests held and 34 failed; 144 of 169 arms in band.}
\label{tab:ledger}
\footnotesize
\begin{tabular}{@{}llrrrrlrrrl@{}}
\toprule
Session & Host & Sect. & Bursts & Tests & Failed & Which & In band & $|$err$|$ & Worst & Stamp \\
\midrule
Terminator check$^\dagger$ & V & S16 & 36 & 8/10 & 2 & 2 arms & 8/10 & 1.7 & -30.0 & no \\
Terminator check$^\dagger$ & X4 & S16 & 36 & 9/10 & 1 & 1 arm & 9/10 & 6.5 & -45.7 & no \\
Prepared keys, switch$^\dagger$ & V & S17 & 6 & -- & -- &  & 2/2 & 0.1 & -0.1 & no \\
One to four workers$^\dagger$ & V & S18 & 15 & -- & -- &  & 3/5 & 10.4 & -12.8 & no \\
Near the threshold$^\dagger$ & X5 & S21 & 50 & 3/5 & 2 & T1, T4 & 10/10 & 6.7 & +12.3 & no \\
Near the threshold$^\dagger$ & V & S21 & 50 & 1/5 & 4 & T1, T3, T4, T5 & 6/10 & 11.5 & +57.8 & no \\
Remedies compared$^\dagger$ & X5 & S23 & 20 & 3/3 & 0 &  & 3/3 & 1.8 & +5.6 & no \\
Remedies compared$^\dagger$ & V & S23 & 20 & 3/3 & 0 &  & 2/3 & 2.5 & +53.4 & no \\
Remedies compared$^\dagger$ & Pi & S23 & 20 & 3/3 & 0 &  & 3/3 & 1.2 & +7.7 & no \\
Silent departure$^\dagger$ & Pi & S24 & 20 & 4/4 & 0 &  & 4/4 & 3.5 & -7.4 & no \\
Partial preparation$^\dagger$ & Pi & S25 & 25 & 2/3 & 1 & E1 & 5/5 & 0.8 & +4.2 & no \\
Hybrid groups$^\dagger$ & Pi & S26 & 10 & 3/3 & 0 &  & 2/2 & 1.2 & -2.4 & no \\
Checks in OpenSSL, HAProxy$^\dagger$ & Pi & S27 & 25 & 3/3 & 0 &  & 5/5 & 1.2 & -8.8 & no \\
HQC offered at once & Pi & S29 & 30 & 4/4 & 0 &  & 6/6 & 0.8 & -1.2 & no \\
HelloRetryRequest & Pi & S30 & 25 & 2/4 & 2 & R1, R2 & 3/5 & 11.5 & -67.5 & no \\
Mis-sized stagger & Pi & S31 & 25 & 3/4 & 1 & C3 & 4/5 & 3.4 & -46.4 & no \\
Wasted work in nginx & Pi & S32 & 10 & 3/3 & 0 &  & 2/2 & 0.5 & -0.7 & no \\
Two and four cores & V$^8$ & S33 & 20 & 2/3 & 1 & M2 & 0/4 & 27.6 & +37.8 & no \\
SLH-DSA certificate & Pi & S34 & 20 & 3/3 & 0 &  & 4/4 & 0.3 & -0.5 & no \\
Key store and tickets & Pi & S35 & 15 & 4/4 & 0 &  & 3/3 & 0.0 & +0.0 & no \\
Two cores, first set & V$^6$ & S36 & 10 & 1/3 & 2 & M1, M2 & 0/2 & 32.2 & +47.2 & no \\
Two cores, second set & V$^6$ & S36 & 10 & 3/3 & 0 &  & 2/2 & 8.1 & +15.5 & no \\
ML-DSA, SLH-DSA prepared & Pi & S37 & 20 & 4/4 & 0 &  & 4/4 & 0.1 & -5.1 & no \\
Router path, 8000 devices & Pi/V & S38 & 15 & 2/4 & 2 & Z1, Z2 & 1/3 & 11.7 & +30.1 & no \\
Router path, 4000 devices & Pi/V & S39 & 11 & 1/4 & 2 & Z1, Z4 & 3/3 & 3.4 & +4.5 & no \\
Direct cable, Pi gateway & Pi/Mac & S41 & 57 & 8/11 & 3 & X1, Y1, Y6 & 10/14 & 5.0 & +13.6 & yes \\
Direct cable, Mac gateway & Mac/Pi & S41 & 15 & 2/3 & 1 & G2 & 3/3 & 1.1 & -10.2 & yes \\
Direct cable, follow-up & Pi/Mac & S41 & 25 & 6/6 & 0 &  & 7/7 & 0.8 & -2.0 & yes \\
Mac gateway, follow-up & Mac/Pi & S41 & 16 & 3/4 & 1 & M2 & 4/4 & 1.3 & -1.7 & yes \\
Provider fix & Pi & S42 & 30 & 4/4 & 0 &  & 6/6 & 3.0 & -8.9 & yes \\
Two-visit model, in advance & Pi & S43 & 25 & 2/3 & 1 & V3 & 5/5 & 1.2 & -6.5 & yes \\
Admission, wrong capacity & Pi & S44 & 50 & 1/3 & 2 & A1, A2 & -- & -- & -- & yes \\
Admission, no capacity figure & Pi & S49 & 20 & 3/5 & 2 & Q2, Q4 & 2/2 & 1.1 & -1.5 & yes \\
Clients already connected & Pi & S48 & 20 & 4/4 & 0 &  & 3/3 & 0.0 & -1.7 & yes \\
Clustered preparation & Pi & S50 & 25 & 3/3 & 0 &  & 5/5 & 1.1 & -2.0 & yes \\
Policy and correctness & Pi & S51 & 2 & 5/7 & 1 & L1 & -- & -- & -- & yes \\
Half-close, rerun & Pi & S51 & 0 & 0/1 & 1 & H1 & -- & -- & -- & yes \\
Credential edge cases & Pi & S51 & 0 & 6/6 & 0 &  & -- & -- & -- & yes \\
Check until the ServerHello & Pi & S47 & 15 & 5/5 & 0 &  & -- & -- & -- & yes \\
Switch on the policy build & Pi & S46 & 20 & 4/4 & 0 &  & 4/4 & 0.0 & -2.0 & yes \\
Admission, matched backlog & Pi & S45 & 15 & 2/4 & 2 & A1, A2 & -- & -- & -- & yes \\
Mixed deadlines & Pi & S52 & 20 & 3/3 & 0 &  & -- & -- & -- & yes \\
Apache httpd & Pi & S53 & 10 & 2/2 & 0 &  & -- & -- & -- & yes \\
Prepared switch, 59 times & Pi & S54 & 59 & 2/2 & 0 &  & 1/1 & 0.0 & +0.0 & yes \\
\bottomrule
\end{tabular}
\end{table*}

\paragraph{Excluded sessions} Host V is a virtual machine on a laptop, so
what else the laptop does reaches the measurements; its load was logged
every ten seconds. Sessions that stopped at their input gate before any
prediction, that the host disturbed (the laptop sleeping, a build running
beside the bursts, a stuck process), that were started twice by mistake or
that measured the wrong inputs are excluded from the analysis; the supplement
and the archive give the data of each and the reason. The host-V terminator
results, for instance, come from one session run in one sitting on mains
power with nothing else on the virtual machine.

% =====================================================================
\section{What a switch costs the gateway}\label{sec:cost}
% =====================================================================

This section condenses the measurement base the rest of the paper builds on;
the supplement gives the full tables, the ablation, the packet captures and
the profiles.

\subsection{The implementation sets the cost}\label{sec:compute}\label{sec:capacity}

The fallback is larger than the primary in bytes at every category: HQC-128
exchanges \num{6674} bytes of public key and ciphertext against \num{1568}
for ML-KEM-512, and \num{21658} against \num{3136} at category~5 \evd{S}. In
computation the ratio depends on which implementations are compared: the
same pair of mechanisms on the same host differs by 462, 110 or 9.3 times at
category~1 (Supplementary Table~S33). liboqs~0.16.0 as shipped
builds vectorized ML-KEM but only HQC's reference code, and that default
configuration is what runs inside TLS here.

\begin{figure*}[t]
\centering
\includegraphics[width=\linewidth]{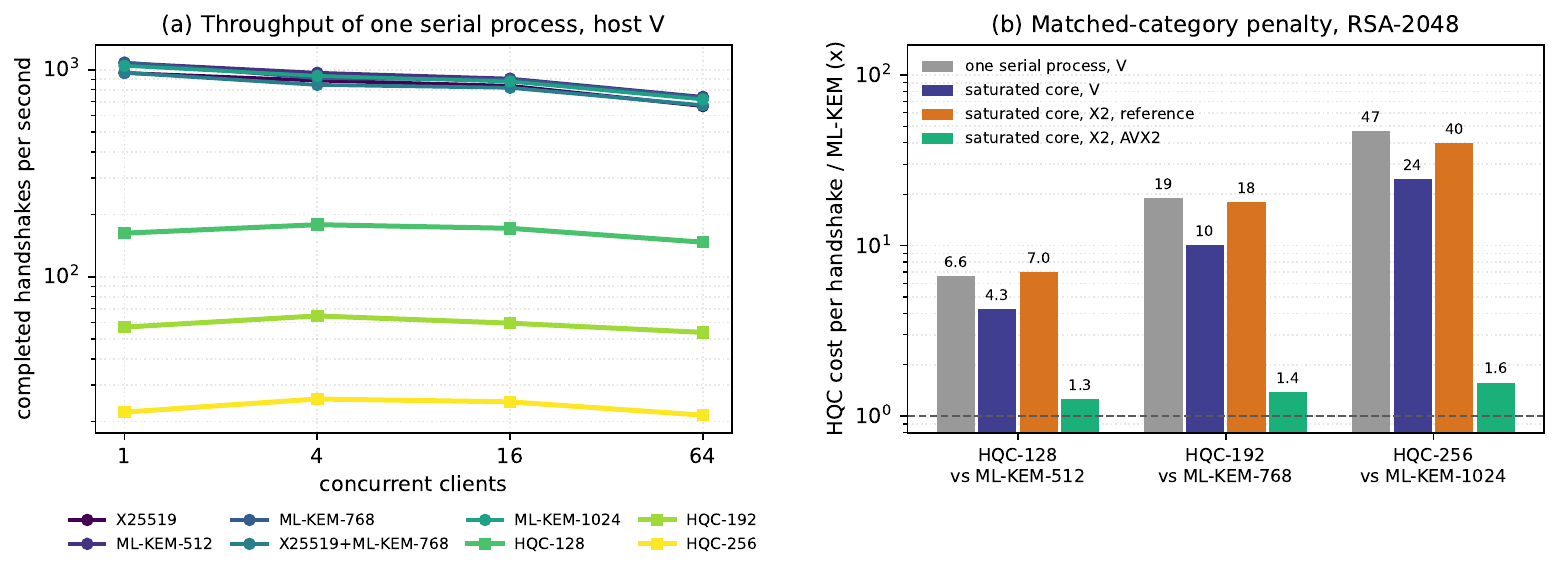}
\caption{Gateway capacity. (a) Completed handshakes per second of one serial
\texttt{s\_server} process against offered concurrency, host V, log scale; the
five non-HQC groups lie together near \num{1000}. (b) The matched-category
penalty, HQC's cost per handshake over ML-KEM's, measured four ways under
RSA-2048: one serial process and a saturated core on host V with the
reference code (completion-rate ratios), and a saturated core on host X2 with
the reference and the AVX2 code (ratios of server CPU time per handshake).
The serial figures overstate what a gateway loses; the saturated-core figures
are the ones to provision by \evd{H}.}
\label{fig:capacity}
\end{figure*}

The same dependence decides what a gateway loses. With an RSA-2048
certificate, a saturated core on host V completes \num{1248}, \num{1183} and
\num{1227} ML-KEM handshakes per second at categories 1, 3 and 5 against
\num{293}, \num{118} and \num{50.3} HQC ones, a penalty of 4.3, 10.0 and 24.4
times (Figure~\ref{fig:capacity}; Supplementary
Section~S6). Table~\ref{tab:avx2}
separates the implementation from the rest of the handshake on host X2. The
server spends 7.0 to \SI{49.5}{\milli\second} more per HQC handshake than per
ML-KEM one with the reference code and 0.24 to \SI{0.79}{\milli\second} more
with the AVX2 code, under any of three certificates; behind RSA-2048 a busy
core loses a factor of 7.0 to 39.9 or of 1.27 to 1.58 \evd{H}. The ratio
depends on everything else the handshake does: behind the cheaper ECDSA
certificate the same increments become factors of 15 to 85 with the
reference code. The absolute increment, not the ratio, is therefore the
quantity to provision by. The liboqs version we evaluated builds only HQC's
reference code on AArch64, so ARM gateways built from it pay the reference
cost.

\begin{table*}[t]
\centering
\caption{What the fallback costs a busy gateway core with HQC's reference code (REF) and HQC's upstream AVX2 implementation (AVX, commit \texttt{161cd4fd}), for three server certificates, all on host X2 \evd{H}. Four \texttt{s\_server} processes share core~0; the clients, on the other core, always use the AVX2 build. \emph{ML-KEM}: server CPU time per handshake for ML-KEM-512, 768 and 1024. $\Delta$: the HQC set's CPU time minus that of the ML-KEM set of its category; $\times$: their ratio, which a saturated core's capacity follows. With RSA-2048 and ML-DSA-44 the server core was 91 to 99\,\% busy; with ECDSA the clients' core limited the ML-KEM and AVX2 cells to 65 to 76\,\%, so those ratios are of CPU time only. Medians of three runs; \num{641520} handshakes, none failed.}
\label{tab:avx2}
\small
\setlength{\tabcolsep}{4pt}
\begin{tabular}{llrrrrrrr}
\toprule
 & & & \multicolumn{2}{c}{Category 1} & \multicolumn{2}{c}{Category 3} & \multicolumn{2}{c}{Category 5} \\
\cmidrule(lr){4-5}\cmidrule(lr){6-7}\cmidrule(lr){8-9}
Certificate & Build & ML-KEM (ms) & $\Delta$ (ms) & $\times$ & $\Delta$ (ms) & $\times$ & $\Delta$ (ms) & $\times$ \\
\midrule
ECDSA P-256 & REF & 0.51--0.59 & 7.07 & 14.92 & 20.45 & 37.85 & 49.47 & 84.56 \\
 & AVX & 0.54--0.57 & 0.25 & 1.46 & 0.44 & 1.77 & 0.79 & 2.38 \\
\addlinespace
ML-DSA-44 & REF & 1.40--1.44 & 7.04 & 6.02 & 20.27 & 15.48 & 49.09 & 35.21 \\
 & AVX & 1.38--1.47 & 0.24 & 1.17 & 0.39 & 1.28 & 0.66 & 1.45 \\
\addlinespace
RSA-2048 & REF & 1.18--1.26 & 7.05 & 6.96 & 20.67 & 18.04 & 49.25 & 39.93 \\
 & AVX & 1.18--1.26 & 0.31 & 1.27 & 0.46 & 1.38 & 0.72 & 1.58 \\
\bottomrule
\end{tabular}
\end{table*}

\subsection{A needless key generation in every KEM group}\label{sec:audit}

Part of the reference-code cost is waste. The server's CPU per HQC handshake
exceeds ML-KEM's by 1.6 times one HQC encapsulation at every parameter set,
although the protocol needs one. Probes on liboqs's KEM entry points and the
source show why: before it encapsulates, OpenSSL asks the provider for a key
object of the negotiated group, and oqs-provider (\texttt{oqsx\_gen} at commit
\texttt{b104f576}) answers by generating a full key pair, which the client's
share then overwrites~\cite{oqsissue}. An audit on host X4 with a preloaded
call counter found the same in every KEM group the provider serves, HQC,
BIKE, FrodoKEM and their hybrids with X25519 or P-256
(Table~\ref{tab:audit}). A patch of about twenty lines removes it from the
plain groups and with it 27 to \SI{35}{\percent} of the server's CPU for HQC
and up to \SI{48}{\percent} for BIKE; the hybrids need a second change.
OpenSSL's own groups make no such call, and by source inspection neither do
AWS-LC and wolfSSL. The waste belongs to one widely used integration path,
not to TLS or to any KEM, and a gateway running the reference code should run
a provider without it.

\begin{table*}[t]
\centering
\caption{Server-side work per TLS~1.3 handshake for every KEM group oqs-provider \texttt{b104f576} serves on host X4 (liboqs~0.16.0, all algorithms, default optimisation; RSA-2048; four \texttt{s\_server} processes on one core; medians of three runs). \emph{Key pairs}: liboqs key generations the server performs per handshake, stock provider and with the key-generation patch; the protocol needs none. \emph{CPU}: server CPU time per handshake; \emph{Saved}: share of it the patch removes, negative where it rose within run-to-run noise. BIKE-L1 is absent because the provider disables it for TLS \evd{H}.}
\label{tab:audit}
\small
\setlength{\tabcolsep}{4pt}
\begin{tabular}{lrrrrr}
\toprule
 & \multicolumn{2}{c}{Key pairs per handshake} & \multicolumn{2}{c}{CPU (ms)} & Saved \\
\cmidrule(lr){2-3}\cmidrule(lr){4-5}
Group & stock & patched & stock & patched & (\%) \\
\midrule
ML-KEM-768 (OpenSSL) & 0.00 & 0.00 & \num{0.92} & \num{0.90} & 3 \\
X25519MLKEM768 (OpenSSL) & 0.00 & 0.00 & \num{1.01} & \num{1.01} & 0 \\
\midrule
HQC-128 & 1.00 & 0.00 & \num{6.92} & \num{5.03} & 27 \\
HQC-192 & 1.00 & 0.00 & \num{17.70} & \num{12.00} & 32 \\
HQC-256 & 1.00 & 0.00 & \num{40.85} & \num{26.60} & 35 \\
BIKE-L3 & 1.00 & 0.00 & \num{2.83} & \num{1.83} & 35 \\
BIKE-L5 & 1.00 & 0.00 & \num{4.00} & \num{2.09} & 48 \\
FrodoKEM-640-AES & 1.00 & 0.00 & \num{2.52} & \num{2.11} & 16 \\
FrodoKEM-976-AES & 1.00 & 0.00 & \num{3.29} & \num{2.58} & 22 \\
FrodoKEM-1344-AES & 1.00 & 0.00 & \num{4.42} & \num{3.58} & 19 \\
eFrodoKEM-640-AES & 1.00 & 0.00 & \num{2.39} & \num{2.20} & 8 \\
\midrule
X25519 + HQC-128 & 1.00 & 1.00 & \num{6.67} & \num{6.76} & $-$1 \\
P-256 + HQC-128 & 1.00 & 1.00 & \num{8.64} & \num{8.82} & $-$2 \\
X25519 + FrodoKEM-640-AES & 1.00 & 1.00 & \num{2.57} & \num{2.51} & 2 \\
X25519 + ML-KEM-512 & 1.00 & 1.00 & \num{1.69} & \num{1.66} & 2 \\
P-256 + ML-KEM-512 & 1.00 & 1.00 & \num{3.27} & \num{3.24} & 1 \\
\bottomrule
\end{tabular}
\end{table*}

Does fixing the provider make the collapse go away? On the Pi, with
predictions and tests hashed and time-stamped before the bursts
(Supplementary Section~S42), the fix raised one core's HQC-192
capacity from 41.0 to 56.5 handshakes per second. At the deadline of the
earlier Pi runs, \SI{12.8}{\second}, stock nginx brought 95\,\% of
\num{2000} devices back in \SI{91.4}{\second} with the fix against
\SI{264.1}{\second} without it, and the connection-state check below still
cut that to \SI{37.4}{\second}. At the same depth below the fixed provider's
own $T_{\mathrm{crit}}$, \SI{8.7}{\second}, stock nginx took
\SI{143.9}{\second} and the check \SI{43.6}{\second}. All four pre-stated
tests held, and every median lay in its band, within \SI{9}{\percent} of
its prediction. The fix shrinks the work behind a collapse; it does not remove
the collapse, which simply starts at a shorter deadline.

\subsection{Inside the handshake}\label{sec:transport}

On emulated links the fallback costs its computation and its bytes: the
difference between an HQC-128 and an ML-KEM-768 handshake matched a
prediction from the extra computation and serialization to within
\SI{1.2}{\milli\second} in six of nine cells, and reached
\SIrange{147}{153}{\milli\second} on the cellular profile \evd{P}. TCP's
initial window~\cite{rfc6928,kampanakis24} and the bottleneck buffer break
that rule in ways packet captures locate (Supplementary
Section~S10). QUIC changes the picture in two ways
(Table~\ref{tab:quic}). On the cellular link behind RSA-2048 it saves the
TCP handshake's round trip, 343 of the \SI{832}{\milli\second} an ML-KEM-768
handshake takes, but it does not make the fallback cheaper there: HQC-128 added 150 and \SI{148}{\milli\second} over QUIC and TCP. Behind
ML-DSA-65 the primary already waits for the anti-amplification
allowance~\cite{rfc9000}, so HQC's larger ClientHello buys the server most of
what its larger flight needs~\cite{kempf24}, and the
fallback cost \SI{75}{\milli\second} against \SI{152}{} over TCP. At
category~5 the advantage is gone, \num{1997} against \SI{1869}{\milli\second},
consistent with QUIC's smaller initial window having to carry a flight of
about \num{23500} bytes (Supplementary Section~S13).

\begin{table*}[t]
\centering
\caption{The fallback over TCP and over QUIC: median handshake time in milliseconds (40 per cell, zero loss, OpenSSL~3.5.8's QUIC stack, host V), and the fallback's increment over ML-KEM-768 under the same certificate and transport. TCP times run from \texttt{connect}, so they include the TCP handshake; QUIC times include its one round trip. Cellular: \SI{200}{\milli\second} one way, \SI{256}{\kilo\bit\per\second}. The Wi-Fi cells are in Supplementary Table~S37 \evd{P}.}
\label{tab:quic}
\footnotesize
\setlength{\tabcolsep}{2.4pt}
\begin{tabular}{lllrrrrrrr}
\toprule
 & & & \multicolumn{4}{c}{Handshake (ms)} & \multicolumn{3}{c}{Fallback increment (ms)} \\
\cmidrule(lr){4-7}\cmidrule(lr){8-10}
Link & Certificate & Transport & ML-KEM-768 & HQC-128 & HQC-192 & HQC-256 & HQC-128 & HQC-192 & HQC-256 \\
\midrule
LAN & RSA-2048 & TCP & \num{5.4} & \num{11.6} & \num{27.1} & \num{57.6} & $+$\num{6.2} & $+$\num{21.7} & $+$\num{52.2} \\
LAN & RSA-2048 & QUIC & \num{3.4} & \num{11.0} & \num{24.4} & \num{57.0} & $+$\num{7.6} & $+$\num{21.0} & $+$\num{53.6} \\
\addlinespace
LAN & ML-DSA-65 & TCP & \num{5.6} & \num{11.7} & \num{27.1} & \num{61.8} & $+$\num{6.1} & $+$\num{21.5} & $+$\num{56.2} \\
LAN & ML-DSA-65 & QUIC & \num{5.6} & \num{12.9} & \num{28.5} & \num{68.6} & $+$\num{7.3} & $+$\num{22.8} & $+$\num{62.9} \\
\addlinespace
Cellular & RSA-2048 & TCP & \num{832} & \num{980} & \num{1208} & \num{1862} & $+$\num{148} & $+$\num{376} & $+$\num{1030} \\
Cellular & RSA-2048 & QUIC & \num{489} & \num{639} & \num{1038} & \num{1376} & $+$\num{150} & $+$\num{549} & $+$\num{887} \\
\addlinespace
Cellular & ML-DSA-65 & TCP & \num{1087} & \num{1239} & \num{1463} & \num{1869} & $+$\num{152} & $+$\num{376} & $+$\num{782} \\
Cellular & ML-DSA-65 & QUIC & \num{943} & \num{1018} & \num{1287} & \num{1997} & $+$\num{75} & $+$\num{344} & $+$\num{1055} \\
\bottomrule
\end{tabular}
\end{table*}

A device can reach the fallback in two ways when the gateway refuses the
primary. If it lists both groups but sends a key share only for ML-KEM-768,
the gateway answers with a HelloRetryRequest; if it offers ML-KEM-768 alone,
it is refused and must reconnect. On the cellular profile learning of the
refusal takes $R = \SI{804}{\milli\second}$ and the HelloRetryRequest adds
$H = \SI{397}{\milli\second}$. The two differ in what an attacker can do.
Both ClientHellos and the HelloRetryRequest enter the authenticated
transcript~\cite{rfc8446}, whereas a client that reconnects on failure can be
pushed onto the fallback by an attacker who drops its primary attempts, the
downgrade for which TLS once needed a signalling cipher suite~\cite{rfc7507}.
A refused device should therefore move to the fallback only after checking
an authenticated instruction, such as a signed policy it holds or fetches,
not merely because its primary failed, and a switch should rotate the
gateway's ticket keys, since tickets issued under ML-KEM inherit its
security.

% =====================================================================
\section{When a fleet failover collapses}\label{sec:failover}
% =====================================================================

\begin{figure*}[t]
\centering
\includegraphics[width=\linewidth]{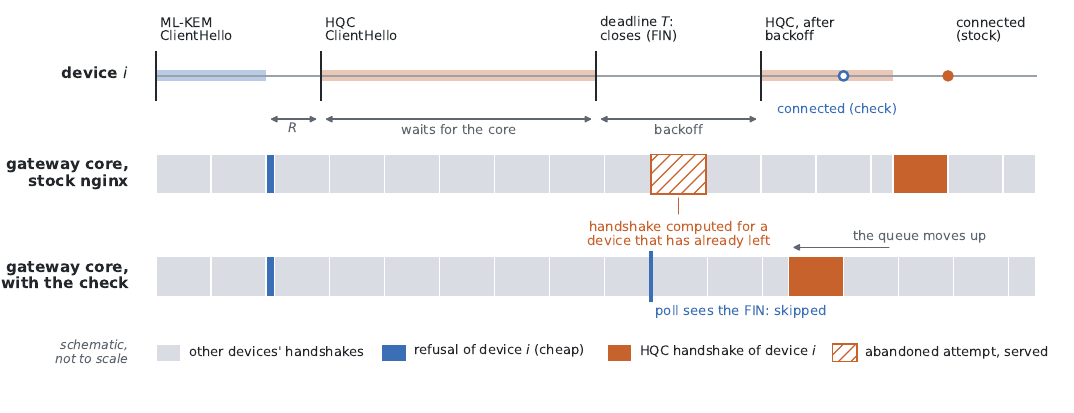}
\caption{One device during a reactive switch and the gateway core that serves
it (schematic, not to scale). The device is refused, learns of it after $R$,
reconnects with HQC and waits in the core's queue; when its deadline $T$
passes it closes the connection and backs off. Stock nginx later computes the
abandoned handshake for nobody (hatched), which delays every device behind
it. With the check of Section~\ref{sec:terminator} the gateway sees the FIN
before it computes, skips the attempt, and the queue moves up.}
\label{fig:mechanism}
\end{figure*}

A directive arrives, the primary is to be abandoned, and a population of
devices must re-establish on the fallback. How long until the fleet is back,
and when does the gateway tip into a backlog that its own retries sustain? We state an event
model, test it against real reconnection bursts predicted in advance, derive
the threshold at which devices start abandoning attempts, test the model
across cores, and then use it. Figure~\ref{fig:mechanism} shows the
mechanism for one device: a refused first attempt, a fallback that waits for
the core longer than the device's deadline, and a gateway that computes the
abandoned handshake anyway unless it checks first.

\subsection{The model}\label{sec:model-spec}

A fleet of $N$ devices loses its sessions together. Device $i$ makes its first
attempt at $a_i$, drawn uniformly from $[0, W)$. $S$ identical gateway cores
serve one handshake at a time. Under \emph{shared} dispatch they take attempts
from one first-come-first-served queue; under \emph{split} dispatch, which is
what nginx workers with \texttt{reuseport} do, every attempt, retries
included, goes to a core at random and each core serves its own queue in
order. The two coincide on one core. The analysis of
Section~\ref{sec:threshold} and the scenarios of Section~\ref{sec:migration}
use shared dispatch; every prediction for bursts on several nginx workers
uses split dispatch.
Four measured quantities drive it: $s_f$, the core time one fallback
handshake occupies, the inverse of the saturated per-core rate; $s_r$, the
core time a refused primary attempt occupies, measured on nginx at 0.025 to
\SI{0.045}{\milli\second}; $L$, the wall time of one fallback handshake on
the device's link from the start of service; and $R$ and $H$ as above. On the
reconnection path an attempt that reaches a core owing a refusal holds it for
$s_r$, and the device joins the queue again at service start plus $R$,
offering the fallback, which holds a core for $s_f$ and completes at service
start plus $L$. On the HelloRetryRequest path one attempt holds a core for
$d = s_r + s_f$ and completes at service start plus $L + H$; a real gateway
sees the second ClientHello as a second visit, a round trip later, and
Section~\ref{sec:refusal} tests what that changes. A device abandons
an attempt that cannot complete within $T$ seconds of joining the queue and
returns after $b\,\beta^{k-1}(1 + jU)$ seconds, where $k$ counts its timeouts
so far and $U$ is uniform on $[-1, 1]$. The model has two rules for an abandoned
attempt: \emph{served}, the gateway does not learn that the device has left
and still performs the handshake, and \emph{dropped}, the gateway skips it at
no cost.

For a quantile $q$, let $k = \lceil qN\rceil$, let $a_{(k)}$ be the $k$-th
smallest first-attempt time of a realisation and $t_{(k)}$ its $k$-th
completion. Every completion follows its service start by the same constant,
so the first $k$ devices to complete are the first $k$ to start their
completing service. A device learns of the switch either from its refusal,
$R$ after the refusal's service starts, or, if the refused attempt times out
unserved, from that timeout, $T$ after it joined; either way it completes no
earlier than $a_i + \min(R, T) + L$.
Hence, in every realisation, on the reconnection path
\begin{equation}\label{eq:bound}
\begin{aligned}
  t_{(k)} \;\ge\; \max\Big( & \frac{k s_f + (k-m_r)\,s_r}{S} - s_f + L,\\
                            & a_{(k)} + \min(R, T) + L \Big),
\end{aligned}
\end{equation}
where $m_r$ is the number of the first $k$ devices to complete whose refused
attempt timed out before it was served, and so cost no $s_r$; on the
HelloRetryRequest path
$t_{(k)} \ge \max(kd/S - d + L + H,\; a_{(k)} + L + H)$. The bound holds
under every deadline and abandoned-work rule, since those only add work or
delay; \num{21513} checks on small random fleets found no violation.
Replacing $a_{(k)}$ by its expectation $kW/(N+1)$ gives the expected-arrival
form used for provisioning. The base case is \num{10000} devices,
$W = \SI{5}{\second}$, $S=4$, $T = \SI{30}{\second}$ and jittered exponential
backoff with $b = \SI{5}{\second}$, $\beta = 2$, $j = 0.5$, each device on its own
cellular link \evd{A}.

\subsection{Validation against held-out bursts}\label{sec:model-val}

The validation used nginx~1.28.0 on host V with one pinned worker per core
(Table~\ref{tab:burst}). Four calibration cases are the bursts
the model was developed against. For nine held-out cases the prediction code
was hashed before the bursts ran, and they varied what calibration had held
constant: one-way delays of 100 and \SI{200}{\milli\second}, \num{1500} and
\num{2500} devices, an RSA-4096 certificate, one or two cores, and deadlines
of 30 down to \SI{2.5}{\second}. Seven of the nine were predicted within
\SI{4}{\percent} at the 95th percentile. The other two, one-core HQC-192
herds with 3 and \SI{4}{\second} deadlines, were predicted 35 and
\SI{46}{\percent} short (20.7 against 32.1 and 18.8 against
\SI{35.1}{\second}), and they did not reproduce from burst to burst: two of their six bursts finished near the prediction, and four took
32 to \SI{36}{\second} with \num{1300} to \num{1800} timeouts. This is a
metastable failure~\cite{bronson21}: abandoned attempts still take gateway
time, which lengthens the queue, which makes more attempts miss their
deadlines. Under the \emph{served} rule the model has the same two states;
under the \emph{dropped} rule it did not collapse in these cases. Two questions follow: where
the threshold lies, and whether a real gateway can be made to follow the
\emph{dropped} rule.

\begin{table*}[t]\centering\footnotesize
\caption{The failover model against real reconnection bursts on nginx~1.28.0, host V. \emph{Calibration}: bursts whose inputs were measured in the same session and against which the model was developed; the model charges the refused attempt as one primary handshake. \emph{Held out}: cases that differ in delay, load, core count and timeout, predicted from inputs measured apart from the bursts by code fixed and hashed before the first of them ran (H5 to H7 were defined after H0 to H4 and predicted with the same code), with the refused attempt's measured CPU, per-attempt deadlines and abandoned attempts still served (Section~\ref{sec:model-val}). \emph{Setup}: one-way delay (ms), nginx workers (one core each), attempt deadline (s; --: none). Bursts per case: five for H0 to H4, three for every other case; with the serial \texttt{s\_server} case R2s (Section~\ref{sec:model-val}) and one R2s run discarded because the port was still held by the preceding case (300 devices, three bursts each), the bursts total \num{90600} clients. Seconds to 50, 95 and 99\,\% of devices re-established: measured, median over bursts with the range of the 95\,\% point; model, mean over seeds with the 5th to 95th percentile of the 95\,\% point across seeds (calibration: range over 20 seeds). \emph{Err.}: model mean minus measured median at 95\,\%. \emph{T/o}: attempts that timed out, median per burst, measured and modelled \evd{P}\evd{A}.}\label{tab:burst}
\setlength{\tabcolsep}{2pt}
\begin{tabular}{llrrrrr}\toprule
Case & Setup & Devices & Measured & Model & Err. & T/o \\
\midrule
\multicolumn{7}{l}{\emph{Calibration}} \\
C1: 768 only & 200/1/-- & \num{1500} & 3.3/5.5/5.7 [5.5--5.6] & 3.3/5.6/5.8 [5.5--5.6] & 0.0 & 0/0 \\
C2: 768 $\to$ HQC-128 & 200/1/-- & \num{1500} & 4.2/6.5/6.7 [6.5--6.6] & 4.8/7.4/7.6 [7.3--7.4] & 0.8 & 0/0 \\
C3: 768 $\to$ HQC-192 & 200/1/-- & \num{600} & 4.6/7.3/7.5 [7.1--7.3] & 4.5/7.0/7.2 [7.0--7.1] & -0.3 & 0/0 \\
C4: 1024 $\to$ HQC-256 & 200/1/-- & \num{1500} & 20.7/37.9/39.3 [36.0--38.0] & 21.3/37.7/39.1 [37.7--37.7] & -0.2 & 0/0 \\
\midrule
\multicolumn{7}{l}{\emph{Held out}} \\
R3: 768 $\to$ HQC-192 & 200/1/-- & \num{1500} & 9.3/16.1/16.7 [16.1--16.2] & 9.2/16.0/16.6 [16.0--16.0] & -0.1 & 0/0 \\
H0: 1024 $\to$ HQC-256 & 200/1/30 & \num{1500} & 19.9/35.7/37.1 [35.3--36.2] & 20.2/36.5/37.9 [36.5--36.5] & 0.8 & 0/0 \\
H1: 768 $\to$ HQC-128 & 100/1/30 & \num{2500} & 5.7/10.0/10.4 [10.0--10.2] & 5.7/10.2/10.5 [10.2--10.2] & 0.1 & 0/0 \\
H2: 768 $\to$ HQC-192 & 100/1/8 & \num{1500} & 8.4/15.1/15.6 [15.0--15.1] & 8.4/15.1/15.7 [15.1--15.1] & 0.1 & 0/0 \\
H3: 768 $\to$ HQC-128 & 100/2/30 & \num{2500} & 5.5/9.8/10.3 [9.8--9.9] & 5.8/10.2/10.7 [10.2--10.2] & 0.4 & 0/0 \\
H4: 768 $\to$ HQC-128 & 100/2/6 & \num{2500} & 5.5/9.8/10.3 [9.7--9.9] & 5.7/10.2/10.6 [10.2--10.2] & 0.3 & 0/0 \\
H5: 768 $\to$ HQC-192 & 100/1/3 & \num{1500} & 8.7/32.1/34.3 [18.3--32.1] & 9.1/20.7/22.4 [18.2--31.9] & -11.4 & 1309/844 \\
H6: 768 $\to$ HQC-192 & 100/1/4 & \num{1500} & 25.8/35.1/37.6 [20.2--35.8] & 7.9/18.8/19.6 [18.5--19.3] & -16.3 & 1637/466 \\
H7: 768 $\to$ HQC-128 & 100/2/2.5 & \num{2500} & 5.8/15.8/16.9 [15.8--15.8] & 6.1/15.9/17.0 [15.7--16.0] & 0.1 & 811/1020 \\
\bottomrule\end{tabular}\end{table*}

% =====================================================================
\subsection{When does a switch start to time out?}\label{sec:threshold}
% =====================================================================

The bound of Eq.~(\ref{eq:bound}) says how fast a fleet can come back; it does
not say when devices start abandoning attempts, which is what turns a slow
recovery into a collapse. A fluid model of the queue answers that in a form
an operator can compute.

\paragraph{An estimate and a sufficient condition} On the reconnection path every device
joins the gateway's queue twice: first with the primary, which the gateway
refuses at a cost of $s_r$, and again, $R$ later, with the fallback, which
costs $s_f$. Let first attempts arrive at the constant rate $N/W$ and let
$V(t)$ be the work per core ahead of a new arrival. A refused attempt that
joins at time $a$ waits $V(a)$, so the fallback of device $a$ joins at
$a + V(a) + R$. If the queue grows linearly, $V(t) = (u-1)(t-R)$, refusals
leave the queue at rate $N/(Wu)$, so do the fallbacks that follow them, and
consistency requires
\begin{equation}\label{eq:u}
  u \;=\; \sigma + \frac{\rho}{u},
  \qquad \rho = \frac{N s_f}{S W},\quad \sigma = \frac{N s_r}{S W},
\end{equation}
that is $u = \tfrac12\big(\sigma + \sqrt{\sigma^2 + 4\rho}\big)$, close to
$\sqrt{\rho}$ because refusals cost almost nothing. On this linear solution
the refused attempts pace the fallbacks, and a herd that loads each core
$\rho$ times over adds work at the rate $\sqrt{\rho}-1$, not $\rho-1$; the
peak wait still grows with the load, because the queue grows for longer.
The last fallback would join at $u(W-R) + 2R$ and wait
$V_{\mathrm{fix}} = (u-1)\big(u(W-R)+R\big)$, which gives the estimate
\begin{equation}\label{eq:tcrit}
  T_{\mathrm{crit}} \;=\; \max\big(L + V_{\mathrm{fix}},\; R + (u-1)(W-R)\big)
\end{equation}
for the deadline below which devices start to time out. It applies for
$R \le W/2$ and $u > 1$, and $T_{\mathrm{crit}} = \max(L,R)$ when $u \le 1$.
When a refusal takes longer than half the arrival window, the first, unpaced
generation of fallbacks sets the peak instead and the onset moves towards
the bound below; when it takes longer than the whole window, nothing paces
the fallbacks and the onset is that of the unpaced herd, $\max(R,\,L +
(\rho-1)W)$. The queue does not start on the linear solution, however, so
Eq.~(\ref{eq:tcrit}) is an estimate, not a guarantee.

A sufficient condition follows from work conservation for an idealized
gateway: (i) one core serving one first-come-first-served queue; (ii) first
attempts spread evenly over $[0, W]$ as a fluid; (iii) fixed costs $s_r$ and
$s_f$ and fixed delays $R$ and $L$; (iv) an empty queue at the start; and
(v) no loss or delay outside the core. \emph{Proposition~1.} Under (i) to (v),
with $\sigma \le 1$, no device times out while
\begin{equation}\label{eq:tsafe}
  T \;\ge\; T_{\mathrm{safe}} \;=\; \max(L, R) + (\rho + \sigma - 1)^{+}\,W ,
\end{equation}
where $(x)^+ = \max(x, 0)$. \emph{Argument.} Run time forward to the first
timeout; before it no device has retried, so the only work is one refusal
and one fallback per device. Until $R$ the queue holds only refusals, which
arrive at the rate $\sigma \le 1$ and never wait. From $R$ to $W$ work
arrives at the rate $\sigma + \rho/u$, where $u \ge 1$ is the rate at which
work was arriving when the refusals now being answered joined the queue; if
$u$ lies between 1 and $\rho + \sigma$, so does $\sigma + \rho/u$, so the
rate stays above 1 and the queue never shrinks during the arrival window.
Refusals therefore start service at least as far apart as they arrived, and
the fallbacks that join in any interval $[b, t]$ belong to first attempts
spread over no more than $t - b$. The work that joins in $[b,t]$ is at most
$(\rho+\sigma)\min(W, t-b)$, the core serves $t - b$ of it if busy
throughout, and the wait at $t$ is at most $(\rho+\sigma-1)W$; below a total
load of one per core no queue forms. A wait within the bound produces no
first timeout, which closes the argument. The fluid is where the argument
needs care. With $N$ discrete arrivals $W/N$ apart the queue can empty
between them, a refusal that waited can then start service closer behind the
one before it than it arrived, and the step above fails; we have no proof
for that case. In \num{1050} deterministic cases with discrete arrivals ($R$
from \SI{0.5}{\milli\second} to \SI{6}{\second}, loads 1.2 to 20, 300 to
\num{10000} devices) the queue drained and refilled after a refusal had
waited in 42, and the peak wait never exceeded the fluid bound
(Supplementary Section~S28). Eq.~(\ref{eq:tsafe}) is
therefore a sufficient no-timeout condition for an idealized single-core
gateway with arrivals spread evenly as a fluid, and a provisioning guideline, with a
margin for error in its inputs, anywhere else. Applied per core to several
workers it assumes in addition that the workers share the burst evenly,
which nginx's distribution of connections among workers does not ensure.

Assumption (i) can fail in practice: a gateway may answer requests out of
the order in which they arrived. Without it the argument above breaks, but a
weaker bound holds on fewer assumptions. \emph{Proposition~2.} Under (iii) to
(v), for one core that never idles while work is waiting and serves it in any
order, no device times out, however its first attempts are spread, while
\begin{equation}\label{eq:tof}
  T \;\ge\; T_{\mathrm{of}} \;=\; \max(L, R) + (\rho + \sigma)\,W .
\end{equation}
\emph{Argument.} Again run time forward to the first timeout; before it each
device has brought at most one refusal and one fallback, $N(s_r + s_f) =
(\rho+\sigma)W$ of work in all. Take the attempt that would time out first,
let it join the queue at $j$ and cost $s$, and let the core's busy period
that contains $j$ begin at $b \le j$ with the queue empty. While the attempt
waits the core is busy, and all it serves joined after $b$. Had the attempt
not started service by $j + (\rho+\sigma)W$, which is before its own
timeout, the core would have served at least $(\rho+\sigma)W$ of work by
then, more than the $(\rho+\sigma)W - s$ that the other attempts brought
before the first timeout. Its wait is therefore at most $(\rho+\sigma)W$, and
no first timeout occurs. The argument uses neither the order of service nor
the spread of the arrivals, so Eq.~(\ref{eq:tof}) holds for discrete
arrivals too, which Proposition~1 does not cover; when $\rho + \sigma \ge 1$
it lies one arrival window above $T_{\mathrm{safe}}$. With $S$ cores sharing
one queue the same count holds with $\rho$ and $\sigma$ taken per core. With
workers that each keep their own queue, as nginx's do with
\texttt{reuseport}, it holds per worker with the work that worker receives,
and the most loaded worker sets the deadline. Both deadlines were tested in
advance on two gateway machines, one of which did not serve in arrival order
(Section~\ref{sec:network}).

The bound of Eq.~(\ref{eq:tsafe}) is the wait a herd reaches when nothing paces it. That is the
case for devices that learn of the switch before they connect and offer the
fallback at once,
which time out from $L + (\rho - 1)W$ on; the reconnection path describes
devices that learn of it from the refusal. Read as one visit to the queue
costing $s_r + s_f$, the HelloRetryRequest path is unpaced as well, with
devices timing out from $L + H + (\rho_d - 1)W$ on, $\rho_d =
N(s_r+s_f)/(SW)$. Section~\ref{sec:refusal} tests both against bursts. The
first holds below its threshold, where it was tested. The second holds only
near the threshold: deep in overload a real gateway sees two visits, and the
two-visit model of that section, written after those bursts, describes the
path better than this reading.

\paragraph{Why the estimate is only an estimate} Follow the growth rate
from one generation of refusals to the next. Fallbacks that join during some
interval were refused during an earlier one in which the queue grew at rate
$u_k - 1$, so they arrive at rate $\rho/u_k$ and, with the first attempts
still arriving, make the queue grow at $u_{k+1} - 1 = \sigma + \rho/u_k - 1$.
The growth rate follows the map $u_{k+1} = \sigma + \rho/u_k$, whose fixed
point is Eq.~(\ref{eq:u}); its derivative there is $-(1 - \sigma/u)$, so
deviations alternate in sign and shrink by only $\kappa = 1 - \sigma/u
\approx 0.995$ per generation in our bursts. The queue starts empty: the first
generation of fallbacks arrives unpaced, the next one paced by a queue that
grew fast, and the oscillation this starts barely decays. Random arrivals
add to it, but it is there without them. With evenly spaced arrivals, no
randomness and no retries, the peak wait differed from $V_{\mathrm{fix}}$ by
$-22$ to $+33\,\%$ in the cases we computed (loads 2 to 10, $R$ from
\SI{0.5}{\milli\second} to \SI{1}{\second}), and when a refusal takes longer
than the arrival window every fallback arrives unpaced and the wait reaches
the bound. In the event model, with random arrivals and retries, no seed of
800 timed out at $T_{\mathrm{safe}}$ over loads of 1.5 to 8, one and four
cores, and refusals of \SI{0.3}{\milli\second} and \SI{0.4}{\second}; only
in a fleet of 300 did one seed of 200 time out at the bound, from the
fluctuation of random arrivals in a small fleet. $T_{\mathrm{safe}}$ lies
1.35 to 1.8 times above $T_{\mathrm{crit}}$, and the event model's edge lies
between the two, close to the bound when refusals are near-instant: with $R = \SI{0.4}{\second}$ no more
than \SI{5}{\percent} of seeds time out above 1.0 to
1.3\,$T_{\mathrm{crit}}$, whereas with $R \approx 0$ timeouts persist up to
1.4 to 1.7\,$T_{\mathrm{crit}}$ (Supplementary Table~S38). An
operator who must avoid timeouts should provision by Eq.~(\ref{eq:tsafe});
Eq.~(\ref{eq:tcrit}) estimates how much the pacing of refusals can buy, and
the event model locates the edge between the two.

\paragraph{Held-out and boundary bursts} The estimate of
Eq.~(\ref{eq:tcrit}) classifies all nine held-out cases correctly
(Table~\ref{tab:heldout}), all of them on the
\SI{100}{\milli\second} or \SI{200}{\milli\second} links: the six without a
single timeout have $T \ge T_{\mathrm{crit}}$ (for instance H2,
$8 \ge 6.6$\,s) and the three with timeouts have $T < T_{\mathrm{crit}}$ (H5,
$3 < 5.3$; H6, $4 < 6.0$; H7, $2.5 < 3.6$). The work criterion an operator
might first reach for, per-core work less the arrival window plus $L$,
does not certify two of them, H0 and H2, which had no timeout: a sufficient
condition makes no claim below its value, and it ignores the pacing.
\begin{table*}[t]
\centering
\caption{The held-out bursts of Table~\ref{tab:burst} classified by the fluid threshold $T_{\mathrm{crit}}$ of Eq.~(\ref{eq:tcrit}) and by the work criterion $L + \max(0, N(s_r+s_f)/S - W)$, the sufficient condition of Eq.~(\ref{eq:tsafe}) with $L$. $\rho = N s_f/(SW)$; deadlines and thresholds in seconds; \emph{T/o}: range of timeouts per burst. The threshold, an estimate of the onset, matches the observation in all nine cases. The work criterion makes no claim below its value: it certifies four cases as free of timeouts, all of which were, and leaves five uncertified, three of which timed out \evd{A}.}
\label{tab:heldout}
\small
\setlength{\tabcolsep}{3.5pt}
\begin{tabular}{lrrrrrrrlll}
\toprule
Case & $N$ & $S$ & $T$ & $\rho$ & $T_{\mathrm{crit}}$ & Work & T/o & Threshold & Work criterion & Observed \\
\midrule
R3 & \num{1500} & 1 & -- & 3.03 & 6.83 & 10.94 & 0--0 & none & certified & none \\
H0 & \num{1500} & 1 & 30.0 & 7.27 & 21.82 & 32.53 & 0--0 & none & not cert. & none \\
H1 & \num{2500} & 1 & 30.0 & 1.97 & 3.19 & 5.25 & 0--0 & none & certified & none \\
H2 & \num{1500} & 1 & 8.0 & 3.02 & 6.6 & 10.48 & 0--0 & none & not cert. & none \\
H3 & \num{2500} & 2 & 30.0 & 1.98 & 3.21 & 5.3 & 0--0 & none & certified & none \\
H4 & \num{2500} & 2 & 6.0 & 1.97 & 3.18 & 5.25 & 0--0 & none & certified & none \\
H5 & \num{1500} & 1 & 3.0 & 2.63 & 5.3 & 8.52 & 592--1429 & timeouts & not cert. & timeouts \\
H6 & \num{1500} & 1 & 4.0 & 2.84 & 6.02 & 9.62 & 502--1798 & timeouts & not cert. & timeouts \\
H7 & \num{2500} & 2 & 2.5 & 2.12 & 3.64 & 5.97 & 805--830 & timeouts & not cert. & timeouts \\
\bottomrule
\end{tabular}
\end{table*}

Those bursts lie far from the edge; the boundary bursts lie at it
(Table~\ref{tab:b1}): one core serving HQC-192 to a fleet whose deadline was
set, from inputs measured just before, at 0.8, 0.9, 1.0, 1.1 and
1.25\,$T_{\mathrm{crit}}$, five bursts per point on stock and on patched
nginx. The event model's predictions, with 200 seeds per point, were hashed
before the first burst together with five tests.
\begin{table*}[t]
\centering
\caption{Bursts at the edge of the fluid threshold: one gateway core serving HQC-192 behind RSA-2048, deadlines set at a multiple of $T_{\mathrm{crit}}$ computed from inputs measured just before, five bursts per row. \emph{$p$}: the event model's probability that a burst has any timeout (200 seeds), with the central 90\,\% range of the number of such bursts out of five; \emph{T/O}: timeouts per burst, median measured and model mean; \emph{p95}: seconds until 95\,\% of devices are back, median measured and model mean. Predictions hashed before the first burst; X5 without added delay, \num{1000} devices; V with \SI{100}{\milli\second} one way, \num{1500} devices. On host V the capacity measured before the session was 9 to \SI{15}{\percent} above that measured after it, so the deadlines lay lower against the true threshold than planned (Supplementary Table~S39) \evd{H}\,\evd{A}.}
\label{tab:b1}
\footnotesize
\setlength{\tabcolsep}{3.2pt}
\begin{tabular}{llrrrrrrrrr}
\toprule
 & & & & \multicolumn{3}{c}{Bursts with timeouts} & \multicolumn{2}{c}{T/O} & \multicolumn{2}{c}{p95 (s)} \\
\cmidrule(lr){5-7}\cmidrule(lr){8-9}\cmidrule(lr){10-11}
Host & nginx & $T/T_{\mathrm{crit}}$ & $T$ (s) & $p$ & meas. & 90\,\% & meas. & model & meas. & model \\
\midrule
X5 & stock & 0.8 & 3.5 & 1.0 & 5/5 & 5-5 & 165 & 328 & 16.4 & 15.2 \\
X5 & stock & 0.9 & 4.0 & 1.0 & 5/5 & 5-5 & 173 & 225 & 16.2 & 14.7 \\
X5 & stock & 1.0 & 4.4 & 0.98 & 5/5 & 4-5 & 94 & 160 & 15.7 & 14.2 \\
X5 & stock & 1.1 & 4.8 & 0.825 & 4/5 & 3-5 & 70 & 107 & 15.3 & 13.6 \\
X5 & stock & 1.25 & 5.5 & 0.51 & 2/5 & 1-4 & 0 & 42 & 12.2 & 12.6 \\
X5 & patched & 0.8 & 3.6 & 1.0 & 5/5 & 5-5 & 136 & 188 & 15.5 & 14.8 \\
X5 & patched & 0.9 & 4.0 & 1.0 & 5/5 & 5-5 & 137 & 146 & 15.7 & 14.6 \\
X5 & patched & 1.0 & 4.5 & 0.99 & 5/5 & 5-5 & 72 & 101 & 13.8 & 14.1 \\
X5 & patched & 1.1 & 4.9 & 0.83 & 4/5 & 3-5 & 41 & 70 & 12.8 & 13.6 \\
X5 & patched & 1.25 & 5.6 & 0.53 & 2/5 & 1-4 & 0 & 29 & 11.8 & 12.6 \\
\midrule
V & stock & 0.8 & 4.6 & 1.0 & 5/5 & 5-5 & 445 & 333 & 20.7 & 18.8 \\
V & stock & 0.9 & 5.1 & 1.0 & 5/5 & 5-5 & 324 & 245 & 20.0 & 19.0 \\
V & stock & 1.0 & 5.7 & 1.0 & 5/5 & 5-5 & 244 & 140 & 20.4 & 18.2 \\
V & stock & 1.1 & 6.3 & 0.79 & 5/5 & 2-5 & 138 & 41 & 20.2 & 14.7 \\
V & stock & 1.25 & 7.1 & 0.015 & 2/5 & 0-1 & 0 & 0 & 15.4 & 13.9 \\
V & patched & 0.8 & 4.2 & 1.0 & 5/5 & 5-5 & 491 & 360 & 19.5 & 18.2 \\
V & patched & 0.9 & 4.7 & 1.0 & 5/5 & 5-5 & 382 & 264 & 19.8 & 18.4 \\
V & patched & 1.0 & 5.2 & 1.0 & 5/5 & 5-5 & 349 & 168 & 20.4 & 18.0 \\
V & patched & 1.1 & 5.8 & 0.895 & 5/5 & 3-5 & 263 & 57 & 20.7 & 14.5 \\
V & patched & 1.25 & 6.5 & 0.055 & 5/5 & 0-1 & 141 & 1 & 20.8 & 13.2 \\
\bottomrule
\end{tabular}
\end{table*}

On host X5, without added delay, the number of bursts with any timeout lay
inside the event model's 90\,\% range at all ten points, and the patched
gateway's recovery times lay inside the predicted band in all 25 of its
bursts. The estimate itself was too optimistic there, as the generation
argument predicts for refusals that return within a millisecond, though every
deadline tested lay below $T_{\mathrm{safe}}$: two of five
bursts at $1.25\,T_{\mathrm{crit}}$ still lost 27 to 76 of \num{1000}
devices to a timeout, on both gateways. Two of the five tests fixed in
advance, that no burst times out at $1.25\,T_{\mathrm{crit}}$ and that the
formula classifies most bursts at every point, therefore failed on X5; the
three that concern the event model passed. On host V, with
\SI{100}{\milli\second} one way, the tests failed for a reason outside the
model: the capacity measured just before the session, 110 to 116 HQC-192
handshakes per second, was 9 to \SI{15}{\percent} above the 101 measured just
after it. The deadlines
therefore lay lower against the true threshold than planned, the bursts timed
out more than predicted, and of the five tests only the one that every
burst times out at $0.8\,T_{\mathrm{crit}}$ held. Run after the fact with the
inputs measured after the session, the event model matches the bursts at
every point except the two patched points nearest the edge (Supplementary
Table~S39); that comparison is post hoc and we do not count
it as a confirmed prediction. It shows how sensitive the threshold is to its
main input: a capacity overestimated by \SI{15}{\percent} put
$T_{\mathrm{crit}}$ \SI{20}{\percent} too low, 5.2 against
\SI{6.5}{\second}. Either rule should be computed from a conservative
capacity, measured under the conditions of the switch.

For the base fleet on four cores, $T_{\mathrm{crit}}$ is 3.0, 11.3 and
\SI{32.3}{\second} at the three HQC categories and $T_{\mathrm{safe}}$ is
4.6, 17.5 and \SI{46.6}{\second}, so only HQC-256 can time out under a
\SI{30}{\second} deadline, as the event model found. Applied with per-core
loads, Eq.~(\ref{eq:tsafe}) asks for 2, 3 and 7 cores, the same counts the
event model needs to bring 95\,\% of the fleet back within
\SI{30}{\second} in every seed (Section~\ref{sec:migration}), where
Eq.~(\ref{eq:tcrit}) suggests 1, 2 and 5. The condition is derived for one
core; for several we checked it in the event model and in bursts on two and
four cores (Section~\ref{sec:multicore}); over a direct cable it held on one
and four cores, on a gateway that answered out of order only
Eq.~(\ref{eq:tof}) held, and over a path through a router it failed
(Section~\ref{sec:network}).

\begin{figure*}[t]
\centering
\includegraphics[width=\linewidth]{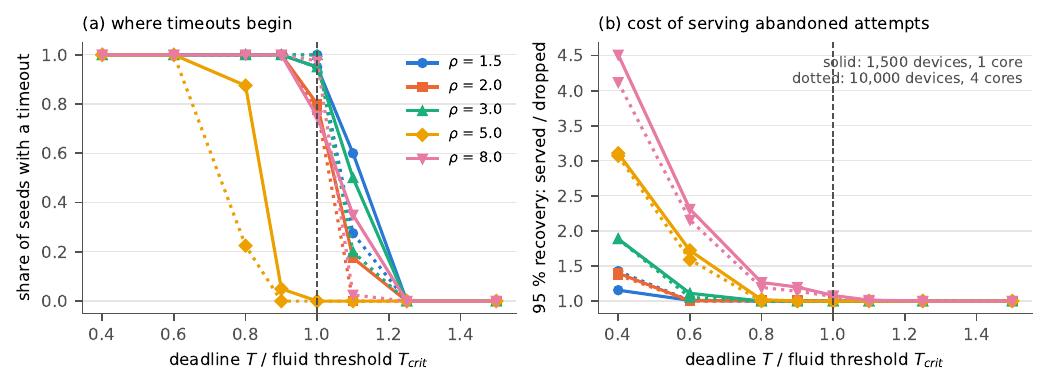}
\caption{The fluid threshold against the event model, 40 seeds per point,
loads $\rho$ from 1.5 to 8, one core with \num{1500} devices (solid) and four
cores with \num{10000} (dotted). (a) Share of seeds in which any attempt timed
out, against the deadline in units of $T_{\mathrm{crit}}$ of
Eq.~(\ref{eq:tcrit}), with refusals learnt after \SI{0.4}{\second}; in these
seeds none times out above $1.25\,T_{\mathrm{crit}}$, and none at
$T_{\mathrm{safe}}$ of Eq.~(\ref{eq:tsafe}), 1.4 to 1.65\,$T_{\mathrm{crit}}$ here. (b) The
95\,\% recovery time with abandoned attempts served, over the same with them
dropped \evd{A}.}
\label{fig:phase}
\end{figure*}

\paragraph{From timeouts to collapse} Timeouts are necessary for a collapse,
not sufficient. What decides how much a timeout costs is whether the gateway
still serves the attempt the device has abandoned.
Figure~\ref{fig:phase}(b) sets the event model's 95\,\% recovery with
abandoned attempts served against the same fleet with them dropped: at
$T = 0.4\,T_{\mathrm{crit}}$ serving them stretches recovery by 1.2 to 4.5
times, more the heavier the load, and the gateway then spends up to
\SI{73}{\percent} of its CPU on attempts nobody is waiting for; measured
inside nginx in one such collapse, the share was \SI{75.7}{\percent}
(Section~\ref{sec:terminator}). Above about
$0.8\,T_{\mathrm{crit}}$ the two rules agree, as the boundary bursts also
show. Section~\ref{sec:terminator} closes this gap in a real terminator.

\subsection{More cores}\label{sec:multicore}

On host V with eight vCPUs, one, two and four nginx workers serving
\num{1500} devices per core (Table~\ref{tab:e4}), predictions were
hashed in advance under three rules for the rate of each worker. The rule the
script names first, the rate measured at that number of workers, put three of
five 95th percentiles in their bands (worst \SI{-12.8}{\percent}), because the
four-worker capacity run had not saturated its cores; the one-core rate,
also hashed, was within \SI{2}{\percent} in every case, and per busy core the rate matched the
one-core figure within \SI{0.3}{\percent}. With the patched terminator of
Section~\ref{sec:terminator} and deadlines at 0.73 and 1.59 times
$T_{\mathrm{crit}}$, the first produced \num{1372} timeouts per burst against
\num{1181} predicted and the second none, as predicted. Checked after the
fact against Eq.~(\ref{eq:tsafe}), which with the one-core rate gives
\SI{12.6}{\second} for all three fleets, every burst at or above that deadline
ran without a timeout on one, two and four cores, the four-core bursts at
\SI{12.9}{\second}, \SI{2}{\percent} above it, among them.

The bound itself was tested with stock nginx and predictions hashed before
the bursts, in two configurations. On eight vCPUs (Table~\ref{tab:mc};
Supplementary Section~S33), two and four workers served \num{1500} devices
per core, five bursts each at $T_{\mathrm{safe}}$ (\SI{9.7}{\second}) and at
$T_{\mathrm{crit}}$ (\SI{6.1}{\second}), each rounded up to
\SI{0.1}{\second}. None of the ten bursts at $T_{\mathrm{safe}}$ had a
timeout, and all ten at $T_{\mathrm{crit}}$ had, 205 to \num{6446} each. The
recovery times failed their test. The host slowed during the session: the
first repetition lay in every band, but by the end the gateway and the
clients both needed 13 to \SI{36}{\percent} more CPU per device for the same
work, and the one-core capacity measured after the bursts was
\SI{16}{\percent} below the figure the predictions used. Host V's M1~Pro has
six performance and two efficiency cores for eight busy vCPUs, which we take
to be the likely cause, though the data cannot show which vCPU ran where.
Worked out after the bursts with the slower rate, the bound would have asked
for \SI{12.4}{\second}, and the bursts at \SI{9.7}{\second} still had no
timeout.

On six vCPUs, so that no vCPU needed an efficiency core, two workers served
\num{1500} devices per core, and the per-core rate came from the two-worker
run, because an input measurement in this configuration found two workers
serving \SI{7}{\percent} fewer handshakes per busy core than one
(Supplementary Table~S40; Supplementary Section~S36). With the Mac on
its charger every test held: no timeout in five bursts at
\SI{12.0}{\second} ($T_{\mathrm{safe}}$ \SI{11.96}{\second}), recovery in
\SI{16.6}{\second} against \SI{16.5}{\second} predicted, and timeouts in all
five bursts at $T_{\mathrm{crit}}$. A session of the same design in which the
host slowed and went onto battery power failed its validity check and its
bound and recovery tests, the bound having been computed for a faster gateway
than the one that ran. Across the six-vCPU sessions the host's one-worker
rate ranged from 84 to 138 handshakes per second, so a capacity taken on a
laptop VM, or from one worker, is a weak basis for a deadline. The multi-core
results therefore rest on measurement, not on extrapolation in cores.

\begin{table*}[t]
\centering
\caption{Bursts on one, two and four gateway cores (host V with eight vCPUs, clients on four other vCPUs; nginx workers sharing a port, HQC-128 behind RSA-4096, \SI{100}{\milli\second} one-way delay; three bursts per case). \emph{One-core rule}: the event model with each core given the one-worker rate; \emph{measured-$S$ rule}: with the rate measured at $S$ workers, which the client side limited at four (cores busy 1.00, 1.93, 3.48 of 1, 2, 4; rates 87.4, 168.4, 304.3 handshakes per second). Deadlines of F4t and F4n were fixed at 0.6 and 1.3 times the fluid threshold computed from the four-worker rate, 0.73 and 1.59 times the threshold under the one-core rate. Errors are of the 95th percentile, prediction over measurement \evd{H}.}
\label{tab:e4}
\footnotesize
\setlength{\tabcolsep}{3.5pt}
\begin{tabular}{lrrrlrrrrrr}
\toprule
 & & & & & \multicolumn{2}{c}{Measured} & \multicolumn{3}{c}{One-core rule} & Meas.-$S$ \\
\cmidrule(lr){6-7}\cmidrule(lr){8-10}\cmidrule(lr){11-11}
Case & $S$ & $N$ & $T$ (s) & nginx & p95 (s) & T/O & p95 (s) & err.\,\% & T/O & err.\,\% \\
\midrule
F1 & 1 & \num{1500} & 30 & stock & 17.05 & \num{0} & 17.17 & +0.7 & \num{0} & +0.7 \\
F2 & 2 & \num{3000} & 30 & stock & 17.14 & \num{0} & 17.21 & +0.4 & \num{0} & +4.0 \\
F4 & 4 & \num{6000} & 30 & stock & 17.59 & \num{0} & 17.22 & -2.0 & \num{0} & +11.7 \\
F4t & 4 & \num{6000} & 5.9 & patched & 22.25 & \num{1372} & 21.88 & -1.6 & \num{1181} & +14.7 \\
F4n & 4 & \num{6000} & 12.9 & patched & 17.51 & \num{0} & 17.17 & -1.9 & \num{0} & +11.6 \\
\bottomrule
\end{tabular}
\end{table*}

\begin{table*}[t]
\centering
\caption{The bound of Eq.~(\ref{eq:tsafe}) on two and four cores of host V (eight vCPUs), stock nginx, one worker per core, \num{1500} devices per core over \SI{5}{\second}, HQC-128 behind RSA-4096, \SI{100}{\milli\second} one way, devices refused first. Deadlines: $T_{\mathrm{safe}}$ (\SI{9.7}{\second}) and $T_{\mathrm{crit}}$ (\SI{6.1}{\second}). Predictions hashed before the bursts; five bursts per row, in run order within the row. \emph{95\,\% back}: median time until $\lceil 0.95N \rceil$ devices had reconnected. Every device came back in every burst. The bands failed after the first repetition, by which point the host had slowed (Supplementary Section~S33) \evd{H}.}
\label{tab:mc}
\footnotesize
\setlength{\tabcolsep}{2.6pt}
\resizebox{\textwidth}{!}{\begin{tabular}{rrrrlrllc}
\toprule
Cores & $N$ & $T$ (s) & 95\,\% back & Bursts (s) & Pred. & Band & Timeouts per burst & In band \\
\midrule
2 & 3\,000 & 9.7 & 18.03 & 14.85, 18.12, 18.03, 18.17, 17.70 & 14.31 & 13.00--15.74 & 0, 0, 0, 0, 0 & no \\
2 & 3\,000 & 6.1 & 22.43 & 18.19, 22.43, 22.78, 22.29, 23.47 & 18.42 & 13.01--21.26 & 205, 627, 590, 652, 833 & no \\
4 & 6\,000 & 9.7 & 18.50 & 14.28, 16.36, 18.74, 19.03, 18.50 & 14.33 & 13.03--15.77 & 0, 0, 0, 0, 0 & no \\
4 & 6\,000 & 6.1 & 25.28 & 14.14, 22.33, 25.28, 41.10, 44.44 & 18.35 & 13.09--21.07 & 281, 1455, 2117, 5242, 6446 & no \\
\bottomrule
\end{tabular}}
\end{table*}

\subsection{Over a real network path}\label{sec:network}

Every burst above ran inside one machine. We first sent the devices over a
real path: the Pi's gateway ran four nginx workers, and the devices ran in
host V and reached it through the VM's NAT, the Mac's Wi-Fi and a home router,
with \SI{100}{\milli\second} added each way and an allowance of
\SI{0.1}{\percent} of the fleet per burst for connections lost on the path
(Supplementary Sections~S38 and~S39, Supplementary Tables~S41
and~S42). The bound test failed with \num{8000} devices, 318 to
\num{1230} fallback attempts timing out per burst at $T_{\mathrm{safe}}$, and
narrowly with \num{4000}, 11 to 16 against an allowance of 4. Analysed after
the bursts, the queue was mostly not at the gateway. It spent 24.5 to
\SI{24.9}{\milli\second} of CPU per device, about one handshake and one
refusal, so it computed almost no abandoned attempt, while refused attempts,
which cost it \SI{0.07}{\milli\second}, timed out up to \num{2165} times per
burst and the client VM counted about \num{950000} SYN retransmissions. On
that path attempts were delayed and lost before the gateway became the
bottleneck, which the bound does not model; a deadline sized from it must
also allow for what the path loses.

\paragraph{Over a direct cable} To take the path out of the question we
joined the Mac and the Pi with a \SI{100}{Mb/s} Ethernet cable and ran the
devices natively on the Mac (session WX, 57 bursts, Table~\ref{tab:wired}).
From this session on, the hash of the predictions and tests was time-stamped
by a third party (RFC~3161, freetsa.org) before the first burst. The check
kept its lead over the cable. With one worker, stock nginx brought 95\,\% of
the fleet back in \SI{267.5}{\second} and the patched gateway in
\SI{57.6}{\second}; with four workers, 126.5 against \SI{37.2}{\second}; with
\num{8000} devices on four workers, 275.4 against \SI{56.6}{\second}, for about a
quarter of stock nginx's CPU. On a path with \SI{1}{\percent} correlated loss
stock nginx lost 57 to 169 devices per burst and in two of three bursts never
brought 95\,\% back, while the patched gateway took \SI{56.9}{\second}. At
$T_{\mathrm{safe}}$ no fallback attempt timed out on four workers, in ten
bursts of \num{4000} devices and three of \num{8000}. With one worker, 163 to
173 attempts timed out in each of ten bursts, against an allowance of two, and
a stagger meant to spread the fleet over \SI{48.7}{\second} collapsed. Of the
eleven pre-stated tests, eight held and these three failed.

Both failures go back to the client, as we found after the session. The burst
client draws its start times with the C library's \texttt{rand\_r}. macOS
implements it as a single multiplicative step whose first values for
consecutive seeds barely differ, so each client process started its devices
within \SI{0.08}{\second} rather than over \SI{5}{\second}; on Linux the same
code spreads them, as in the session below. Rerun after the session with the
start times the devices actually used, the event model gives 191 to 194
timeouts for the one-worker arms against 163 to 173 measured, and the
stagger's collapse with it, and Eq.~(\ref{eq:tsafe}) for a
\SI{0.08}{\second} window gives \SI{49.7}{\second}, above the
\SI{44.8}{\second} we used. Those arms therefore ran at a window the bound was
not computed for, and they neither confirm nor contradict it; the follow-up
session below repeats them with corrected clients. The stock and
patched arms shared their start times, so the comparison between them stands,
and with the actual starts the model came within \SI{4}{\percent} of the
measured recovery in every arm but stock nginx with \num{8000} devices (159
against \SI{275}{\second}), where the Mac's clients also drew correlated
backoff jitter, which the model does not; that reading is post hoc.

\paragraph{On a second gateway machine} The Mac's Apple M1 Pro then served as
the gateway: one nginx worker on kqueue, stock or with the connection-state
check ported to Darwin, where it reads the socket's TCP state (close-wait) or
its pending error instead of \texttt{POLLRDHUP}. The Pi ran \num{6100}
devices, a fleet sized to the same load per core, with start times spread over
\SI{5}{\second} as designed (session MG, 15 bursts, Table~\ref{tab:wired}).
Stock nginx brought 95\,\% back in \SI{264.2}{\second} against 267.0
predicted and the patched gateway in 52.9 against \SI{58.9}{\second}, five
times faster, and all three medians lay in their bands. At
$T_{\mathrm{safe}}$, \SI{45.2}{\second}, the median was \SI{48.0}{\second} as
predicted, but 0 to 10 of the \num{6100} devices timed out per burst, more
than the allowance of \SI{0.1}{\percent} in two of the five bursts. With
arrivals spread as the bound assumes, this is a narrow failure, and we report
it as one.

\begin{table*}[t]
\centering
\caption{Over a direct cable. Top: the Raspberry Pi as gateway (nginx~1.28.0, one worker on core 0 or four with \texttt{reuseport}), devices on the Mac (session WX, five bursts for the one-worker arms with no added delay and the arms at $T_{\mathrm{safe}}$ with \num{2000} or \num{4000} devices, three for the others). Bottom: the Mac (Apple M1 Pro) as gateway with one worker, devices on the Pi (session MG, five bursts per arm). HQC-192 behind RSA-2048, every first attempt refused, 200\,ms added on the gateway's egress (\emph{delay}; \emph{impaired} adds 1\,\% correlated loss and a 20\,Mbit/s limit). Predictions and tests were hashed and time-stamped by a third party before each session. \emph{Starts}: the span of the devices' start times actually used, per burst; the design was \SI{5}{\second}, and the stagger \SI{48.7}{\second}. The Mac's clients drew them with macOS's \texttt{rand\_r}, which bunched each client process's devices within \SI{0.08}{\second} (Section~\ref{sec:network}). \emph{95\,\% back}: whole fleet, median over bursts; n.r.: never reached. \emph{Pred.}: the hashed prediction for starts spread over $W$; \emph{Actual starts}: the same model rerun after the session with the start times the devices used (post hoc). \emph{Timeouts}: fallback attempts per burst, median (range) [post hoc model]. \emph{Lost}: devices that used up six attempts, median. $^a$eth0's interrupt on core 3. $^b$Receive packet steering over four cores. $^c$SYN admission at the core's capacity; no prediction \evd{H}.}
\label{tab:wired}
\resizebox{\textwidth}{!}{\begin{tabular}{rrlllllllll}
\toprule
Workers & $N$ & Gateway & Path & $T$ (s) & Starts (s) & 95\,\% back (s) & Pred. & Actual starts & Timeouts per burst & Lost \\
\midrule
\multicolumn{11}{l}{\emph{Raspberry Pi gateway, devices on the Mac (WX)}}\\
1 & 2000 & stock & none & 13.6 & 0.08 & 267.5 & 242.9 & 269.2 & 6829 (6603--7184) [6917] & 9 \\
1 & 2000 & check & none & 13.6 & 0.08 & 57.6 & 54.0 & 57.8 & 2075 (1758--2231) [2113] & 0 \\
4 & 4000 & stock & delay & 5.4 & 2.11--3.05 & 126.5 & 121.3 & 128.3 & 12360 (12334--12731) [14469] & 0 \\
4 & 4000 & check & delay & 5.4 & 2.11--3.05 & 37.2 & 39.7 & 37.0 & 3574 (3467--3847) [3679] & 0 \\
4 & 8000 & stock & delay$^b$ & 12.9 & 3.05--3.99 & 275.4 & 265.7 & 159.3 & 28496 (27141--28823) [15899] & 128 \\
4 & 8000 & check & delay$^b$ & 12.9 & 3.05--3.99 & 56.6 & 59.5 & 58.9 & 5047 (4122--5306) [5272] & 0 \\
1 & 2000 & stock & impaired$^a$ & 12.8 & 0.08 & n.r. & 265.1 & n.r. & 7577 (7482--7599) [7639] & 162 \\
1 & 2000 & check & impaired$^a$ & 12.8 & 0.08 & 56.9 & 57.6 & 57.1 & 2369 (2365--2375) [2393] & 0 \\
\addlinespace
1 & 2000 & stock & delay & 44.8 ($T_{\mathrm{safe}}$) & 0.08 & 54.2 & 47.7 & 54.8 & 169 (168--173) [191] & 0 \\
1 & 2000 & stock & delay$^a$ & 44.3 ($T_{\mathrm{safe}}$) & 0.08 & 53.3 & 47.2 & 54.3 & 165 (163--169) [194] & 0 \\
4 & 4000 & stock & delay & 20.2 ($T_{\mathrm{safe}}$) & 2.11--3.05 & 25.4 & 24.3 & 25.2 & 0 (0--0) [0] & 0 \\
4 & 4000 & stock & delay$^b$ & 20.1 ($T_{\mathrm{safe}}$) & 2.11--3.05 & 25.4 & 24.2 & 25.1 & 0 (0--0) [0] & 0 \\
4 & 8000 & stock & delay$^b$ & 44.6 ($T_{\mathrm{safe}}$) & 3.05--3.99 & 49.1 & 47.5 & 48.4 & 0 (0--0) [0] & 0 \\
1 & 2000 & stock & delay$^a$ & 4.0, stagger & 0.76 & n.r. & 48.7 & n.r. & 11001 (10925--11057) [11893] & 1751 \\
1 & 2000 & stock$^c$ & delay$^a$ & 12.8 & 0.08 & 64.5 & -- & -- & 2200 (2183--2209) & 0 \\
\midrule
\multicolumn{11}{l}{\emph{Mac gateway, devices on the Pi (MG)}}\\
1 & 6100 & stock & delay & 13.2 & 0--5.00 & 264.2 & 267.0 & -- & 18346 (15528--18990) & 0 \\
1 & 6100 & check & delay & 13.2 & 0--5.00 & 52.9 & 58.9 & -- & 4069 (2471--4332) & 0 \\
1 & 6100 & stock & delay & 45.2 ($T_{\mathrm{safe}}$) & 0--5.00 & 48.0 & 48.0 & -- & 5 (0--10) & 0 \\
\bottomrule
\end{tabular}}
\end{table*}

\paragraph{The follow-up sessions} We repeated the one-worker tests with a
client that draws its start times as on Linux, and added an instantaneous
herd, the order-free deadline of Eq.~(\ref{eq:tof}), a jittered path and two
staggers, all hashed and time-stamped in advance (session XZ, 25 bursts,
Table~\ref{tab:wired2}). No fallback attempt timed out in any burst: with
one worker at $T_{\mathrm{safe}}$ in five bursts, with a herd that arrived
within \SI{0.08}{\second} at the deadline Eq.~(\ref{eq:tsafe}) gives for
that window, with four workers on a path adding \SI{40}{\milli\second} of
normal jitter, and with the stagger at the core's capacity, the arm that had
collapsed when its devices were bunched. Every median lay within
\SI{2}{\percent} of its prediction, and all six tests held. The clients'
per-attempt traces show the Pi's single nginx worker answering in order of
arrival, with at most \SI{0.3}{\percent} of pairs out of order.

On the Mac the traces showed the opposite (session MZ, 16 bursts). Its nginx,
on kqueue, answered 18 to \SI{26}{\percent} of pairs out of order, and every
attempt that timed out at $T_{\mathrm{safe}}$ had been overtaken by later
arrivals, a median of about \num{5000} per burst; with 0 to 7 timeouts out of \num{6300} devices the
test missed its allowance of 6 again. At $T_{\mathrm{of}}$ no attempt timed
out in five bursts, and neither stagger had a timeout; three of the four
tests held, and every median lay within \SI{2}{\percent} of its prediction.
Assumption (i) of Proposition~1 is therefore not a formality: the Pi's nginx
met it and the Mac's did not. Where a gateway's service order is not known,
it should be given $T_{\mathrm{of}}$.

\begin{table*}[t]
\centering
\caption{The follow-up sessions, with predictions and tests hashed and time-stamped by a third party before each. Top: the Raspberry Pi as gateway over the cable (session XZ), with a client that spreads the devices' start times as designed. Bottom: the Mac (Apple M1 Pro) as gateway, devices on the Pi (session MZ). Stock nginx, HQC-192 behind RSA-2048, every first attempt refused, \SI{200}{\milli\second} added on the gateway's egress; \emph{jitter} adds \SI{40}{\milli\second} of normal jitter. $T_{\mathrm{of}} = \max(L,R) + (\rho + \sigma) W$ is the order-free deadline, one arrival window longer than $T_{\mathrm{safe}}$. Stagger rows spread the fleet over $W = k N s_f$ with a \SI{4}{\second} deadline. \emph{95\,\% back}: whole fleet, median over bursts. \emph{In band}: bursts in the model's band. \emph{Out of order}: the largest share, over the arm's bursts, of pairs of fallback attempts answered in the opposite order to their arrival, from the clients' per-attempt trace (0 for first come first served, 50\,\% for random order) \evd{H}.}
\label{tab:wired2}
\resizebox{\textwidth}{!}{\begin{tabular}{lrrrrrrlll}
\toprule
Deadline or spread & Workers & $N$ & $W$ (s) & $T$ (s) & 95\,\% back (s) & Pred. & In band & Timeouts per burst & Out of order (\%) \\
\midrule
\multicolumn{10}{l}{\emph{Raspberry Pi gateway, devices on the Mac (XZ)}}\\
$T_{\mathrm{safe}}$ & 1 & 2000 & 5.0 & 44.3 & 46.8 & 47.1 & 5/5 & 0, 0, 0, 0, 0 & 0.0 \\
instant herd, $T_{\mathrm{safe}}(W)$ & 1 & 2000 & 0.08 & 49.2 & 46.7 & 47.0 & 3/3 & 0, 0, 0 & 0.3 \\
$T_{\mathrm{of}}$ & 1 & 2000 & 5.0 & 49.3 & 46.8 & 47.1 & 3/3 & 0, 0, 0 & 0.0 \\
$T_{\mathrm{safe}}$ & 4 & 4000 & 5.0 & 19.9 & 24.4 & 24.0 & 3/3 & 0, 0, 0 & 2.1 \\
$T_{\mathrm{safe}}$, jitter & 4 & 4000 & 5.0 & 20.0 & 24.5 & 24.1 & 5/5 & 0, 0, 0, 0, 0 & 2.7 \\
stagger at capacity & 1 & 2000 & 48.6 & 4.0 & 47.7 & 48.6 & 3/3 & 0, 0, 0 & 0.0 \\
stagger, 25\,\% headroom & 1 & 2000 & 60.8 & 4.0 & 58.7 & 58.8 & 3/3 & 0, 0, 0 & 0.0 \\
\midrule
\multicolumn{10}{l}{\emph{Mac gateway, devices on the Pi (MZ)}}\\
$T_{\mathrm{safe}}$ & 1 & 6300 & 5.0 & 44.9 & 47.3 & 47.8 & 5/5 & 0, 7, 2, 3, 6 & 26.2 \\
$T_{\mathrm{of}}$ & 1 & 6300 & 5.0 & 49.9 & 47.0 & 47.8 & 5/5 & 0, 0, 0, 0, 0 & 25.5 \\
stagger at capacity & 1 & 6300 & 49.0 & 4.0 & 47.7 & 48.5 & 3/3 & 0, 0, 0 & 0.0 \\
stagger, 25\,\% headroom & 1 & 6300 & 61.3 & 4.0 & 59.1 & 59.2 & 3/3 & 0, 0, 0 & 0.0 \\
\bottomrule
\end{tabular}}
\end{table*}

\subsection{Does the refusal cause the collapse?}\label{sec:refusal}

All the bursts above began with a refused attempt. Two other ways onto the
backup avoid the refusal: a device that already knows of the switch, from a
signed policy it fetched, can offer HQC-192 at once, and a device that lists
both groups can let the gateway ask for HQC-192 in a HelloRetryRequest. We ran
both on the Raspberry Pi of Section~\ref{sec:baselines}, \num{2000} devices
over \SI{5}{\second}, one core and \SI{100}{\milli\second} one way, against
predictions and expectations hashed before the first burst.

\paragraph{Devices that offer HQC at once} Nothing paces such a fleet: its
fallbacks arrive as its first attempts do, and the model has it time out
from $L + (\rho - 1)W$ on, almost at the bound of Eq.~(\ref{eq:tsafe}). Six
arms of five bursts tested four expectations, and all held
(Table~\ref{tab:dh}). At the baselines' collapse deadline,
$0.4\,T_{\mathrm{crit}}$, here \SI{12.8}{\second}, the fleet that offered HQC at
once collapsed as deeply as the refused one, 269.7 against
\SI{264.9}{\second} to bring 95\,\% of it back, and the check rescued both,
56.7 and \SI{57.1}{\second}. The refusal does not cause the collapse. At
\SI{39.8}{\second}, above $T_{\mathrm{crit}}$ but below the direct path's
threshold, refused fleets lost attempts to a timeout in one burst of five,
seven attempts, and direct fleets in all five, 181 to 186 attempts each
against 200 predicted. In the collapse the direct fleets also lost 48 to 51
devices per burst for good, against none or one for refused fleets; we had
not predicted this, and the event model, run after the bursts with the 200
prediction seeds, gives a median of 64, with \SI{90}{\percent} of seeds
between 49 and 85. Telling devices of the switch in advance removes the
refusal's round trip and its pacing with it, and we expect it to pay off only
together with a staggered directive or a prepared secret, combinations we did
not run.

\begin{table*}[t]
\centering
\caption{Devices that are refused first and reconnect, against devices that already know of the switch and offer HQC-192 in their first ClientHello, on the Raspberry Pi: \num{2000} devices over \SI{5}{\second}, one core, \SI{100}{\milli\second} one way. Deadlines $T_A = 0.4\,T_{\mathrm{crit}}$ and $T_B = 0.9\,(L + (\rho-1)W)$, both computed from the capacity measured at the start of the session. Six arms, five bursts each, interleaved; predictions from the event model, 200 seeds, hashed before the first burst. \emph{95\,\% back}: time until \num{1900} of \num{2000} devices had reconnected, median over five bursts. \emph{In band}: bursts within the model's 5th to 95th percentile, widened by \SI{10}{\percent}. \emph{Timeouts}: abandoned attempts per burst, median; \emph{Lost}: devices that used up their six attempts, all five bursts \evd{H}.}
\label{tab:dh}
\footnotesize
\setlength{\tabcolsep}{3pt}
\begin{tabular}{rllrrrrrr}
\toprule
 & & & \multicolumn{3}{c}{95\,\% back (s)} & \multicolumn{2}{c}{Timeouts} & \\
\cmidrule(lr){4-6}\cmidrule(lr){7-8}
$T$ (s) & Devices & Gateway & Meas. & Pred. & In band & Meas. & Pred. & Lost \\
\midrule
12.8 & Refused first & stock & 264.9 & 265.2 & 5/5 & 6338 & 6390 & 2 \\
12.8 & HQC at once & stock & 269.7 & 271.8 & 5/5 & 7200 & 7239 & 249 \\
12.8 & Refused first & patched & 57.1 & 57.8 & 5/5 & 1864 & 1894 & 0 \\
12.8 & HQC at once & patched & 56.7 & 57.1 & 5/5 & 2218 & 2250 & 0 \\
\midrule
39.8 & Refused first & stock & 47.1 & 47.2 & 5/5 & 0 & 0 & 0 \\
39.8 & HQC at once & stock & 51.1 & 51.6 & 5/5 & 183 & 200 & 0 \\
\bottomrule
\end{tabular}
\end{table*}

\paragraph{The HelloRetryRequest path} Before and after the session, every
gateway answered as intended: one more round trip (\SI{200}{\milli\second}),
\num{1365} more bytes from the client and HQC-192 negotiated, for about
\SI{0.05}{\milli\second} more of the gateway's CPU per handshake, near the
resolution of the CPU accounting.
Section~\ref{sec:model-spec} reads the path as one visit to the queue; an
event-driven gateway sees two, answering the first ClientHello and serving the
second when it arrives a round trip later. The predictions were hashed under
both readings, with four expectations, and two failed (Table~\ref{tab:hr}).
At \SI{12.9}{\second} the stock gateway did not collapse: 95\,\% of the fleet
was back in \SI{88.9}{\second}, where the one-visit reading said it never
would be, the two-visit reading gave \SI{273}{\second}, and refused fleets
took \SI{265}{\second} at \SI{12.8}{\second} (Table~\ref{tab:dh}). The check made only before
the first \texttt{SSL\_do\_handshake}, changed nothing (\SI{91.6}{\second}).
Made before every call until the handshake completes, it brought recovery to
\SI{52.8}{\second}, faster than either reading's band, which was the second
failure. At \SI{41.8}{\second}, below the one-visit threshold, every
HelloRetryRequest burst lost 113 to 127 attempts to timeouts and every
refused burst none, the direction the one-visit reading predicted but not its
size (202). The hashed predictions had taken the first flight's cost from the
two capacity rates, \SI{0.97}{\milli\second}, which overstated it because
those runs kept the server only \SI{95}{\percent} busy; recomputed after the bursts with the
measured \SI{0.05}{\milli\second}, the one-visit reading gives 126 timeouts
there, and still a collapse at \SI{12.9}{\second}.

A two-visit model, written after the bursts and kept apart from the frozen
one, reproduces the escape (Supplementary Section~S30). Each
HelloRetryRequest attempt starts with a cheap visit. When the queue is long,
about half the attempts that time out do so during that visit and never send
the expensive second ClientHello, so the core time spent on departed devices
falls from 155 to \SI{44}{\second}, and a device that timed out backs off
before it tries again. With the measured first-flight cost the model puts the
stock arm at \SI{93.3}{\second} (87.7 to 150.7 over seeds), the every-flight
check at \SI{57.8}{\second}, \SI{9}{\percent} slower than measured, and the
timeouts at \SI{41.8}{\second} at 126; with devices that retry at once it
collapses worse than reconnection, so in the model the backoff is what saves
the path. HelloRetryRequest therefore keeps its resistance to downgrade and
loses the refusals' pacing near the threshold; in our bursts it escaped the
collapse in deep overload, by the model as long as devices back off, and a
check meant to protect it must also run before the second ClientHello, which
the recommended check does (Section~\ref{sec:terminator}).

\begin{table*}[t]
\centering
\caption{The HelloRetryRequest path on the Raspberry Pi: devices list ML-KEM-768 and HQC-192 but send a key share for ML-KEM-768 only, and the gateway, which accepts HQC-192 alone, answers with a HelloRetryRequest (verified on every gateway: one more round trip, \num{1365} more client bytes, HQC-192 negotiated). Same fleet and link as Table~\ref{tab:dh}; $T_A = 0.4\,T_{\mathrm{crit}}$, $T_B = 0.9\,(L + H + (\rho_d-1)W)$. \emph{Check, first flight}: the connection-state check before the first \texttt{SSL\_do\_handshake}; \emph{every flight}: before every call until the handshake completes. Predictions hashed before the bursts under two readings: A, one visit to the queue costing $s_r + s_f$ (the reading of Section~\ref{sec:model-spec}); B, two visits, approximated by the reconnection path with $R = H$. The hashed predictions took the first flight's cost from capacity rates (\SI{0.97}{\milli\second}); for the first-flight check they are shown under the dropped rule, and under the served rule, also hashed, A never recovers and B gives \SI{274}{\second}. \emph{Two-visit}: the post-hoc model of Supplementary Section~S30, written after the bursts, with the measured first-flight CPU (\SI{0.05}{\milli\second}). Five bursts per row; medians \evd{H}.}
\label{tab:hr}
\footnotesize
\setlength{\tabcolsep}{2.6pt}
\begin{tabular}{rllrrrrrrr}
\toprule
 & & & \multicolumn{4}{c}{95\,\% back (s)} & \multicolumn{3}{c}{Timeouts per burst} \\
\cmidrule(lr){4-7}\cmidrule(lr){8-10}
$T$ (s) & Devices & Gateway & Meas. & A & B & Two-visit & Meas. & A / B & Two-visit \\
\midrule
12.9 & HelloRetryRequest & stock & 88.9 & n.r. & 273.4 & 93.3 & 3675 & 7537 / 7438 & 3849 \\
12.9 & HelloRetryRequest & check, first flight & 91.6 & 59.8 & 93.0 & 94.5 & 3718 & 2349 / 2972 & 3868 \\
12.9 & HelloRetryRequest & check, every flight & 52.8 & 59.7 & 92.1 & 57.8 & 1962 & 2344 / 2928 & 2266 \\
\midrule
41.8 & HelloRetryRequest & stock & 50.3 & 54.0 & 48.9 & 50.9 & 121 & 202 / 0 & 126 \\
41.8 & Refused first & stock & 47.1 & 47.3 & -- & 47.3 & 0 & 0 / -- & 0 \\
\bottomrule
\end{tabular}
\end{table*}

We then tested the two-visit model in advance, frozen unchanged, on five
conditions it had not seen, with the one-visit reading alongside
(Supplementary Table~S47; Supplementary Section~S43): deadlines of 8
and \SI{20}{\second}, a fleet of \num{1500}, a backoff of \SI{0.5}{\second},
and the every-flight check. Its band held the median recovery in all five
arms and its timeout band in four, so two of the three pre-stated tests held.
At \SI{8}{\second} stock nginx recovered in \SI{129.8}{\second} against
\SI{130.3}{\second} predicted, where the one-visit reading predicted no
recovery at all, and with a \SI{0.5}{\second} backoff the fleet lost 395 to
\num{1085} devices per burst and never came back, as the model says it will
when devices do not back off. The third test, that the two-visit model would
come closer than the one-visit reading in at least four arms, failed with
three: with fast backoff both readings predicted the fleet would never be
back, and with the every-flight check they were within 0.4 percentage points
of each other.

\subsection{What the fallback does to the migration}\label{sec:migration}

\begin{figure*}[t]
\centering
\includegraphics[width=\linewidth]{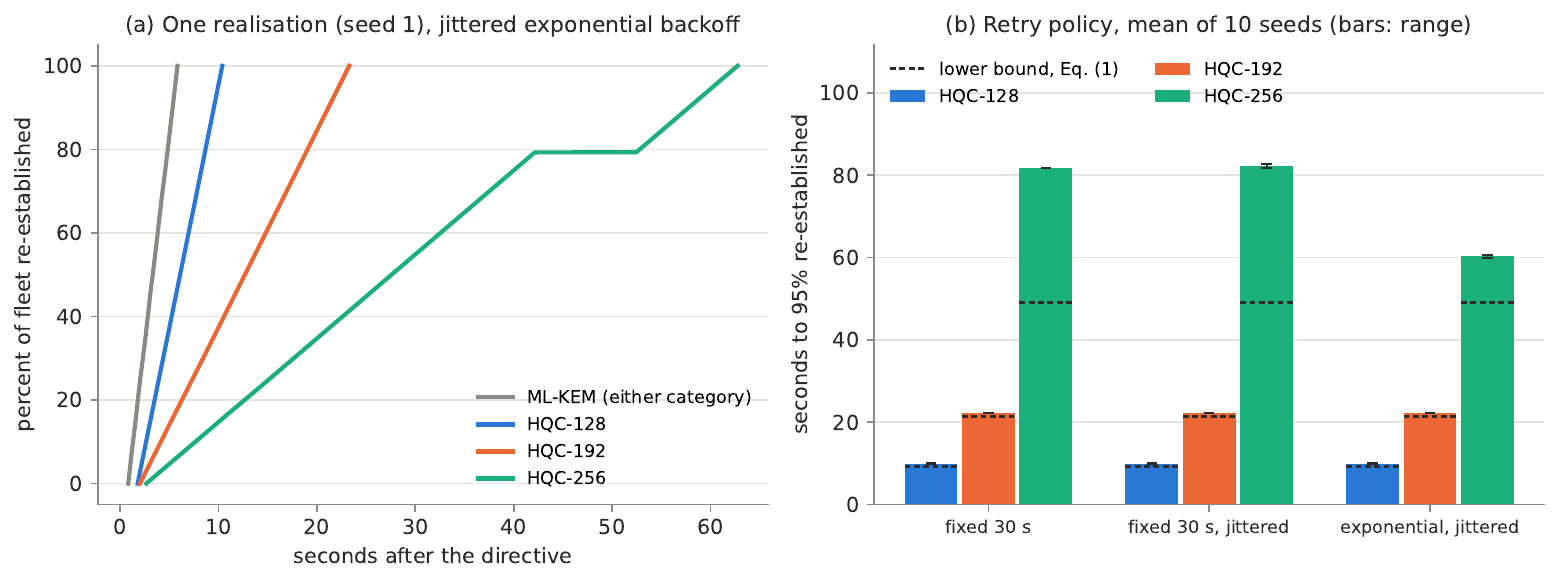}
\caption{Model scenario of Table~\ref{tab:failover}. (a) Share of the fleet
re-established against time since the directive in one realisation (seed 1),
under jittered exponential backoff; the two ML-KEM sets share one line, and
HQC-256's flat stretch near \SI{80}{\percent} is the gateway serving attempts
that devices have already abandoned. (b) Time to \SI{95}{\percent} under three
retry policies, mean of 10 seeds with their range, and the lower bound of
Eq.~(\ref{eq:bound}) (dashed) for each fallback \evd{A}.}
\label{fig:failover}
\end{figure*}

Under ML-KEM the migration is governed by arrivals and the link:
\SI{95}{\percent} of the fleet is back within \SI{5.6}{\second}, the arrival
bound itself (Table~\ref{tab:failover},
Figure~\ref{fig:failover}). Under HQC with the reference code the gateway
becomes the constraint. For HQC-128 and HQC-192 the \SI{95}{\percent} point,
\SI{10.0}{} and \SI{22.2}{\second}, lies within \SI{0.8}{\second} of its
bound. For HQC-256 the deadline is below $T_{\mathrm{crit}} =
\SI{32.3}{\second}$, about \num{2100} attempts time out, the gateway still
serves them for nobody, and the \SI{95}{\percent} point, \SI{60.4}{\second},
lies \SI{11}{\second} above the bound. Further into the collapsed region, on
one core HQC-192 needs \SI{246}{\second} against a bound of \SI{82}{\second},
and with abandoned attempts dropped \SI{95}{\second}.

\begin{table*}[t]
\centering
\caption{Modelled failover of \num{10000} devices across four gateway cores at the saturated per-core rate of Supplementary Table~S32, first attempts within \SI{5}{\second}, \SI{30}{\second} timeout, cellular IoT link per device, RSA-2048, refused attempt charged its measured CPU (\SI{0.031}{\milli\second}), deadline on the whole attempt, abandoned attempts still served (Section~\ref{sec:model-spec}). Seconds until the given share of the fleet has re-established, mean of 10 seeds (the seeds' 95\,\% points span at most \SI{1.0}{\second}): under jittered exponential backoff by reconnection, under a fixed \SI{30}{\second} retry timer without and with $\pm$50\,\% jitter, and by HelloRetryRequest read as one visit to the queue (Section~\ref{sec:model-spec}), a reading the bursts of Section~\ref{sec:refusal} did not support, shown for comparison and not for provisioning. \emph{Bound}: Eq.~(\ref{eq:bound}) at $q=0.95$, mean over seeds. \emph{Work}: all-fleet gateway work per core, $N(s_r+s_f)/S$ \evd{A}.}
\label{tab:failover}
\small
\setlength{\tabcolsep}{3.5pt}
\begin{tabular}{lrrrrrrrrr}
\toprule
 & \multicolumn{3}{c}{Reconnect, backoff} & \multicolumn{2}{c}{Fixed timer} & HRR, 1 visit & & & \\
\cmidrule(lr){2-4}\cmidrule(lr){5-6}\cmidrule(lr){7-7}
Group & 50\,\% & 95\,\% & 99\,\% & plain & jittered & 95\,\% & Peak queue & Bound & Work \\
\midrule
ML-KEM-768 & \num{3.3} & \num{5.6} & \num{5.8} & \num{5.6} & \num{5.6} & -- & \num{6} & \num{5.6} & \num{2.1} \\
HQC-128 & \num{6.1} & \num{10.0} & \num{10.3} & \num{10.0} & \num{10.0} & \num{9.6} & \num{4251} & \num{9.2} & \num{8.6} \\
HQC-192 & \num{12.7} & \num{22.2} & \num{23.1} & \num{22.2} & \num{22.2} & \num{21.8} & \num{6640} & \num{21.4} & \num{21.3} \\
\midrule
ML-KEM-1024 & \num{3.3} & \num{5.6} & \num{5.8} & \num{5.6} & \num{5.6} & -- & \num{5} & \num{5.6} & \num{2.0} \\
HQC-256 & \num{27.6} & \num{60.4} & \num{62.3} & \num{81.8} & \num{82.2} & \num{68.5} & \num{8999} & \num{49.2} & \num{49.8} \\
\bottomrule
\end{tabular}
\end{table*}

\begin{table*}[t]
\centering
\caption{Gateway cores needed for a share of \SI{95}{\percent} of the fleet to re-establish within a target time, reference code, base case otherwise. \emph{Event model}: the fewest cores for which the target is met in every one of 20 seeds. \emph{Eq.~(\ref{eq:bound})}: the fewest cores for which the expected-arrival form of the bound allows it, a necessary condition only; --: not reachable at any core count, because arrivals alone take longer \evd{A}.}
\label{tab:provision}
\small
\setlength{\tabcolsep}{4pt}
\begin{tabular}{llrrrrrr}
\toprule
 & & \multicolumn{2}{c}{\SI{10}{\second}} & \multicolumn{2}{c}{\SI{30}{\second}} & \multicolumn{2}{c}{\SI{60}{\second}} \\
\cmidrule(lr){3-4}\cmidrule(lr){5-6}\cmidrule(lr){7-8}
Scenario & Fallback & Model & Eq.~(1) & Model & Eq.~(1) & Model & Eq.~(1) \\
\midrule
$N=\num{10000}$, $W=\SI{5}{\second}$ & HQC-128 & 4 & 4 & 2 & 2 & 1 & 1 \\
 & HQC-192 & 11 & 10 & 3 & 3 & 2 & 2 \\
 & HQC-256 & 26 & 24 & 7 & 7 & 5 & 4 \\
\midrule
$N=\num{50000}$, $W=\SI{5}{\second}$ & HQC-128 & 20 & 19 & 6 & 6 & 4 & 3 \\
 & HQC-192 & 51 & 46 & 15 & 15 & 9 & 7 \\
 & HQC-256 & 130 & 117 & 35 & 34 & 21 & 17 \\
\midrule
$N=\num{10000}$, $W=\SI{30}{\second}$ & HQC-128 & -- & -- & -- & -- & 1 & 1 \\
 & HQC-192 & -- & -- & -- & -- & 2 & 2 \\
 & HQC-256 & -- & -- & -- & -- & 4 & 4 \\
\bottomrule
\end{tabular}
\end{table*}

Table~\ref{tab:provision} turns the model around: the fewest cores for which
\SI{95}{\percent} of the fleet is back within a target in every one of 20
seeds. For \num{10000} devices and \SI{30}{\second}, the fallback with the
reference code needs 2, 3 and 7 cores at the three categories where ML-KEM
needs one; the bound alone falls short by up to 13 cores for \num{50000}
devices, and the threshold adds the cores below which devices start timing
out. With the AVX2 code the same fleet would need no more cores than the
primary.

% =====================================================================
\section{A terminator that drops abandoned attempts}\label{sec:terminator}
% =====================================================================

The collapse needs a gateway that keeps computing handshakes for devices that
have gone. Whether a terminator does depends on how the device leaves and on
what the terminator checks before it starts the key exchange. A device that
gives up on an attempt closes its socket. An ordinary close sends a FIN; a
close with \texttt{SO\_LINGER} set to zero sends a reset. In both cases the
ClientHello is usually already in the server's receive buffer, so a terminator
that reads it and starts the handshake does the whole computation and then
fails to send the result.

\paragraph{What stock terminators do} nginx~1.28.0 performs no check: its
first \texttt{SSL\_do\_handshake} reads the ClientHello and computes. A reset
discards the connection's unread data in the kernel, so nginx skips a reset
attempt only when the reset arrives before it reads the ClientHello \evd{I}.
HAProxy~3.2.0 reads \texttt{SO\_ERROR} on the socket before the
handshake~\cite{haproxyso}. A reset sets it; a FIN does not, since a
half-closed connection is not in error. The HAProxy check was written for
this waste on overloaded machines; the patch below extends it to the
ordinary close and measures what that does to a collapse.

\paragraph{The patch} Before the first \texttt{SSL\_do\_handshake} on a
connection, the patched nginx polls the socket once, without waiting, for
\texttt{POLLRDHUP}, \texttt{POLLHUP} and \texttt{POLLERR}. If any is set the
client has closed or reset, a TLS~1.3 client cannot complete a handshake it
has stopped sending on, and nginx closes the connection without computing.
The check is about twenty lines behind a compile-time switch, costs one
non-blocking poll before each handshake call it guards (in this first form,
only the first) and touches nothing after the handshake has started. On the HelloRetryRequest path the expensive key exchange follows the
second ClientHello, so there the check must also run before that call; where
it should stop is the subject of the recommended check below
(Section~\ref{sec:refusal}).

\begin{figure*}[t]
\centering
\includegraphics[width=\linewidth]{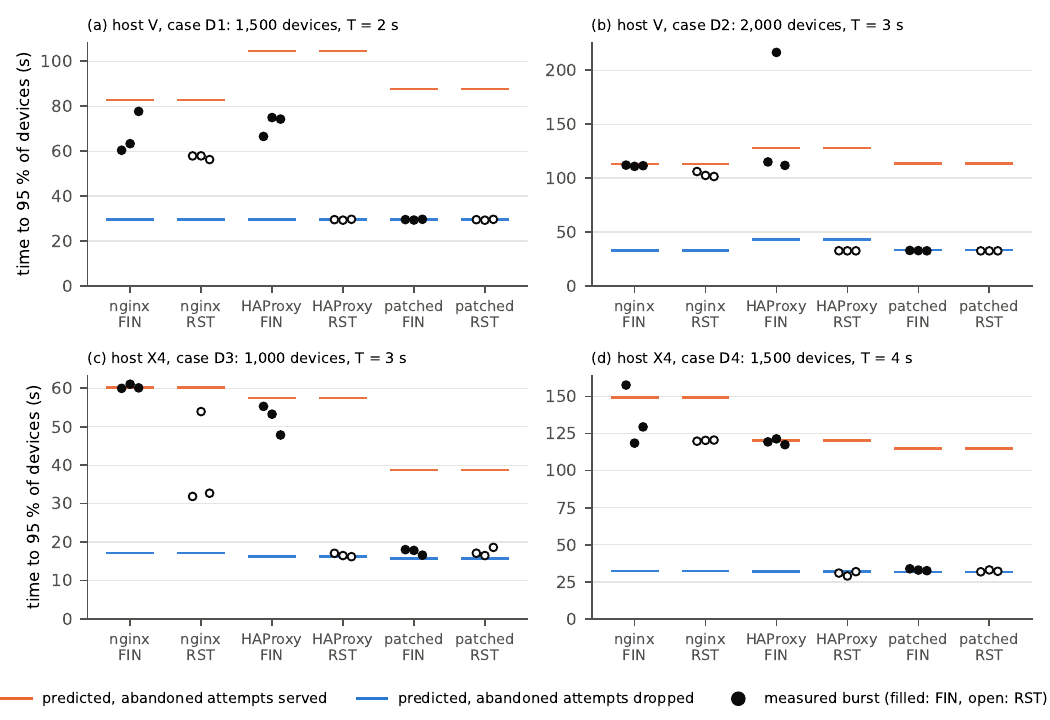}
\caption{Every burst of Table~\ref{tab:e1} against the two predictions. Orange
lines: abandoned attempts served; blue:
dropped. Filled markers: devices abandon with FIN; open: with a reset
\evd{H}.}
\label{fig:e1}
\end{figure*}

\paragraph{The experiment} Six arms cross three terminators (stock nginx,
HAProxy, patched nginx) with two ways of abandoning (FIN, reset), on one
gateway core serving HQC-192 behind RSA-2048 with deadlines below
$T_{\mathrm{crit}}$. Before any burst, the hypotheses and the decision rule
were hashed with the predictions: stock nginx should follow the \emph{served}
rule under both closes, patched nginx the \emph{dropped} rule under both, and
HAProxy the \emph{dropped} rule under resets, with HAProxy under FIN left
open; an arm follows a rule when the median of its bursts' 95\,\% recovery
times lies within that rule's 5th to 95th percentile over 50 seeds, widened by
\SI{10}{\percent}. Host V ran cases D1 and D2 with \SI{100}{\milli\second}
one-way delay in one clean session (Section~\ref{sec:method}); host X4, an x86-64
machine without link emulation, replicated the design as D3 and D4, with
deadlines set for its own rates. In all, 72 bursts enter the analysis
(Table~\ref{tab:e1}, Figure~\ref{fig:e1}).

\begin{table*}[t]
\centering
\caption{Reconnection bursts with abandoned attempts, by terminator and by how the device abandons an attempt (FIN: ordinary close; RST: close with \texttt{SO\_LINGER} zero). One gateway core serving HQC-192 behind RSA-2048; host V with \SI{100}{\milli\second} one-way delay, host X4 with none. Predictions fixed before the bursts, from the frozen event model with inputs measured apart from them, under the two rules for an abandoned attempt (shown for stock nginx; each arm is compared with its own gateway's prediction). Cells: median over three bursts of the time by which 95\,\% of devices were back, and in brackets its ratio to the \emph{dropped} prediction. A ratio near 1 means the gateway skips abandoned attempts \evd{H}.}
\label{tab:e1}
\scriptsize
\setlength{\tabcolsep}{3.1pt}
\begin{tabular}{llrrrrrrrrrr}
\toprule
 & & & & \multicolumn{2}{c}{Predicted (s)} & \multicolumn{2}{c}{nginx 1.28.0} & \multicolumn{2}{c}{HAProxy 3.2.0} & \multicolumn{2}{c}{nginx, patched} \\
\cmidrule(lr){5-6}\cmidrule(lr){7-8}\cmidrule(lr){9-10}\cmidrule(lr){11-12}
Host & Case & $N$ & $T$ (s) & served & dropped & FIN & RST & FIN & RST & FIN & RST \\
\midrule
V & D1 & 1500 & 2.0 & 82.7 & 29.7 & 63.3 (2.13) & 57.9 (1.95) & 74.3 (2.50) & 29.5 (0.99) & 29.5 (1.00) & 29.5 (1.00) \\
V & D2 & 2000 & 3.0 & 113.1 & 33.0 & 111.5 (3.38) & 102.5 (3.11) & 115.0 (2.66) & 32.6 (0.76) & 32.8 (0.99) & 32.6 (0.98) \\
X4 & D3 & 1000 & 3.0 & 60.2 & 17.2 & 60.1 (3.49) & 32.7 (1.90) & 53.3 (3.28) & 16.5 (1.02) & 17.8 (1.14) & 17.1 (1.09) \\
X4 & D4 & 1500 & 4.0 & 149.4 & 32.5 & 129.4 (3.99) & 120.4 (3.71) & 119.4 (3.71) & 31.0 (0.96) & 33.0 (1.04) & 32.2 (1.01) \\
\bottomrule
\end{tabular}
\end{table*}

\paragraph{Results} Every arm predicted to drop did: patched nginx under both
closes and HAProxy under resets followed the \emph{dropped} rule in all four
cases, and 30 of their 36 bursts lay within \SI{10}{\percent} of that
prediction. The arms predicted to serve did not drop: all 36 bursts of stock
nginx under either close and of HAProxy under FIN took more than 1.3 times
the \emph{dropped} prediction, a margin we chose after the bursts. The
\emph{served} prediction itself, as hashed, held less well: stock nginx
followed it in five of its eight arm-cases and fell between the two rules in
three, D1 under both closes (56 to \SI{78}{\second} against
\SI{82.7}{\second}) and D3 under resets, and the open HAProxy-FIN arm
followed it in three of four; how deep a collapse goes is predicted less well
than whether it happens. Against stock nginx
with the ordinary close, the patch shortened the time to bring 95\,\% of the
fleet back from 63.3 to \SI{29.5}{\second} and from 111.5 to
\SI{32.8}{\second} on host V, and from 60.1 to \SI{17.8}{\second} and from
129.4 to \SI{33.0}{\second} on host X4, factors of 2.1 to 3.9, and the server's
CPU over the burst fell from 49.3 to 25.6, 75.7 to 30.9, 47.3 to 18.1 and
99.3 to \SI{27.9}{\second}. Resets alone do not rescue a stock nginx: they
halved recovery in D3 and shortened it by less than \SI{10}{\percent} in the
other three cases.

Six of the 36 dropping bursts lie more than \SI{10}{\percent} from their
prediction: three HAProxy bursts on host V that finished \SI{24}{\percent}
sooner, because HAProxy's capacity measured before the session was low (89.9
handshakes per second, 101.4 after), and three patched bursts on host X4
that ran 14 to \SI{19}{\percent} slower, within the decision band. Two host-V sessions excluded because the
host disturbed them agree on every dropping arm
(Supplementary Table~S35). A
terminator that checks whether its client is still there before it computes
is therefore the difference between the two states of
Section~\ref{sec:model-val}, on two instruction sets, and HAProxy's existing
check covers only the less common way of leaving. The check helps any
expensive handshake; it matters most during a reactive switch to the
fallback.

\begin{figure*}[t]
\centering
\includegraphics[width=\linewidth]{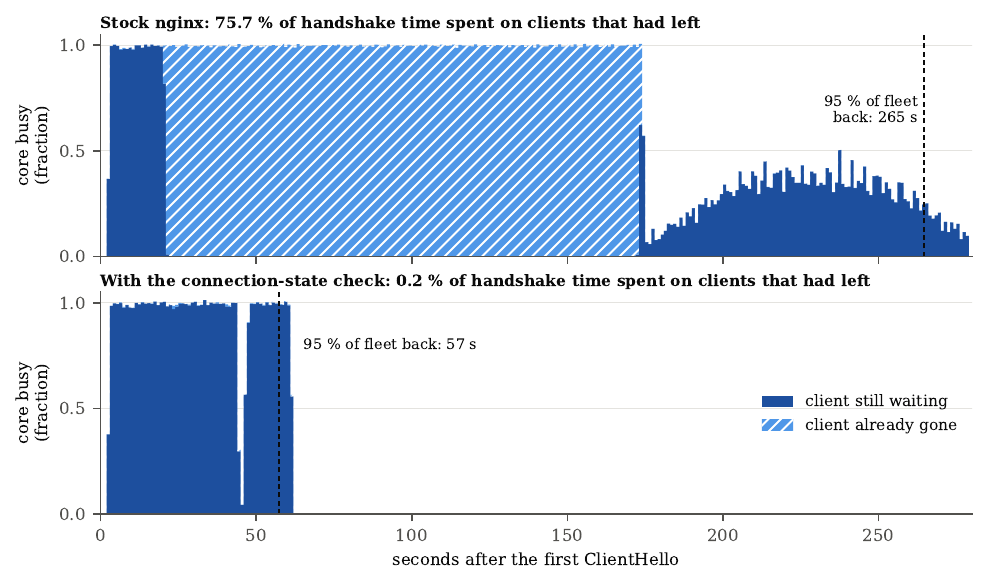}
\caption{Handshake time per second on the Raspberry Pi's one gateway core,
split by whether the client was still waiting when the call began (solid) or
had already closed (hatched), mean of five bursts; \num{2000} devices,
deadline \SI{12.9}{\second}. Measured inside nginx with a log line around every
\texttt{SSL\_do\_handshake} call. Dashed line: 95\,\% of the fleet back
\evd{H}.}
\label{fig:ww}
\end{figure*}

\paragraph{Where the gateway's time goes} To see the waste itself we rebuilt
the Pi's stock and patched nginx with a log line around every
\texttt{SSL\_do\_handshake} call, recording how long the call took and whether
the client had already closed, the same poll as the check without acting on
it. The instrumented gateway served \num{40.94} handshakes per second, as the
plain builds do (40.95 to 41.03), and its bursts lay in the
bands hashed in advance: 264.7 and \SI{57.3}{\second} to bring 95\,\% of the
fleet back, against 265.6 and 57.7 predicted. In the five stock bursts 75.6 to
\SI{75.7}{\percent} of the handshake time, about 152 of \SI{201}{\second},
went to clients that had left (the time is the elapsed time inside the
\texttt{SSL\_do\_handshake} calls, which on the saturated core matched the
server's CPU time over each burst within \SI{0.1}{\second}), where
the event model predicted \SI{75.8}{\percent}; with the check the share was
\SI{0.2}{\percent}. Figure~\ref{fig:ww} shows when: from about 20 to
\SI{173}{\second} after the first ClientHello, the stock gateway's core does
nothing for a device that is still waiting.

\paragraph{Devices that leave silently} A device that loses coverage sends
neither a FIN nor a reset, and the check cannot see it. A second check of
about twenty lines covers that case: before the first
\texttt{SSL\_do\_handshake}, the patched nginx reads \texttt{TCP\_INFO} and
skips the handshake if the connection has received nothing for at least the
device deadline (\texttt{tcpi\_last\_data\_recv}). For a client whose last
segment was its ClientHello, as here, that is the ClientHello's age, and such
a device has given up whether or not it said so. It is a heuristic, not a
timestamp: a fragmented or delayed ClientHello, or data after it, makes it
see less than the attempt's age, which errs towards serving. We tested both on the Raspberry Pi of
Section~\ref{sec:baselines}, with devices that release their socket through
\texttt{TCP\_REPAIR}, which sends nothing, and whose namespace drops every
reset they would send later, so the gateway hears nothing at all
(Table~\ref{tab:sd}). Four expectations were hashed with the predictions,
and all held. With silent devices the patched gateway collapsed as stock
nginx did: 8 to 179 devices per burst used up all their attempts, in two of
five bursts of each arm 95\,\% of the fleet never came back, and in the
others it took \SI{241}{\second} or more. With the age check added the fleet
was back in \SI{58.6}{\second} on a third of the CPU, no device was lost,
and every burst matched the \emph{dropped} prediction; with ordinary
closes it behaved as the first check alone does on the same host (56.9
against \SI{57.3}{\second}). The age check needs the
device deadline, which an operator who configures the devices knows; the
first check needs neither a deadline nor a capacity estimate. One burst, cut short when the Pi restarted, was
replaced under the same predictions (Supplementary Section~S24).

\begin{table*}[t]
\centering
\caption{Devices that leave silently, as after a loss of coverage, on the Raspberry Pi: one core serving HQC-192, \num{2000} devices over \SI{5}{\second}, \SI{100}{\milli\second} one way, deadline \SI{12.9}{\second} ($0.4\,T_{\mathrm{crit}}$). \emph{Silent}: the device releases its socket without a FIN or a reset and answers nothing afterwards. The age check skips a handshake whose ClientHello has waited at least the device deadline. \emph{Rule}: the event model's rule the prediction used, hashed before the bursts. Five bursts per row; medians. \emph{95\,\% back}: time until \num{1900} of the \num{2000} devices had reconnected, median over five bursts; n.r.: never reached because more than 100 devices used up their six attempts; $\ge$: a lower bound, where one burst's per-device record was overwritten. \emph{In band}: bursts inside the prediction's band; \emph{surv.}, the pre-stated test, on the 95th percentile among devices that came back; \emph{fleet}, the same band applied to the whole-fleet 95\,\% point, a range where a lower bound leaves it open. \emph{Lost}: devices that used up their attempts, median per burst \evd{H}.}
\label{tab:sd}
\footnotesize
\setlength{\tabcolsep}{3.5pt}
\begin{tabular}{lllrrrrrrr}
\toprule
 & & & & & \multicolumn{2}{c}{In band} & & & \\
\cmidrule(lr){6-7}
Gateway & Leaves & Rule & 95\,\% back (s) & Pred. & surv. & fleet & Timeouts & Lost & CPU (s) \\
\midrule
Stock nginx & silent & served & $\ge$274 (2/5 n.r.) & 265.5 & 4/5 & 2--3/5 & 5894 & 98 & 171.5 \\
Patched nginx & silent & served & $\ge$246 (2/5 n.r.) & 265.5 & 3/5 & 2--3/5 & 5746 & 89 & 165.7 \\
Patched, with age check & silent & dropped & 58.6 & 57.9 & 5/5 & 5/5 & 1972 & 0 & 58.6 \\
Patched, with age check & FIN & dropped & 56.9 & 57.9 & 5/5 & 5/5 & 1809 & 0 & 55.9 \\
\bottomrule
\end{tabular}
\end{table*}

\paragraph{In the library or in each terminator?} The two checks need only
the socket, so they can live in the TLS library. We placed them inside
OpenSSL~3.5.8, just before it hands a parsed ClientHello to the server's
callback, on the socket it reads from, and ran the unmodified nginx binary
against the rebuilt library. HAProxy and Apache, however, wrap their sockets
in BIOs of their own, so OpenSSL never sees one: inside an unmodified HAProxy
the rebuilt library met 775 handshakes without a socket in a short test and
dropped none. For such terminators the checks belong in their own code, about
twenty lines beside HAProxy's existing \texttt{SO\_ERROR} check and the same
before \texttt{SSL\_accept} in Apache's mod\_ssl. In Apache httpd~2.4.65 on
the Pi, one process with 64 threads on one core, the connection-state check
brought 95\,\% of the fleet back in \SI{60.9}{\second} against
\SI{266.5}{\second} without it and skipped about \num{1520} abandoned
handshakes per burst, and both expectations hashed before the bursts held
(Supplementary Section~S53). On the Pi, with hashed predictions and three expectations that
all held (Table~\ref{tab:lb}), unmodified nginx on the rebuilt library and
the patched HAProxy both followed the \emph{dropped} rule under ordinary
closes and silent departure, 57.3 to \SI{58.8}{\second} to bring 95\,\% of
the fleet back, while stock HAProxy with silent devices took
\SI{265}{\second} where it got there at all, never did in two of five bursts,
and lost 380 devices in all. A library fix can therefore reach servers that
give the library their socket, as nginx does, though we tested only nginx;
the others need the same few lines at their own layer
(Supplementary Section~S27).

\begin{table*}[t]
\centering
\caption{The two checks placed in the TLS library or in the terminator, on the Raspberry Pi: \num{2000} devices over \SI{5}{\second}, one core serving HQC-192, \SI{100}{\milli\second} one way, deadline and age threshold \SI{12.9}{\second}. \emph{Checks in}: OpenSSL~3.5.8 rebuilt with them and loaded by the unmodified nginx binary, or HAProxy~3.2.0's \texttt{ssl\_sock.c}. \emph{95\,\% back}: time until \num{1900} of the \num{2000} devices had reconnected; n.r.: never reached. \emph{In band}: bursts inside the prediction's band; \emph{surv.}, the pre-stated test, on the 95th percentile among devices that came back; \emph{fleet}, the same band applied to the whole-fleet 95\,\% point. \emph{Dropped}: handshakes the checks skipped per burst. Predictions hashed before the bursts; five bursts per row, medians \evd{H}.}
\label{tab:lb}
\footnotesize
\setlength{\tabcolsep}{3pt}
\begin{tabular}{llllrrrrrrr}
\toprule
 & & & & & & \multicolumn{2}{c}{In band} & & & \\
\cmidrule(lr){7-8}
Terminator & Checks in & Leaves & Rule & 95\,\% back (s) & Pred. & surv. & fleet & Timeouts & Dropped & CPU (s) \\
\midrule
nginx, unmodified & OpenSSL & FIN & dropped & 57.3 & 58.1 & 5/5 & 5/5 & 1854 & 1533 & 56.5 \\
nginx, unmodified & OpenSSL & silent & dropped & 58.8 & 58.1 & 4/5 & 4/5 & 2028 & 1426 & 58.0 \\
HAProxy & none & silent & served & 265.3 (2/5 n.r.) & 265.7 & 3/5 & 2/5 & 5670 & 0 & 165.5 \\
HAProxy & HAProxy & silent & dropped & 58.8 & 58.1 & 5/5 & 5/5 & 1976 & 1530 & 58.6 \\
HAProxy & HAProxy & FIN & dropped & 57.5 & 58.1 & 5/5 & 5/5 & 1858 & 1542 & 56.6 \\
\bottomrule
\end{tabular}
\end{table*}

\paragraph{The recommended check} Table~\ref{tab:variants} collects the
variants. Before the first \texttt{SSL\_do\_handshake} call, close the
connection without computing if the client has closed or reset it, and, if
the operator has configured a device deadline, also if nothing has arrived
on it for that long. Repeat the connection-state test before every later
call until the gateway has sent its ServerHello, and no further. A TLS~1.3
client cannot finish a handshake before it has received the ServerHello, so a
FIN, reset or error seen before then means the handshake can never complete
and closing the connection loses nothing; after it, a FIN may only be a
half-close behind a Finished and a request. A HelloRetryRequest is a
ServerHello message with a fixed random value and does not end that window, so
the test also covers the second ClientHello. The patch records the first real
ServerHello the gateway writes through an OpenSSL message callback, about thirty
lines in all.

Two earlier placements show why the line matters. Repeating the test before
every call until the handshake completes closed, at low load, 114 to 141 of
300 connections whose clients had completed their handshakes and closed at
once, and with a short request and a FIN right behind the Finished it dropped
a valid client on the HelloRetryRequest path, 1 of 50 in CH and 1 of 200 again
in the session below; skipping the test once \texttt{SSL\_get\_state}
reported the server's Finished dropped one of 50 too, since that state is
transient (Supplementary Section~S51). We retain both as
experimental results, not as advice. The check before the ServerHello was
tested with expectations hashed and time-stamped in advance (session DF,
Supplementary Table~S50; Supplementary Section~S47), and all five
tests held. It answered all 400 half-closing clients, 200 on each path, and
logged no drop; at low load, with the ClientHello whole, in four pieces
\SI{0.4}{\second} apart or on the HelloRetryRequest path, all \num{1800}
devices completed at their first attempt with no drop. On the
HelloRetryRequest path under overload it brought 95\,\% of \num{2000}
devices back in \SI{53.4}{\second}, against 53.1 with the every-call test
and \SI{92.2}{\second} with the first-flight test, while skipping
the handshakes of \num{1848} to \num{1881} departed clients per burst. It keeps
all of the every-call test's speed without the false drops we observed with
it, in these tests; all of them used TLS~1.3 with early data off. With half the devices on twice the deadline, an age check at the
longest deadline cost nothing (54.5 against \SI{54.6}{\second}), and one at
the shortest slowed the long-deadline devices by \SI{11}{\percent} (36.6
against \SI{33.1}{\second}; Supplementary Section~S52). The connection-state part needs no capacity estimate and
no deadline; the age part needs the deadline, the longest one where devices
differ, and reads a kernel timer, not an authenticated deadline. Neither part
can stop a computation already running, and neither guarantees recovery
under arbitrary overload: on a slow link an attempt can expire while its
handshake is under way, which no check before the handshake sees.

\begin{table*}[t]
\centering
\caption{The variants of the check. \emph{Flights}: before which handshake
calls it runs. \emph{Needs}: what the operator must supply. All variants
close the connection without computing when the test fires \evd{H}.}
\label{tab:variants}
\footnotesize
\setlength{\tabcolsep}{3pt}
\begin{tabularx}{\linewidth}{@{}>{\raggedright\arraybackslash}p{0.2\linewidth}>{\raggedright\arraybackslash}X>{\raggedright\arraybackslash}p{0.15\linewidth}>{\raggedright\arraybackslash}p{0.13\linewidth}>{\raggedright\arraybackslash}p{0.17\linewidth}@{}}
\toprule
Variant & Test & Flights & Needs & Measured \\
\midrule
Connection state, nginx & \texttt{poll} without waiting for \texttt{POLLRDHUP}, \texttt{POLLHUP}, \texttt{POLLERR} & first & nothing & X4, V, Pi (Tables~\ref{tab:e1}, \ref{tab:bl}) \\
Connection state, until the ServerHello (recommended) & the same & every call until the server's first real ServerHello & nothing & Pi: overload and correctness, direct and HelloRetryRequest paths (Supplementary Table~S50) \\
Connection state, every call (experimental) & the same & every call until done & nothing & Pi, HelloRetryRequest (Table~\ref{tab:hr}); drops valid half-closing clients (Supplementary Table~S50) \\
Every call, exempt after the server's Finished (experimental) & the same, skipped once \texttt{SSL\_get\_state} is \texttt{TLS\_ST\_SW\_FINISHED} & every call until done & nothing & Pi (Supplementary Section~S51); still dropped 1 of 50 valid clients \\
Age, nginx & \texttt{tcpi\_last\_data\_recv} at least the device deadline & first & device deadline & Pi (Table~\ref{tab:sd}) \\
Both, in OpenSSL~3.5.8 & both tests on the socket the library reads & each parsed ClientHello & device deadline & Pi, unmodified nginx (Table~\ref{tab:lb}) \\
Both, in HAProxy~3.2.0 & both tests beside \texttt{SO\_ERROR} in \texttt{ssl\_sock.c} & first & device deadline & Pi (Table~\ref{tab:lb}) \\
Both, in Apache mod\_ssl & both tests before \texttt{SSL\_accept} & first & device deadline & Pi, connection state (Supplementary Section~S53); age compiled \\
\bottomrule
\end{tabularx}
\end{table*}

% =====================================================================
\section{Preparing the backup secret in advance}\label{sec:psk}
% =====================================================================

Dropping abandoned attempts stops a gateway wasting its capacity; it does not
make the fallback cheaper. A switch costs what it costs because every device
has to run HQC against the gateway at the moment ML-KEM is abandoned. It need
not. What a backup must supply is a shared secret that does not rest on the
broken assumption, and that secret can be established before it is needed:
each device runs one HQC-keyed handshake during normal operation, and after a
switch it presents a secret derived from that handshake beside an ordinary
ML-KEM share. TLS~1.3 offers two places to keep such a secret, and we
measured both.

\paragraph{Two realizations} In the first, both ends derive a 32-byte key
from the HQC-keyed session with the TLS exporter~\cite{rfc8446}, the gateway
stores it under the device's identity (Table~\ref{tab:pskvariants} gives the
labels and identities of each variant we ran), and after a switch the device offers
it through TLS~1.3's external pre-shared-key interface in
\texttt{psk\_dhe\_ke} mode. In the second, the gateway issues ordinary session
tickets in the HQC-keyed session, and after a switch the device resumes one
of them, again in \texttt{psk\_dhe\_ke} mode with an ML-KEM-768 share. In
both, the key schedule mixes the HQC-derived secret with the fresh ML-KEM
secret, and no certificate is sent. The pattern is not new: EDHOC with
pre-shared keys derives a resumption key with an exporter~\cite{edhocpsk},
Rosenpass feeds a post-quantum key into WireGuard~\cite{rosenpass}, IKEv2
mixes in provisioned post-quantum keys~\cite{rfc8784}, and RFC~9973 adds an
external key to a certificate-authenticated TLS~1.3 handshake as a quantum
hedge~\cite{rfc9973}. RFC~9973 leaves how the external key is established
out of scope and refuses resumption keys alongside its extension; our
exporter key is derived from an earlier TLS session and our second variant
is resumption, so we use only TLS~1.3's own interface~\cite{rfc8446} and
claim no conformance to RFC~9973. What is new is the role, a secret
from the \emph{backup} mechanism held in reserve so that a switch costs the
gateway less than normal operation, and the measurement of what that does to
a fleet.

\paragraph{What it protects, and what it does not} The binder proves the
device holds the secret and the server's Finished proves the gateway does, so
a gateway that has switched need not sign. Table~\ref{tab:contract} sets out
what an attacker must hold to defeat the scheme and what then remains
protected. Three points need care. First, the prepared secret is minted once
and then reused, so after a break of ML-KEM the sessions of a device rest on
that one secret, not on a fresh HQC exchange per session. Second, renewing a
ticket by resumption keeps its provenance, since the new ticket's secret
comes from a key schedule that includes the old one, but it adds no
independent HQC secret: an attacker who has the old secret and can break the
ML-KEM share follows the whole chain. Only a fresh HQC handshake, a remint,
ends an exposure. Third, the minting handshake must happen before the break
is known and be authenticated by something the attacker cannot forge at that
time; RSA authentication of our minting runs says nothing about minting after
an active attacker can break it. Both realizations inherit the analysis of
TLS~1.3's \texttt{psk\_dhe\_ke} mode~\cite{dowling21} and its known limits
under ticket-key compromise~\cite{aviram19}; we add no formal proof.

\begin{table*}[t]
\centering
\caption{The deployment contract for prepared secrets: what an attacker
holds, what that does to sessions made after the switch, and what restores
protection. \emph{Key table}: the gateway's exporter-derived keys;
\emph{ticket key}: the key that encrypts tickets issued in HQC-keyed
sessions \evd{I}.}
\label{tab:contract}
\footnotesize
\begin{tabularx}{\linewidth}{@{}>{\raggedright\arraybackslash}p{0.27\linewidth}>{\raggedright\arraybackslash}X>{\raggedright\arraybackslash}p{0.25\linewidth}@{}}
\toprule
Attacker holds & Sessions after the switch & Restored by \\
\midrule
A break of ML-KEM & Confidential: the prepared secret supplies what the ML-KEM share no longer does. No per-session HQC exchange. & -- \\
A break of ML-KEM and, later, the key table or the ticket key & Exposed: every recorded session keyed from the stolen secrets, from their minting on, and later ones until they are replaced; renewed tickets included & A remint by a fresh HQC handshake \\
The key table or ticket key, ML-KEM intact & Confidential through the ML-KEM share, but the attacker can pose as either end to the other & A remint, and revoking the stolen identities \\
Forged authentication of the minting handshake & Nothing for that device: its prepared secret is the attacker's & Minting authenticated by a signature that holds at the time \\
Suppressed or corrupted prepared secrets at the switch & Must not end in an ML-KEM-only handshake: the switched gateway refuses it, and the device falls back to the reactive switch to HQC & Gateway policy \\
\bottomrule
\end{tabularx}
\end{table*}

\paragraph{Operating the secrets} RFC~9257 gives the operational rules for
external keys~\cite{rfc9257}, and our design follows them where they apply:
each key belongs to one device and one gateway service and is used with one
hash. We do not use the importer of RFC~9258~\cite{rfc9258}, which binds an
external key to a target protocol and key-derivation function; our keys
serve TLS~1.3 with SHA-256 only, and a gateway that serves several tenants
or hashes should import them. A ticket's lifetime is capped at seven
days~\cite{rfc8446}, so tickets must be renewed at least weekly; an exporter
key has no protocol limit, and the minting interval is the operator's
choice. The gateway must accept HQC-keyed tickets and refuse ML-KEM-keyed
ones, so the two need separate ticket keys from the start; the exporter table
holds only HQC-derived keys. After the switch the gateway loads only the HQC
ticket key, and it must also refuse a full handshake that is not on an HQC
group: a ticket it cannot decrypt otherwise falls back to a full ML-KEM
handshake, which our policy tests showed on the build that checked only for
the presence of a key (Supplementary Section~S51). The build
that refuses such handshakes failed closed in every case we tested in
advance: unknown, expired and wrong-provenance credentials, a wrong key, a
binder altered or cut to the wrong length, and tickets whose key had been
retired, while tickets under a key kept for decryption after a rotation
still resumed. An external key's identity travels in the clear
in every ClientHello, while a single-use ticket does not repeat; deriving the
identity afresh at each minting limits linking to one interval. Early data
was off in every experiment, nginx's default, and has no place in the design:
0-RTT keys come from the pre-shared key alone, without the ML-KEM share. The
demonstrator pins \texttt{TLS\_AES\_128\_GCM\_SHA256}; a deployment of
HQC-192 or HQC-256 would pair the key with
\texttt{TLS\_AES\_256\_GCM\_SHA384}, so that the comparison with a reactive
switch at those categories holds at the level of the whole handshake. A
device that missed the minting falls back to the reactive switch, which the
patched terminator keeps from collapsing.

The demonstrator's gateway enforces this policy only partly. Its rule refuses
a ClientHello that offers neither a pre-shared key nor an HQC group, so a
device that offers some key extension gets through even when the key itself
is not accepted. In tests with expectations hashed in advance (Supplementary
Section~S51), 50 of 50 devices with an unknown key identity, a
SHA-384 suite or a ticket minted under ML-KEM completed on ML-KEM-768 alone.
A second build that refuses any full handshake not on an HQC group closed
that gap: those devices, a wrong key and an expired ticket were all refused,
while valid keys, valid tickets and unprepared devices on HQC-192 still
completed, 50 of 50 each.

\paragraph{The switch on the policy build} We then ran the switch on that
second build (session PS, Supplementary Table~S49; Supplementary
Section~S46); all four tests hashed and time-stamped in advance
held. With exporter keys and with tickets minted in HQC-192 sessions, every
one of the \num{2000} devices in each of ten bursts came back with its
prepared secret, 95\,\% of the fleet within \SI{5.55}{\second} as predicted,
and the gateway spent \SI{0.91}{\second} of CPU per burst against 0.90 on the
first build. With half the fleet prepared and arrivals mixed, the prepared
devices used their keys, the others completed full HQC-192 handshakes, none
completed on ML-KEM-768 without a key, and the fleet was back in
\SI{24.0}{\second} against 24.4 predicted. Three hundred devices holding keys
the gateway did not have were each refused once with a TLS alert, discarded
the key and completed on HQC-192; the first build completed the same devices
on ML-KEM-768 alone. Table~\ref{tab:policy} states the three outcomes the
policy build allows. The prepared-secret results therefore hold on the build
that enforces the policy. They rest on SHA-256 keys and
\texttt{TLS\_AES\_128\_GCM\_SHA256}; a deployment at HQC-192 or HQC-256
strength would pair SHA-384 keys with \texttt{TLS\_AES\_256\_GCM\_SHA384},
which we did not measure.

\begin{table*}[t]
\centering
\caption{What the policy-enforcing gateway does with each ClientHello after a
switch, and where it was tested on the Pi \evd{H}.}
\label{tab:policy}
\footnotesize
\setlength{\tabcolsep}{3pt}
\begin{tabularx}{\linewidth}{@{}>{\raggedright\arraybackslash}p{0.2\linewidth}>{\raggedright\arraybackslash}X>{\raggedright\arraybackslash}X>{\raggedright\arraybackslash}p{0.17\linewidth}@{}}
\toprule
Outcome & The device offers & The gateway & Tested \\
\midrule
Prepared session & a key it holds or a ticket under a key it holds, with an ML-KEM-768 share & completes with the prepared secret and the ML-KEM-768 share & PS, CK, CT \\
Full HQC handshake & no acceptable secret, an HQC group & completes on HQC; no secret is needed & PS, CT \\
Refused & no acceptable secret, ML-KEM-768 only & refuses with an alert; the device must try again on HQC & PS, CK, CT \\
\bottomrule
\end{tabularx}
\end{table*}

\paragraph{Implementation} A demonstrator checks the exporter sequence on
hosts V and X4, including refusal of a wrong key. For the gateway, a second nginx
patch derives each device's key from a master secret and the identity the
device presents (standing in for the stored table) and, when switched,
refuses any ClientHello without a pre-shared key. OpenSSL accepts an external
key only with a cipher suite whose hash matches the key's; our demonstrator
associates SHA-256 with the key and pins \texttt{TLS\_AES\_128\_GCM\_SHA256}.
A client that offers the key with no compatible suite gets a full handshake
without it, so a switched gateway must refuse that handshake as it refuses
any other that uses no prepared secret (Table~\ref{tab:contract}). The resumption variant needs
no change to nginx.

\begin{table*}[t]
\centering
\caption{The prepared-secret variants measured. \emph{Identity}: what the
device presents; \emph{key}: how both ends obtain it. Every variant runs in
\texttt{psk\_dhe\_ke} mode beside an ML-KEM-768 share, with
\texttt{TLS\_AES\_128\_GCM\_SHA256}; early data was off throughout \evd{H}.}
\label{tab:pskvariants}
\footnotesize
\setlength{\tabcolsep}{3pt}
\begin{tabularx}{\linewidth}{@{}>{\raggedright\arraybackslash}p{0.17\linewidth}>{\raggedright\arraybackslash}X>{\raggedright\arraybackslash}X>{\raggedright\arraybackslash}p{0.2\linewidth}@{}}
\toprule
Variant & Identity & Key & Where measured \\
\midrule
Exporter demonstrator & the device identity & exporter, label \texttt{EXPORTER-pq-fallback-psk}, the identity as context & hosts V and X4: key agreement, refusal of a wrong key \\
Derived stand-in & \texttt{dev-}\emph{n} & HMAC-SHA-256 of a gateway master secret and the identity, standing in for a stored table & switch bursts on V (Table~\ref{tab:psk}), partial preparation (Table~\ref{tab:pp}) \\
Key store & 16 bytes from the exporter, label \texttt{EXPERIMENTAL hqc-fallback id}, no context & 32 bytes from the exporter, label \texttt{EXPERIMENTAL hqc-fallback key}, no context; the gateway keeps a hash table & Pi: \num{2000} devices minted, switch bursts (Table~\ref{tab:ex}) \\
Session tickets & the ticket & the resumption secret of the HQC-192 session; one ticket key in the bursts & X5 and V (Table~\ref{tab:prepared}), Pi (Table~\ref{tab:ex}) \\
\bottomrule
\end{tabularx}
\end{table*}

\begin{table*}[t]
\centering
\caption{What the gateway pays per handshake after a switch, with one nginx~1.28.0 worker pinned to a saturated core and the clients on the other cores (medians of three runs). The pre-positioned handshake carries no certificate. \emph{Flight}: the server's first flight in bytes on host V. On host X4 the PSK runs left the core 61 to 77\,\% busy, so their rates were client-limited; the CPU per handshake is measured directly and does not depend on that \evd{H}.}
\label{tab:psk}
\small
\setlength{\tabcolsep}{4pt}
\begin{tabular}{lrrrrr}
\toprule
 & \multicolumn{2}{c}{Host V (AArch64)} & \multicolumn{2}{c}{Host X4 (x86-64)} & \\
\cmidrule(lr){2-3}\cmidrule(lr){4-5}
Server path after the switch & ms & $\times$ primary & ms & $\times$ primary & Flight (B) \\
\midrule
Primary: ML-KEM-768, RSA-2048 & \num{0.840} & 1.00 & \num{0.697} & 1.00 & \num{2365} \\
\midrule
Reactive: HQC-128, stock provider & \num{3.98} & 4.73 & \num{6.04} & 8.67 & \num{5710} \\
Reactive: HQC-192, stock provider & \num{10.78} & 12.83 & \num{15.95} & 22.90 & \num{10255} \\
Reactive: HQC-256, stock provider & \num{25.56} & 30.43 & \num{36.75} & 52.75 & \num{15698} \\
\midrule
Reactive: HQC-128, patched provider & \num{3.38} & 4.02 & \num{4.33} & 6.22 & \num{5710} \\
Reactive: HQC-192, patched provider & \num{8.07} & 9.61 & \num{11.28} & 16.18 & \num{10255} \\
Reactive: HQC-256, patched provider & \num{16.55} & 19.70 & \num{25.00} & 35.88 & \num{15698} \\
\midrule
Pre-positioned: PSK + ML-KEM-768 & \num{0.135} & 0.16 & \num{0.292} & 0.42 & \num{1281} \\
Pre-positioned: PSK + X25519 & \num{0.188} & 0.22 & \num{0.278} & 0.40 & \num{225} \\
\bottomrule
\end{tabular}
\end{table*}

\begin{table*}[t]
\centering
\caption{Two ways to hold the HQC-derived secret: server CPU per handshake on one saturated nginx worker (medians of three runs) and the server's first flight. Neither prepared handshake sends a certificate; the resumed handshakes use tickets minted beforehand, in HQC-192 or in ML-KEM-768 sessions, and offer an ML-KEM-768 share. On host X5 the client side could not saturate the core for the prepared handshakes (core 59 to \SI{72}{\percent} busy), so their rates were client-limited; on host V the core was 95 to \SI{99}{\percent} busy. The CPU per handshake is measured directly \evd{H}.}
\label{tab:prepared}
\small
\setlength{\tabcolsep}{4pt}
\begin{tabular}{lrrrr}
\toprule
 & \multicolumn{2}{c}{Host X5} & \multicolumn{2}{c}{Host V} \\
\cmidrule(lr){2-3}\cmidrule(lr){4-5}
Server path after the switch & ms & Flight (B) & ms & Flight (B) \\
\midrule
Primary: full handshake, ML-KEM-768, RSA-2048 & \num{0.523} & \num{2381} & \num{0.808} & \num{2381} \\
PSK (HMAC stand-in) + ML-KEM-768 & \num{0.180} & \num{1281} & \num{0.125} & \num{1281} \\
Resumption, HQC-192 ticket + ML-KEM-768 & \num{0.219} & \num{1297} & \num{0.148} & \num{1297} \\
Resumption, ML-KEM-768 ticket + ML-KEM-768 & \num{0.219} & \num{1297} & \num{0.150} & \num{1297} \\
\bottomrule
\end{tabular}
\end{table*}

\paragraph{Cost to the gateway} On host V the pre-shared-key handshake
costs the gateway \SI{0.135}{\milli\second}, 30 to 190 times less than a
reactive switch to HQC with the stock provider and 25 to 123 times less with
the patched one (Table~\ref{tab:psk}); against the primary's own
\SI{0.84}{\milli\second} the saving is the signature, which any resumption
also skips. Measured against each other (Table~\ref{tab:prepared}), the
pre-shared key cost \SI{0.18}{\milli\second} per handshake on host X5
(the HMAC stand-in for an exporter-derived key; on the Pi the real key store
and tickets cost within \SI{10}{\percent} of the stand-in, Table~\ref{tab:ex})
and resumption with a ticket minted in an HQC-192 session
\SI{0.22}{\milli\second}, exactly what a ticket minted under ML-KEM costs; on
host V, with the core saturated, 0.125, 0.148 and \SI{0.150}{\milli\second}.
The choice between the two is therefore one of state, lifetime and privacy,
not of cost. The server's first flight shrinks from \num{2365} bytes to about
\num{1300}, and minting costs one HQC handshake per device per interval, paid
when the gateway is idle: \num{10000} devices minting weekly at host V's
saturated HQC-192 rate of 118 handshakes per second need \SI{85}{\second} of
core time a week.

\paragraph{The switch} We ran the reactive burst that collapsed hardest
on host V, D2 (\num{2000} devices, one core, \SI{3}{\second} deadlines,
\SI{100}{\milli\second} one way), with exporter keys, and a fleet twice its
size (\num{4000} devices), three bursts each, against predictions hashed
before they ran. Every device came back without a timeout, 95\,\% of each fleet
within 5.549 to \SI{5.554}{\second} against a prediction of
\SI{5.553}{\second}: the arrival window plus a refusal and one handshake. The
gateway's core spent 0.46 to \SI{0.50}{\second} of CPU on the \num{2000}-device fleet;
the same switch done reactively took \SI{112}{\second} on stock nginx and
\SI{33}{\second} on the patched one. 

These keys were derived on both sides from a master secret, a stand-in for a
table. On the Pi we replaced the stand-in with the real thing (Table~\ref{tab:ex};
Supplementary Section~S35, predictions hashed in advance): each of
\num{2000} devices made one HQC-192 handshake, the gateway and the device
exported the same identity and key from it, and the device kept the ticket the
gateway sent. Minting took \SI{24.3}{\milli\second} of gateway CPU per
device. At the switch, with every first attempt refused and a
\SI{12.9}{\second} deadline, a gateway reading the keys from a hash table, a
gateway resuming the tickets and the stand-in each brought 95\,\% of the fleet
back in \SI{5.55}{\second} in every burst, as predicted, with no timeout,
every device using its prepared secret and \SI{0.45}{\milli\second} of
gateway CPU per device in all three. With the secret prepared, a switch to the
backup costs the gateway less than a normal day.

\begin{table*}[t]
\centering
\caption{Prepared secrets from a real store and from tickets on the Raspberry Pi: \num{2000} devices, each minted by one HQC-192 handshake, all prepared, one core, \SI{100}{\milli\second} one way, deadline \SI{12.9}{\second}, every first attempt refused. Predictions hashed before the bursts; five bursts per row. \emph{CPU}: the gateway's CPU per device, median over the bursts, including the refused attempt and the tickets sent after each handshake (resolution about \SI{0.005}{\milli\second}) \evd{H}.}
\label{tab:ex}
\footnotesize
\setlength{\tabcolsep}{2.6pt}
\resizebox{\textwidth}{!}{\begin{tabular}{lrlrlrrr}
\toprule
Prepared secret & 95\,\% back & Bursts (s) & Pred. & Band & Timeouts & Lost & CPU (ms) \\
\midrule
Exported key, hash table & 5.551 & 5.546, 5.551, 5.553, 5.554, 5.551 & 5.55 & 5.007--6.142 & 0 & 0 & 0.450 \\
Session ticket & 5.551 & 5.545, 5.551, 5.553, 5.550, 5.551 & 5.55 & 5.007--6.142 & 0 & 0 & 0.450 \\
HMAC stand-in & 5.551 & 5.546, 5.552, 5.553, 5.550, 5.551 & 5.55 & 5.007--6.142 & 0 & 0 & 0.450 \\
\bottomrule
\end{tabular}}
\end{table*}

\paragraph{Preparing part of the fleet} Not every device will hold the
secret when the switch comes: some miss the minting interval, some are new,
some were offline. Every first attempt is refused alike, so when a fraction
$f$ of the fleet is prepared the fallbacks the refusals pace carry the mean
cost $(1-f)s_f + f s_p$. Eq.~(\ref{eq:tsafe}) holds with that mean in place
of $s_f$ for a fluid in which prepared and unprepared devices are mixed
evenly in time, and Eq.~(\ref{eq:tcrit}) can be applied with it as an
estimate, no more. The smallest $f$ for which $T_{\mathrm{safe}}(f) \le T$ is
then a sufficient prepared fraction under the assumptions of
Eq.~(\ref{eq:tsafe}), not a necessary one; the smallest for which
$T_{\mathrm{crit}}(f) \le T$ estimates how much may suffice. Coverage alone
does not decide the outcome: if the unprepared devices arrive together, as
they might after a regional outage or with an old batch of devices, they load
the core at the full $s_f$ for as long as they arrive, and the fleet-wide
mean understates that load. Because $s_p \ll s_f$, each is close to $1 - \rho^{*}/\rho$, where
$\rho^{*}$ is the load at which the rule meets the deadline. We tested this on the Pi with one
core of stock nginx serving both kinds of device, \num{2000} devices and the
Pi's \SI{12.8}{\second} deadline ($0.4\,T_{\mathrm{crit}}$), at five prepared fractions fixed in advance
(Table~\ref{tab:pp}). The bound put the safe fraction at \SI{65.5}{\percent}, so
\SI{66}{\percent} rounded up, the estimate at \SI{52}{\percent}. The event model, extended to a mixed fleet and identical
to the original when no device is prepared, was hashed with three
expectations; two held and one failed. The failed one required timeouts in
every burst at each fraction whose deadline lay below its estimated edge,
and at \SI{50}{\percent}, where the deadline was 0.94 of that edge, no burst
timed out (the analysis script, written after the hash, tested only fractions
below 0.8 of the edge and reported it as held; we report the hashed wording). With no device prepared the gateway collapsed as
in Table~\ref{tab:bl}, 95\,\% of the fleet back in \SI{265}{\second}; with \SI{40}{\percent}
prepared it still timed out but recovered in \SI{41}{\second}; with
\SI{50}{\percent}, just below the estimate's fraction, no burst timed out and the
fleet was back in \SI{24}{\second}; with \SI{80}{\percent}, in
\SI{10.5}{\second}. Every burst lay in the model's band, and prepared and
unprepared devices came back within a second of each other in these
bursts. At \SI{50}{\percent} the estimate was slightly pessimistic, and the
event model expected timeouts in only \SI{6}{\percent} of its seeds; ten
bursts without a timeout, five here and five with mixed arrivals in the later
session below, cannot show that such a risk is small, so the
\SI{50}{\percent} result is an observation on this host, and the bound's
\SI{66}{\percent} is the share to plan with when devices arrive mixed,
before any margin for error in the measured costs. A
partly prepared fleet thus buys most of the benefit, and an operator can
compute from measured costs a share that suffices under those
assumptions. A later session tested the clustering in advance (Supplementary
Section~S50). With half the fleet prepared and arrivals mixed,
no burst timed out; with the unprepared half arriving first, or the prepared
half first, every burst did (medians of \num{1271} and 268 timeouts); and
with \SI{65}{\percent} prepared and the unprepared devices first, none did;
we had rounded the bound's \SI{65.5}{\percent} down when we hashed that
session, so this arm lay just below the bound's share. All five medians lay within \SI{2}{\percent} of the
model's.

\begin{table*}[t]
\centering
\caption{A fleet in which only some devices hold the prepared secret, on the Raspberry Pi: \num{2000} devices over \SI{5}{\second}, one core of stock nginx serving both prepared (pre-shared key with ML-KEM-768) and unprepared (HQC-192) devices, \SI{100}{\milli\second} one way, deadline $T = \SI{12.8}{\second}$. $T_{\mathrm{crit}}(f)$ from Eq.~(\ref{eq:tcrit}) with the mean fallback cost $(1-f)s_f + f s_p$; the formula's critical fraction is $f^{*} = 0.52$. \emph{Pred.}: the event model extended to a mixed fleet, 200 seeds, hashed before the bursts; \emph{In band}: bursts within its 5th to 95th percentile, widened by \SI{10}{\percent}. The 95\,\% points of the two groups are medians over the five bursts \evd{H}.}
\label{tab:pp}
\footnotesize
\setlength{\tabcolsep}{3pt}
\begin{tabular}{rrrrrrrrrr}
\toprule
 & & & \multicolumn{3}{c}{95\,\% back (s)} & & \multicolumn{2}{c}{95\,\% back (s)} & \\
\cmidrule(lr){4-6}\cmidrule(lr){8-9}
Prepared (\%) & $T_{\mathrm{crit}}(f)$ & $T/T_{\mathrm{crit}}$ & Meas. & Pred. & In band & Bursts timing out & Prep. & Unprep. & CPU (s) \\
\midrule
0 & 32.1 & 0.40 & 264.7 & 265.2 & 5/5 & 5/5 & -- & 264.7 & 201.4 \\
40 & 17.2 & 0.74 & 40.8 & 39.2 & 5/5 & 5/5 & 40.7 & 40.9 & 41.4 \\
50 & 13.6 & 0.94 & 24.4 & 24.4 & 5/5 & 0/5 & 24.4 & 24.3 & 24.7 \\
60 & 10.1 & 1.26 & 19.7 & 19.8 & 5/5 & 0/5 & 19.6 & 19.7 & 19.8 \\
80 & 3.6 & 3.59 & 10.5 & 10.7 & 5/5 & 0/5 & 10.5 & 10.6 & 10.2 \\
\bottomrule
\end{tabular}
\end{table*}

% =====================================================================
\section{Against what an operator could do instead}\label{sec:baselines}
% =====================================================================

Two simpler measures could prevent the collapse. An operator who controls
the directive can spread it over a longer window, and any gateway can admit
new connections no faster than it can serve them. We ran both against stock
and patched nginx on the same collapsing switch, a deadline of
$0.4\,T_{\mathrm{crit}}$, five bursts per arm, on three hosts: X5 without
added delay, V with \SI{100}{\milli\second} one way, and a Raspberry Pi~5 on
bare metal with the same delay, where HQC-192 runs as reference code at
\num{40.9} handshakes per second. The event model's predictions for the
stock, patched and staggered arms were hashed beforehand, with three
expectations: stock nginx collapses, the patched and staggered arms fall in
their bands, and admission control uses at most \SI{20}{\percent} more CPU
than the patch
(Table~\ref{tab:bl}). All three held on every host.

\begin{table*}[t]
\centering
\caption{Our terminator remedy against two things an operator could do instead, on the same collapsing reactive switch: one core serving HQC-192, deadline $0.4\,T_{\mathrm{crit}}$ of stock nginx; X5 \num{1500} devices without added delay; V and Pi \num{2000} devices with \SI{100}{\milli\second} one way; admission at the HQC-192 capacity measured before the session. Five bursts per row; medians. \emph{Pred.}: the event model's 95\,\% point, hashed before the bursts (no model for admission control); \emph{In band}: bursts within the model's 5th to 95th percentile range, widened by \SI{10}{\percent}. CPU: server CPU over the burst \evd{H}.}
\label{tab:bl}
\footnotesize
\setlength{\tabcolsep}{3.5pt}
\begin{tabular}{llrrrrrr}
\toprule
 & & \multicolumn{4}{c}{Seconds to 50 / 95\,\% back} & & \\
\cmidrule(lr){3-6}
Host & Gateway and policy & p50 & p95 & Pred. & In band & Timeouts & CPU (s) \\
\midrule
X5 & Stock nginx & 46.0 & 61.6 & 60.5 & 5/5 & 2989 & 51.2 \\
X5 & Patched nginx & 10.1 & 18.3 & 17.3 & 5/5 & 664 & 18.8 \\
X5 & Stock, directive over \SI{20}{\second} & 10.1 & 19.1 & 19.1 & 5/5 & 0 & 17.8 \\
X5 & Stock, SYN admission at capacity & 13.2 & 27.9 & -- & -- & 1344 & 17.6 \\
\midrule
V & Stock nginx & 58.2 & 102.9 & 67.1 & 0/5 & 4899 & 66.8 \\
V & Patched nginx & 16.4 & 33.9 & 33.1 & 5/5 & 2333 & 30.5 \\
V & Stock, directive over \SI{20}{\second} & 11.0 & 20.2 & 20.0 & 5/5 & 0 & 20.1 \\
V & Stock, SYN admission at capacity & 15.5 & 31.4 & -- & -- & 2133 & 23.4 \\
\midrule
Pi & Stock nginx & 200.8 & 264.3 & 265.7 & 5/5 & 6278 & 200.2 \\
Pi & Patched nginx & 29.2 & 57.3 & 58.0 & 5/5 & 1846 & 56.4 \\
Pi & Stock, directive over \SI{20}{\second} & 25.3 & 83.8 & 77.8 & 5/5 & 1508 & 85.1 \\
Pi & Stock, SYN admission at capacity & 34.6 & 59.4 & -- & -- & 1856 & 48.6 \\
\bottomrule
\end{tabular}
\end{table*}

Stock nginx collapsed on every host, and the patch made recovery 3.4, 3.0
and 4.6 times faster. On the Pi the model predicted the collapse within
\SI{1}{\percent} (264 against \SI{266}{\second}), and the capacity measured
after the session matched the one before; on V the stock bursts collapsed
further than predicted, 103 against \SI{67}{\second}, because, as in the
boundary bursts, the capacity measured before the session was 9 to
\SI{15}{\percent} high. The two simpler measures each won somewhere and lost
somewhere. Spreading the directive over \SI{20}{\second} instead of five
matched the patch on X5 (19.1 against \SI{18.3}{\second}) and beat it on V
(20.2 against 33.9), but on the Pi the fleet needs \SI{49}{\second} of core
time, the window was too short, and recovery took \SI{83.8}{\second} against
the patch's 57.3; a window sized to the Pi's capacity brought the fleet back
in \SI{47.9}{\second} even with a \SI{4}{\second} deadline (below). Admitting connections at the measured
capacity by dropping SYNs beyond it, one form of admission control among
several, cost
recovery on X5 (27.9 against \SI{18.3}{\second}), because refused SYNs return
only after the client's retransmission timer and the gateway idles while
devices wait, but on the slow links it came within \SI{4}{\percent} of the
patch or better (31.4 against 33.9 on V, 59.4 against 57.3 on the Pi) with
less CPU: on a link with delay an attempt can also expire while its
handshake is under way, which the check cannot see, and admission keeps the
queue short enough that fewer do.

\paragraph{A stagger sized from the wrong capacity} By Eq.~(\ref{eq:tsafe})
a fleet staggered over $W = N s_f/(kS)$, from a capacity overstated $k$ times,
meets the sufficient condition while $(k-1)/k \le (T - \max(L,R) - N s_r/S)\,S/(N s_f)$;
on the Pi with a \SI{4}{\second} deadline that allows $k$ up to 1.075. We staggered the
Pi's fleet from its measured capacity and from capacities 20 and
\SI{35}{\percent} too high, on stock and patched nginx, with predictions
hashed in advance (Table~\ref{tab:ce}). Sized correctly, the
stagger brought the fleet back in \SI{47.9}{\second} without a timeout. At
\SI{35}{\percent} too high stock nginx collapsed, \SI{235}{\second} against
241 predicted, and the check cut that to \SI{88.8}{\second}. At
\SI{20}{\percent} the stock gateway lost 388 attempts per burst to timeouts
but slowed only to \SI{56.6}{\second}, where the model expected \num{2320}
timeouts and \SI{106}{\second}, so the expectation that the check would cut
recovery there by a fifth failed (\SI{52.6}{\second}). Here the event model was pessimistic close to the threshold, as in the
direct-path bursts of Section~\ref{sec:refusal}; deep in overload it predicted
recovery within a few percent, though at $k = 1.35$ it over-counted the
timeouts as well: a measured median of \num{4814} per burst against a
predicted median of \num{5991}, with a range of \num{4903} to \num{6764}.

\begin{table*}[t]
\centering
\caption{A stagger sized from a capacity that is too high by a factor $k$, on the Raspberry Pi: the directive is spread over $W = N/(k c)$, $c$ the HQC-192 capacity measured at the start of the session (\num{40.96} handshakes per second), \num{2000} devices, one core, \SI{100}{\milli\second} one way, deadline \SI{4}{\second}. Eq.~(\ref{eq:tsafe}) rules out timeouts for $k \le 1.075$. Predictions hashed before the bursts; five bursts per row \evd{H}.}
\label{tab:ce}
\footnotesize
\setlength{\tabcolsep}{2.6pt}
\resizebox{\textwidth}{!}{\begin{tabular}{rrlrlrlrlr}
\toprule
$k$ & $W$ (s) & Gateway & 95\,\% back & Bursts (s) & Pred. & Band & Timeouts & Pred. & Lost \\
\midrule
1.00 & 48.8 & stock & 47.9 & 47.9, 48.0, 47.8, 47.7, 47.9 & 48.9 & 43.8--54.5 & 0 & 0 (0--0) & 0 \\
1.20 & 40.7 & stock & 56.6 & 66.0, 56.6, 55.7, 55.5, 65.5 & 105.6 & 62.8--164.1 & 388 & 2320 (1112--3849) & 0 \\
1.20 & 40.7 & patched & 52.6 & 52.6, 52.8, 51.5, 52.9, 50.9 & 67.0 & 48.7--84.6 & 278 & 1137 (457--2098) & 0 \\
1.35 & 36.2 & stock & 235.2 & 236.7, 235.9, 234.6, 235.2, 230.1 & 241.2 & 202.4--277.9 & 4814 & 5991 (4903--6764) & 5 \\
1.35 & 36.2 & patched & 88.8 & 90.2, 88.5, 88.8, 88.8, 88.0 & 91.9 & 80.7--109.0 & 2583 & 3491 (2878--4006) & 0 \\
\bottomrule
\end{tabular}}
\end{table*}

\paragraph{Admission sized from the wrong capacity} Admission control could
fail the same way, so on the Pi we sized it from the measured capacity and
from capacities 15 and \SI{35}{\percent} too high, with three expectations
hashed and time-stamped before the bursts (Table~\ref{tab:ad};
Supplementary Section~S44); the event model has no admission
control, so no recovery time was predicted. Two expectations failed, both in
admission's favour. Dropping SYNs beyond 1.35 times the capacity slowed stock
nginx only to \SI{67.3}{\second}, from \SI{59.1}{\second} at the measured
rate, not by the half we expected, and the check then cut recovery to
\SI{58.6}{\second}, less than the third we expected. On our reading after the
bursts, a dropped SYN comes back only after the client's retransmission
timer, so an overstated rate still paces the fleet, while a stagger whose
window is too short does not. A limit on concurrent connections was as
insensitive to the error as expected (51.3 against \SI{53.0}{\second}) and the
fastest measure of all, but at every setting it lost 23 to 104 of the
\num{2000} devices per burst, whose attempts failed under its short listen
backlog until they had used up their tries; the backlog session below traced
such failures to resets, which we did not check in this session.

\begin{table*}[t]
\centering
\caption{Admission control sized from the measured capacity ($k = 1$) or from one overstated by 15 or \SI{35}{\percent}, on the Raspberry Pi (session AD): one core serving HQC-192 behind RSA-2048, \num{2000} devices over \SI{5}{\second}, \SI{100}{\milli\second} one way, every first attempt refused, deadline \SI{12.9}{\second} ($0.4\,T_{\mathrm{crit}}$). \emph{SYN rate}: new SYNs to the gateway accepted at $k c$ per second, the rest dropped. \emph{Concurrency}: nginx's \texttt{worker\_connections} set to $k c (T - \max(L,R))$ with a listen backlog of 64. \emph{Limit}: SYNs per second, or connections. The event model has no admission control, so nothing was predicted; three expectations were hashed and time-stamped before the bursts. \emph{95\,\% back}: whole fleet, five bursts and median; n.r.: never reached. \emph{Surv.}: 95th percentile among devices that came back. \emph{Lost}: devices that used up their attempts, per burst. \emph{CPU}: gateway CPU per burst, median \evd{H}.}
\label{tab:ad}
\resizebox{\textwidth}{!}{\begin{tabular}{lrrllrrrlr}
\toprule
Admission & $k$ & Limit & Gateway & 95\,\% back, bursts (s) & Median & Surv. & Timeouts & Lost per burst & CPU (s) \\
\midrule
SYN rate & 1.00 & 41/s & stock & 59.2, 59.3, 59.0, 58.9, 59.1 & 59.1 & 59.1 & 1848 & 0, 0, 0, 0, 0 & 48.6 \\
SYN rate & 1.00 & 41/s & check & 59.5, 58.9, 59.1, 59.2, 58.9 & 59.1 & 59.2 & 1826 & 0, 0, 0, 0, 0 & 48.6 \\
SYN rate & 1.15 & 47/s & stock & 63.0, 63.0, 62.7, 62.9, 63.2 & 63.0 & 63.0 & 1968 & 0, 0, 0, 0, 0 & 56.6 \\
SYN rate & 1.15 & 47/s & check & 60.8, 60.7, 60.5, 61.1, 60.7 & 60.7 & 60.8 & 1943 & 0, 0, 0, 0, 0 & 52.0 \\
SYN rate & 1.35 & 55/s & stock & 67.2, 67.3, 66.7, 67.3, 67.8 & 67.3 & 67.3 & 1766 & 0, 0, 0, 0, 0 & 62.5 \\
SYN rate & 1.35 & 55/s & check & 58.6, 58.4, 58.8, 58.4, 58.9 & 58.6 & 58.6 & 1633 & 0, 0, 0, 0, 0 & 50.5 \\
concurrency & 1.00 & 510 & stock & 49.9, 53.0, 49.0, 54.0, n.r. & 53.0 & 48.0 & 684 & 50, 41, 24, 82, 104 & 49.5 \\
concurrency & 1.00 & 510 & check & 48.6, 48.5, 48.6, 49.9, 48.1 & 48.6 & 46.1 & 601 & 37, 39, 74, 66, 58 & 47.8 \\
concurrency & 1.35 & 688 & stock & 53.1, 54.3, 51.3, 50.1, 49.3 & 51.3 & 48.5 & 687 & 93, 60, 56, 59, 35 & 50.0 \\
concurrency & 1.35 & 688 & check & 49.4, 47.2, 47.6, 47.6, 50.5 & 47.6 & 46.0 & 625 & 68, 23, 70, 74, 40 & 47.5 \\
\bottomrule
\end{tabular}}
\end{table*}

\paragraph{Admission without a capacity figure} Both forms above are sized
from the gateway's capacity. A third form needs none: the worker measures how
long each connection waited between \texttt{accept} and its first handshake
call and stops accepting while that wait exceeds a target, here
\SI{1}{\second}, so new connections queue in a listen backlog of 64 and,
beyond it, the kernel drops their SYNs (session AQ,
Supplementary Section~S49). Five tests were hashed and
time-stamped before the bursts; three held. Queue-delay admission brought
95\,\% of the fleet back in \SI{51.4}{\second}, 5.1 times faster than stock
nginx (\SI{264.0}{\second}), and together with the check in
\SI{50.7}{\second}, slightly faster than the check alone
(\SI{56.9}{\second}); stock nginx and the check lay in the event model's
bands. Both tests on lost devices failed: admission lost 33 to 82 devices per
burst on its own and 8 to 58 with the check, against an allowance of ten.
\num{1643} to \num{3265} attempts per burst failed outright instead of
timing out, and those failures used up the devices' six attempts, as the
concurrency limit's short backlog had done.

The admission arms had a listen backlog of 64 and the others one of
\num{8192}, so a further session ran all three with a backlog of 64 and
recorded the kernel's TCP counters (session AB, Supplementary
Section~S45). The short backlog alone did what the admission
seemed to do. Stock nginx brought 95\,\% of the fleet back in
\SI{50.1}{\second} instead of \SI{264}{\second}, the check in 47.5 and
queue-delay admission in \SI{52.2}{\second}, and all three lost devices: 37
to 87, 26 to 92 and 25 to 97 per burst. Our two tests that the short backlog
alone would lose almost none failed; the test that admission would lose
devices again held. In every burst the gateway's listen queue overflowed
about \num{33000} times, the kernel fell back on SYN cookies, and the
gateway sent \num{2053} to \num{3521} resets, close to the
\num{1967} to \num{3464} resets that ended the devices' attempts. On our
reading of these counters, which is not a trace of each connection, a full
accept queue paces the fleet the way admission does, and the resets it
causes cost the devices their attempts, whatever runs above it. The
queue-delay controller added nothing measurable to the short backlog; we draw
no conclusion about adaptive admission in general from it.

\paragraph{Clients already connected} A switch also reaches the clients that
are still connected and simply want service. We kept 50 clients on one
HQC-192 connection each, requesting a small file every \SI{0.5}{\second}
after the previous reply, a closed loop in which a client that waits sends
less, while \num{2000} devices failed over (session BT,
Table~\ref{tab:bt}; Supplementary Section~S48). All four tests
hashed and time-stamped in advance held. Under stock nginx at least half of
these clients waited more than a second for a reply during 161 to
\SI{163}{\second} of each burst; every one of them had a request go
unanswered for \SI{30}{\second}, and two of every three reconnections, full
HQC handshakes into the same queue, timed out too. Counted against their
rate without a burst, the clients completed as many fewer requests as
\SI{171}{\second} of normal traffic would hold; that is lost service, not
\SI{171}{\second} of total outage. With the check the
disruption lasted 34 to \SI{36}{\second}, replies took up to
\SI{12}{\second} and none failed. With prepared secrets the effect was
negligible in this test: their 99th percentile stayed at \SI{0.2}{\second},
as without a burst, and the service lost was 0.1 to \SI{0.2}{\second}. Each
arm is counted up to its own end of the burst, so the windows differ in
length; we did not measure the arms over a common fixed horizon.
In all three arms the fleet came back within \SI{2}{\percent} of the event
model's prediction, so the clients' load did not change the switch.

\begin{table*}[t]
\centering
\caption{Clients already connected when the fleet fails over (session BT, Raspberry Pi): 50 benign clients each hold one HQC-192 connection opened before the burst and send a small HTTP request on it every \SI{0.5}{\second} after the previous reply; then \num{2000} devices fail over (every first attempt refused, deadline \SI{12.9}{\second}, one gateway core, \SI{100}{\milli\second} one way). Five bursts per arm; the window runs from the devices' common start to the last device's end, \SI{60}{\second} for the benign clients alone. \emph{95\,\% back}: the fleet's whole-fleet 95\,\% point, median, with the event model's prediction. \emph{Disruption}: time in the window during which at least half the benign clients had waited more than \SI{1}{\second} for a reply or a reconnection. \emph{p99}: 99th percentile latency of benign requests started in the window. \emph{Service lost}: requests the benign clients did not complete, in seconds of their normal rate (70.9 per second). \emph{Failed}: benign requests that got no reply within \SI{30}{\second}, failed reconnections, and reconnection attempts, median per burst. Tests hashed and time-stamped before the bursts \evd{H}.}
\label{tab:bt}
\footnotesize
\resizebox{\textwidth}{!}{\begin{tabular}{lllllll}
\toprule
Gateway & 95\,\% back, s (pred.) & Disruption (s) & p99 (s) & Service lost (s) & Failed: req.\,/ reconn.\ of attempts & Lost devices \\
\midrule
none (benign clients alone) & -- & 0.0 & 0.2 & 0 & 0 / 0 of 0 & -- \\
stock nginx & 265.57 (265.57) & 161.1--163.3 & 12.8--30.1 & 170.4--172.5 & 50 / 100 of 150 & 0, 0, 2, 0, 1 \\
connection-state check & 56.77 (57.74) & 34.3--35.5 & 12.1--12.2 & 44.1--45.3 & 0 / 0 of 0 & 0, 0, 0, 0, 0 \\
prepared secrets & 5.55 (5.55) & 0.0 & 0.2 & 0.1--0.2 & 0 / 0 of 0 & 0, 0, 0, 0, 0 \\
\bottomrule
\end{tabular}}
\end{table*}

The stagger works only when it is sized to the gateway: its window may fall
short of the core time the fleet needs, $N (s_f + s_r) / S$, by no more than
the slack $T - \max(L,R)$ that Eq.~(\ref{eq:tsafe}) allows. SYN-rate
admission tolerated a capacity overstated by a third on the Pi, and a short
listen backlog, on its own or under a concurrency limit or a queue-delay
controller, bought speed at the price of devices. A planned switch
should be staggered over a window so sized. The connection-state check needs neither a schedule nor a capacity
figure, costs one non-blocking poll at each handshake call it guards, and
can run alongside both;
the comparison above shows the measures as complements, not one of them
better than the others everywhere. The check also protects the herds that
nobody schedules: a gateway restart, a network outage, a cell that comes
back, devices that switch on their own because they detected a break, or a
directive that is broadcast. None of the three replaces the prepared secret,
which removes the expensive handshake from the switch altogether.

\paragraph{With hybrid groups} Deployed TLS combines ML-KEM with X25519, so
a realistic backup is a hybrid as well. We ran the Pi's stock and patched
arms with devices that offer X25519MLKEM768 first and reconnect with X448
plus HQC-192, against predictions hashed from inputs measured with those
groups. The hybrid fallback cost the gateway \SI{26.0}{\milli\second} per
handshake, \SI{7}{\percent} more than pure HQC-192, and everything else
carried over: stock nginx collapsed to \SI{271}{\second} against
\SI{272}{\second} predicted, the patched gateway recovered in
\SI{59.8}{\second} against 61.3, and all ten bursts lay in their bands
(Table~\ref{tab:hy}). The classical half of a hybrid adds
little to a switch; the post-quantum half decides it.

\begin{table*}[t]
\centering
\caption{Hybrid groups on the Raspberry Pi: devices offer X25519MLKEM768 first and, refused, reconnect with X448 plus HQC-192 (oqs-provider group \texttt{x448\_hqc3}); \num{2000} devices over \SI{5}{\second}, one core, \SI{100}{\milli\second} one way, deadline \SI{13.9}{\second} ($0.4\,T_{\mathrm{crit}}$). $s_f$: server CPU per hybrid fallback handshake (pure HQC-192 on this host: \SI{24.2}{\milli\second}). Predictions hashed before the bursts; five bursts per row, medians; \emph{Lost}: devices that used up their attempts, all bursts \evd{H}.}
\label{tab:hy}
\footnotesize
\setlength{\tabcolsep}{3.5pt}
\begin{tabular}{llrrrrrrr}
\toprule
Gateway & Rule & $s_f$ (ms) & 95\,\% back (s) & Pred. & In band & Timeouts & Lost & CPU (s) \\
\midrule
Stock nginx & served & 26.015 & 271.3 & 271.8 & 5/5 & 6290 & 9 & 213.0 \\
Patched nginx & dropped & 26.330 & 59.8 & 61.3 & 5/5 & 1835 & 0 & 59.1 \\
\bottomrule
\end{tabular}
\end{table*}

\paragraph{With a hash-based certificate} A break that removes ML-KEM would
also cast doubt on ML-DSA, so an operator may move the certificate to the
hash-based SLH-DSA in the same step. With oqs-provider rebuilt to offer it
in TLS under a private OID, we gave the Pi's gateway an SLH-DSA-SHA2-128f
certificate of \num{23471} bytes and measured the same switch, with
predictions hashed in advance (Supplementary Section~S34). Per
HQC-192 handshake the gateway's cost rose from 24.4 to
\SI{52.7}{\milli\second} and the latency on the \SI{100}{\milli\second}
link from 0.45 to \SI{0.83}{\second}, so $T_{\mathrm{crit}}$ rose from 32 to
\SI{79}{\second} and $T_{\mathrm{safe}}$ from 44 to \SI{101}{\second}. At
\SI{12.9}{\second}, about $0.4\,T_{\mathrm{crit}}$ with RSA-2048, stock
nginx lost about \num{1600} of the \num{2000} devices in every burst, as the
event model predicted; the patched gateway brought all of them back in
\SI{158.4}{\second} against 158.5 predicted; and at $T_{\mathrm{safe}}$ no
device timed out with either certificate (Table~\ref{tab:sc}).
On the Pi, deadlines sized from RSA-2048 measurements were 2.3 to 2.5 times too
short for a gateway that changes its certificate as well. An ML-DSA-65 certificate, the
lattice signature standardised in FIPS~204, moves the thresholds little: each HQC-192
handshake cost the gateway \SI{22.7}{\milli\second}, slightly less than
with RSA-2048, but took \SI{0.63}{\second} on the link instead of
\SI{0.45}{\second}, so $T_{\mathrm{crit}}$ fell from 32.2 to
\SI{29.6}{\second} and $T_{\mathrm{safe}}$ from 44.5 to
\SI{41.2}{\second}; at \SI{12.9}{\second} stock nginx collapsed for
\SI{220}{\second} against 232 predicted, and at $T_{\mathrm{safe}}$ no
device timed out (Table~\ref{tab:xc}). A prepared secret
takes the certificate out of the switch altogether: behind the SLH-DSA
certificate the fleet of Section~\ref{sec:psk}, its keys minted behind
RSA-2048, came back in
\SI{5.55}{\second}, as behind RSA-2048, at the same \SI{0.46}{\milli\second}
of gateway CPU per device, because a pre-shared-key handshake sends neither the
certificate nor a signature. The model and the bound carry
over unchanged once $s_f$ and $L$ are measured with the new certificate.

\begin{table*}[t]
\centering
\caption{An SLH-DSA-SHA2-128f certificate on the Raspberry Pi's gateway: one core serving HQC-192, \num{2000} devices over \SI{5}{\second}, \SI{100}{\milli\second} one way, devices refused first. Inputs per certificate: \num{40.98} and \num{18.96} handshakes per second, handshake latency 0.448 and \SI{0.830}{\second}; $T_{\mathrm{safe}}$ 44.4 and \SI{101.4}{\second}, $T_{\mathrm{crit}}$ 32.1 and \SI{78.7}{\second}. \SI{12.9}{\second} is $0.4\,T_{\mathrm{crit}}$ of the RSA-2048 certificate. Predictions hashed before the bursts; five bursts per row; median and range over the bursts; timeouts and lost devices per burst. n.r.: never reached \evd{H}.}
\label{tab:sc}
\footnotesize
\setlength{\tabcolsep}{2.4pt}
\begin{tabular}{llrrlrlll}
\toprule
Certificate & Gateway & $T$ (s) & 95\,\% back & Range (s) & Pred. & Band & Timeouts & Lost \\
\midrule
SLH-DSA & stock & 12.9 & n.r. & n.r. & n.r. & -- & 9564--9624 & 1594--1604 \\
SLH-DSA & patched & 12.9 & 158.4 & 158.1--159.5 & 158.5 & 142.7--175.9 & 4537--4671 & 0 \\
SLH-DSA & stock & 101.5 & 101.2 & 101.2--101.3 & 101.5 & 92.3--111.7 & 0 & 0 \\
RSA-2048 & stock & 44.4 & 47.1 & 47.1--47.2 & 47.3 & 43.0--52.1 & 0 & 0 \\
\bottomrule
\end{tabular}
\end{table*}

\begin{table*}[t]
\centering
\caption{An ML-DSA-65 certificate, and prepared secrets behind an SLH-DSA-SHA2-128f certificate, on the Raspberry Pi: one core serving HQC-192, \num{2000} devices over \SI{5}{\second}, \SI{100}{\milli\second} one way, every first attempt refused. \SI{12.9}{\second} is $0.4\,T_{\mathrm{crit}}$ with RSA-2048; \SI{41.2}{\second} is $T_{\mathrm{safe}}$ with ML-DSA-65. Prepared rows: every device holds an exported key in the gateway's table. \emph{CPU}: the gateway's CPU per device, median over the bursts. Predictions hashed before the bursts; five bursts per row \evd{H}.}
\label{tab:xc}
\resizebox{\textwidth}{!}{\begin{tabular}{llrrlrlll}
\toprule
Certificate & Gateway & $T$ (s) & 95\,\% back & Bursts (s) & Pred. & Band & Timeouts per burst & CPU (ms) \\
\midrule
ML-DSA-65 & stock nginx & 12.9 & 219.9 & 219.86, 217.96, 221.14, 216.97, 223.99 & 231.624 & 194.74--265.92 & 5204, 5172, 5233, 5183, 5260 & 81.01 \\
ML-DSA-65 & stock nginx & 41.2 & 44.2 & 44.26, 44.20, 44.14, 44.12, 44.22 & 44.265 & 40.24--48.70 & 0, 0, 0, 0, 0 & 22.69 \\
RSA-2048 & prepared (store) & 12.9 & 5.549 & 5.55, 5.55, 5.54, 5.55, 5.55 & 5.552 & 5.01--6.14 & 0, 0, 0, 0, 0 & 0.46 \\
SLH-DSA-128f & prepared (store) & 12.9 & 5.549 & 5.55, 5.55, 5.55, 5.55, 5.55 & 5.552 & 5.01--6.14 & 0, 0, 0, 0, 0 & 0.46 \\
\bottomrule
\end{tabular}}
\end{table*}

% =====================================================================
\section{Discussion}\label{sec:impl}
% =====================================================================

\paragraph{What an operator should do} Five actions follow, in order of
how much they buy. First, prepare the fallback secret: one HQC handshake per
device per interval, kept as an exporter-derived key or as tickets under a
ticket key reserved for HQC-keyed sessions, turns the switch into the
cheapest handshake the gateway serves, and Eq.~(\ref{eq:tsafe}) gives a share
of the fleet that suffices when prepared and unprepared devices arrive
mixed. Second, spread a planned directive
over a window no shorter than the core time the fleet needs,
$N (s_f + s_r)/S$, less the slack $T - \max(L,R)$ that Eq.~(\ref{eq:tsafe})
allows, sized from a
conservative capacity, and keep the check below running: it turned a
stagger sized from a capacity \SI{35}{\percent} too high from a collapse into
a slowdown. Third,
for the herds nobody plans, run a terminator that drops attempts whose client
has gone, checked before every handshake call until the gateway has sent its
ServerHello, which covers the HelloRetryRequest path and dropped no valid
client in our tests, or whose ClientHello is older than the longest device
deadline (Table~\ref{tab:variants}); do not extend the connection-state check
past the ServerHello, where it drops valid clients that half-close
(Section~\ref{sec:terminator}). Add
admission control where links are slow, and do not shorten the listen backlog
to pace a fleet, since the resets of a full accept queue cost devices their
attempts. Stock nginx makes neither check, HAProxy
catches only resets, and the checks cost a non-blocking poll and a socket
query at each guarded call and fit in the TLS
library for servers that give it their socket.
Fourth, for devices that still need a reactive switch, use
$T_{\mathrm{safe}}$ of Eq.~(\ref{eq:tsafe}) as a provisioning guideline: set
deadlines above it, computed from a capacity measured with the certificate
the gateway will present after the switch and reduced by a margin for
measurement error, or add cores until it falls below them
(Table~\ref{tab:provision}); Eq.~(\ref{eq:tcrit}) and the event model tell how
much lower a deadline may go. Over a direct cable it held on one and four
cores; on a gateway that answered out of order it missed by a few devices in
\num{6300}, and there the order-free deadline of Eq.~(\ref{eq:tof}), one
arrival window longer, held; over a path through a router it failed
(Section~\ref{sec:network}). Where the service order is not known, use
$T_{\mathrm{of}}$, computed for the most loaded worker where workers keep
separate queues.
Fifth, specify the implementation and the provider version, not only the
algorithm, and prefer HelloRetryRequest to reconnection for its resistance
to downgrade: near the threshold it times out where reconnection does not,
but in our bursts it escaped the collapse that reconnection fell into,
which by the two-visit model, written after those bursts and since tested in
advance, requires devices to back off after any timeout: with a
\SI{0.5}{\second} backoff the fleet never came back. Telling devices of the switch in
advance, so that they offer HQC at once, gives up the refusals' pacing as well
and should come with a staggered directive.

\paragraph{Other backups and a signature failover} The rules take a
per-handshake cost and return a threshold and a core count, so they apply to
any fallback (Table~\ref{tab:kemgen}). With the reference code only HQC
strains the gateway: at host X4's rates the fluid estimate of
Eq.~(\ref{eq:tcrit}) stays within a \SI{30}{\second} deadline for the base
fleet only from 2, 4 and 9 cores at the three categories, and from 2, 3 and 6
with the provider patch, while BIKE, FrodoKEM and HQC's AVX2 code cost 1.1 to 4.8 times
ML-KEM-768 per handshake and never need a second core. On the gateway the
choice of implementation therefore matters more than the choice of backup.
If the signature fails over instead (Table~\ref{tab:sigfail}), the gateway
pays 1.17 to \SI{2.35}{\milli\second} per handshake for every lattice,
multivariate and code-based candidate the provider can put in a certificate,
against 0.94 for RSA-2048; for the base fleet on four cores at these rates
$T_{\mathrm{safe}}$ exceeds $\max(L,R)$ by \SI{0.95}{\second}, far from a
\SI{30}{\second} deadline, but UOV and CROSS
send flights of 32 and 20 segments, which wait for acknowledgements on every
link. SLH-DSA is the exception: behind it the Pi's gateway paid 52.7 rather
than \SI{24.4}{\milli\second} per HQC-192 handshake
(Section~\ref{sec:baselines}), and it has no standard TLS~1.3 codepoint, a gap
to close before a break, not after.
On the device side, a \SI{128}{\kilo\byte} Cortex-M4 that keeps
\SI{55}{\percent} of its RAM for the rest of the firmware has
\SI{57.6}{\kilo\byte} left, less than PQClean's HQC-128 reports
(\SI{60.6}{\kilo\byte}) but ample for MUTUALISM's~\cite{mutualism}; preparing the secret moves
that cost to a time the device chooses.

\begin{table*}[t]
\centering
\caption{Other backups through the same rules: server CPU per handshake on one saturated core of host X4 (RSA-2048, \texttt{s\_server}, as shipped and with the key-generation patch), its ratio to ML-KEM-768, the fluid threshold for the base fleet on four cores, and the fewest cores for which that threshold stays within a \SI{30}{\second} deadline ($N = \num{10000}$, $W = \SI{5}{\second}$, $R = \SI{0.8}{\second}$, $L = \SI{2}{\second}$ assumed for every mechanism) \evd{H}\,\evd{A}.}
\label{tab:kemgen}
\small
\setlength{\tabcolsep}{4pt}
\begin{tabular}{lrrrrrr}
\toprule
 & \multicolumn{4}{c}{As shipped} & \multicolumn{2}{c}{Patched} \\
\cmidrule(lr){2-5}\cmidrule(lr){6-7}
Fallback KEM & ms & $\times$ & $T_{\mathrm{crit}}$ (s) & Cores & ms & Cores \\
\midrule
ML-KEM-768 (primary) & \num{0.92} & 1.0 & 2.0 & 1 & -- & -- \\
\midrule
HQC-128 reference & \num{6.92} & 7.5 & 9.5 & 2 & \num{5.03} & 2 \\
HQC-192 reference & \num{17.70} & 19.2 & 28.4 & 4 & \num{12.00} & 3 \\
HQC-256 reference & \num{40.85} & 44.3 & 71.9 & 9 & \num{26.60} & 6 \\
\midrule
HQC-128 AVX2 & \num{1.03} & 1.1 & 2.0 & 1 & -- & -- \\
HQC-192 AVX2 & \num{1.15} & 1.2 & 2.0 & 1 & -- & -- \\
HQC-256 AVX2 & \num{1.55} & 1.7 & 2.0 & 1 & -- & -- \\
\midrule
BIKE-L3 & \num{2.83} & 3.1 & 3.1 & 1 & \num{1.83} & 1 \\
BIKE-L5 & \num{4.00} & 4.3 & 4.9 & 1 & \num{2.09} & 1 \\
\midrule
FrodoKEM-640-AES & \num{2.52} & 2.7 & 2.7 & 1 & \num{2.11} & 1 \\
FrodoKEM-976-AES & \num{3.29} & 3.6 & 3.8 & 1 & \num{2.58} & 1 \\
FrodoKEM-1344-AES & \num{4.42} & 4.8 & 5.5 & 1 & \num{3.58} & 1 \\
\bottomrule
\end{tabular}
\end{table*}

\begin{table*}[t]
\centering
\caption{If the signature has to fail over instead: server CPU per handshake on one saturated core and the server's first flight, by certificate algorithm, key exchange ML-KEM-768, host X4 (oqs-provider \texttt{b104f576} with liboqs~0.16.0's default optimisation; four \texttt{s\_server} processes on one core; medians of three runs). \emph{Segments}: the flight in full segments of \num{1448}~bytes; above ten it waits for an acknowledgement (Supplementary Section~S10.1). SLH-DSA is absent: the stock provider does not offer it in TLS with OpenSSL~3.5; Section~\ref{sec:baselines} measures it with a rebuilt provider \evd{H}.}
\label{tab:sigfail}
\small
\begin{tabular}{llrrr}
\toprule
Certificate & Assumption & CPU (ms) & Flight (B) & Segments \\
\midrule
RSA-2048 & factoring & \num{0.94} & \num{2381} & 2 \\
ML-DSA-44 & lattice & \num{1.17} & \num{7745} & 6 \\
ML-DSA-65 & lattice & \num{1.50} & \num{10163} & 8 \\
Falcon-512 & lattice & \num{1.42} & \num{3789} & 3 \\
MAYO-1 & multivariate & \num{1.49} & \num{3912} & 3 \\
MAYO-2 & multivariate & \num{1.33} & \num{6867} & 5 \\
UOV-Ip (pkc) & multivariate & \num{1.42} & \num{45459} & 32 \\
SNOVA (24,5,4) & multivariate & \num{1.76} & \num{3095} & 3 \\
CROSS-RSDP-128 bal. & code & \num{1.88} & \num{27982} & 20 \\
MQOM2-L1 (fast) & MQ / MPCitH & \num{2.35} & \num{8200} & 6 \\
\bottomrule
\end{tabular}
\end{table*}

\paragraph{Threats to validity} No constrained client device is measured
here; device-side costs on a Cortex-M4 and an nRF52840, and an HQC exchange
over a Thread link, are measured in a companion study~\cite{part3}. The
link measurements, the validation and the multi-core bursts come from an
AArch64 virtual machine on a laptop, the terminator results also from an
x86-64 host without link emulation, and the comparison of remedies and the
experiments built on it from a bare-metal Raspberry Pi; host V's load was
logged and the sessions it disturbed are reported in the supplement. Emulated loss is independent, which
radio loss is not. The condition of Eq.~(\ref{eq:tsafe}) is proven for one
idealized core with first attempts spread evenly as a fluid; for discrete
arrivals it rests on deterministic computation, and the order-free deadline
of Eq.~(\ref{eq:tof}), one arrival window longer under overload, is proven
for them, on the event model for random arrivals and four
cores, and on bursts on two and four cores with predictions hashed before
them on host V. The estimate of Eq.~(\ref{eq:tcrit}) is not a bound and
missed the edge by up to \SI{70}{\percent} with near-instant refusals. The
event model's errors near the threshold run both ways. It over-counted
timeouts in the direct and mis-sized-stagger runs, by \SI{9}{\percent} and by
a factor of six, and under-counted them in held-out cases H5 and H6,
medians of 844 and 466 against \num{1309} and \num{1637} measured; deep in overload it matched recovery within a
few percent. Part of each error is structural and part comes from the
measured capacity, and the two cannot be fully separated after the fact. The
event model reads the HelloRetryRequest path as one visit to the queue,
which predicts a collapse the bursts did not show; the two-visit model that
fits them was written after the bursts, and in a later test made in advance
two of its three pre-stated tests held, and the hashed HelloRetryRequest
predictions took the first flight's cost from capacity rates, many times the
measured CPU.
Both, and the event model, depend on a measured
capacity: on host V the capacity measured before the bursts lay 9 to
\SI{20}{\percent} above the one measured after them in three experiments,
and \SI{39}{\percent} above in the session that went onto battery power. Until the wired sessions the prediction hashes
were made and kept by us; from those sessions on they were also time-stamped by
a third party before the first burst. The unit of replication is the burst, not the
handshake, and bursts of one session share a host. Prediction bands are the 5th to 95th percentile over seeds,
widened by a fixed \SI{10}{\percent} that was a convention, not fitted to
the data. Five bursts per condition
say little about rare events: with no timeout in five independent bursts the
one-sided \SI{95}{\percent} upper bound on the probability of one is
\SI{45}{\percent}, and it falls below \SI{5}{\percent} only after 59. We
ran the prepared switch 59 times, with \num{2000} devices each and
distinct seeds, and no device timed out (Supplementary
Section~S54). If the bursts are independent with a common
probability of at least one timeout, the one-sided \SI{95}{\percent} upper
confidence bound on that probability is approximately \SI{4.95}{\percent}; the bursts
shared one gateway, one session and one mint, so this is repeatability on
that configuration, not reliability across hardware, sessions or fleets
partly prepared, and the other conditions rest on five. Where
devices used up their attempts we report when 95\,\% of the whole fleet was
back, or that it never was; several pre-stated tests used the percentile
among devices that returned, and Tables~\ref{tab:sd} and~\ref{tab:lb} give
both.
The bursts reach \num{6000} devices on four VM cores and \num{8000} on the
Pi's four cores over a real path; the larger fleets extrapolate in fleet size.
The results that Supplementary Table~S1 gives to the Pi alone,
from silent departure to the certificates, come from one bare-metal host
(the check and the bound were also run on a second, the Mac), and
the age check needs a known device deadline; with mixed deadlines it must use the longest, as a session
with two deadlines confirmed. In Apache only the connection-state check was measured. Outside Section~\ref{sec:network},
burst clients share the host with the gateway, and a shared uplink is not
modelled. Every burst outside
Section~\ref{sec:network} ran inside one machine, most over emulated links.
Over a path through a NAT, Wi-Fi and a home router the bound test failed, by
our reading after the bursts because the path lost attempts before the gateway
became the bottleneck. Over a direct cable it held on one and four cores
once the clients spread their start times as designed; in the first wired
session the macOS clients bunched them, a defect we found after that session
and corrected in the follow-up. On a gateway that did not serve in arrival
order only the order-free deadline held. Apart from the SLH-DSA and
ML-DSA-65 bursts, every reactive switch keeps an RSA certificate, RSA-2048 or, in some host-V bursts,
RSA-4096. HQC as a TLS group uses
private codepoints and its standard is not final; the codepoints decide
interoperability, not the sizes or the CPU cost measured here. The prepared secrets were
measured, not analysed formally, and rest on the minting handshake's
authentication.

% =====================================================================
\section{Conclusion}\label{sec:concl}
% =====================================================================

Switching a fleet to the post-quantum backup is a trigger for metastable
failure at the gateway, and both its onset and its remedies can be stated
before a switch. For an idealized single-core gateway with arrivals spread
evenly as a fluid, work conservation gives a sufficient deadline above which no device
times out, and elsewhere a provisioning guideline that held in the bursts
we ran inside one machine, in sessions that passed their validity checks, and
on one and four cores over a direct cable; on a gateway that answered out of
order a deadline one arrival window longer, as it is under overload, was
needed and held, and over a
path through a router the guideline failed; refused first
attempts pace the fallbacks and let the edge lie lower, by an amount a fluid
estimate gauges but does not guarantee, and both depend steeply on the
measured capacity, which an SLH-DSA certificate more than halved. Below the
edge, a terminator that keeps computing handshakes for devices that have
gone sustains its own overload, as stock nginx did in every deep-overload
reconnection burst we ran; checking for a departed client before computing made recovery 2.1 to
3.9 times faster on two instruction sets, 4.6 times on a bare-metal ARM
gateway, 3.4 to 4.9 times over a direct cable with start times that came
bunched and 5.0 times on an Apple M1 Pro with start times spread as designed, and a second check on how long a connection has been silent did the
same for devices that vanish without a word. Measured inside the gateway,
three quarters of a collapsing core's handshake time went to devices that had
already left. Offering HQC at once does not avoid the collapse;
HelloRetryRequest escaped it, which a model written after the bursts traces to its
cheap first visit and to devices that back off, a reading that held two of
three tests made later in advance, and a check that runs before every
handshake call until the gateway's ServerHello covers it without dropping
valid clients. Staggering the directive can do as well when sized to a capacity the
operator knows, and SYN-rate admission tolerated one overstated by a third;
a short listen backlog recovered as fast as the check but lost devices to the
resets of a full accept queue; the connection-state check needs no capacity
estimate, and the measures work together. Above all, the
switch need not be paid for when it happens: a secret derived from one HQC
handshake during normal operation, kept as a pre-shared key or as a session
ticket, lets the gateway serve the switch for a fraction of an ordinary
handshake, also when it refuses every full handshake not on HQC, fleets of
\num{4000} devices came back as fast as they arrived,
clients already connected lost a negligible amount of service where stock
nginx cost them the equivalent of \SI{171}{\second},
and the bound gives a share of a fleet whose preparation suffices when
prepared and unprepared devices arrive mixed. Crypto-agility for long-lived infrastructure should therefore be
written as prepared secrets, terminator behaviour, named implementations and
device deadlines, not only as a list of algorithm identifiers.

\printcredits

\section*{Declaration of competing interest}
The authors declare that they have no known competing financial interests or
personal relationships that could have appeared to influence the work
reported in this paper.

\section*{Funding}
This research did not receive any specific grant from funding agencies in
the public, commercial, or not-for-profit sectors.

\section*{Data availability}
All measurement scripts, patches, pinned build configurations, raw result
files, packet captures, profiles, simulator seeds, the failover model and the
hashed prediction records, including the excluded and discarded bursts, are
released so that every table and figure can be regenerated:
\url{https://doi.org/10.5281/zenodo.23534001} (code under the MIT licence, data
under CC BY 4.0).

\section*{Declaration of generative AI and AI-assisted technologies in the manuscript preparation process}
During the preparation of this work the authors used Claude Code (Anthropic)
to help write the experiment code and find bugs in it, and to help edit the
text. After using this tool, the authors checked all code and results,
reviewed and edited the content as needed, and take full responsibility for
the content of the publication.

\end{document}